\documentclass[lettersize,journal]{IEEEtran}
\usepackage{amsmath,amsfonts}
\usepackage{algorithmic}
\usepackage{algorithm}
\usepackage{array}
\usepackage[caption=false,font=normalsize,labelfont=sf,textfont=sf]{subfig}
\usepackage{textcomp}
\usepackage{stfloats}
\usepackage{placeins}
\usepackage{url}
\usepackage{verbatim}
\usepackage{graphicx}
\usepackage{cite}
\usepackage[hidelinks]{hyperref}
\usepackage{refcount}
\edef\arxivrelpenalty{\the\relpenalty}
\edef\arxivbinoppenalty{\the\binoppenalty}
\makeatletter
\let\arxivmaketitle\maketitle
\let\arxivinternalmaketitle\@maketitle
\makeatother
\begin{document}
\raggedbottom

\title{VoltEDA: Nonlinear Electrodermal Activity Decomposition Using Volterra--Laguerre Modeling}

\author{Youngsun Kong, Yongbin Lee, I-Ping Chen, and Ki H Chon,~\IEEEmembership{Fellow,~IEEE}
\thanks{This research was supported by the National Institute of Dental \& Craniofacial Research of the National Institutes of Health under Award Number F32DE033566. (Corresponding author: Youngsun Kong)}.

\thanks{Youngsun Kong, Yongbin Lee, and Ki Chon are with the Department of Biomedical Engineering, University of Connecticut, Storrs, CT 06269 USA (e-mail: youngsun.kong.phd@gmail.com; yongbin.lee@uconn.edu; ki.chon@uconn.edu).}

\thanks{I-Ping Chen is with the Department of Endodontics,  University of Connecticut Health, Farmington, CT 06030 USA (e-mail: ipchen@uchc.edu).}

}

\markboth{Submitted Manuscript}%
{Kong \MakeLowercase{\textit{et al.}}: VoltEDA}

\IEEEpubid{\parbox{\textwidth}{\footnotesize This work has been submitted to the IEEE for possible publication. Copyright may be transferred without notice, after which this version may no longer be accessible.}}
\maketitle

\begin{abstract}

Common decomposition methods for electrodermal activity (EDA), which reflects sympathetic sudomotor activity, assume linear driver--response dynamics.
We developed VoltEDA, a Volterra--Laguerre framework modeling nonlinear interactions among delayed sudomotor inputs. We compared VoltEDA with seven benchmarks using synthetic recordings, experimental heat-pain data (87 participants), and clinical dental-pain data (103 participants). 
In clean simulations, VoltEDA achieved significantly lower phasic errors than all benchmarks and lower tonic errors than most.
The nonlinear third-order model achieved significantly higher median driver F1 (0.68) than the linear first-order model and all benchmarks (up to 0.49).
Across pain datasets, VoltEDA captured significantly greater increases in phasic activity relative to prestimulus baseline than several benchmarks, particularly during stronger stimulation, suggesting improved isolation of stimulus-evoked responses.
Nonlinear second- and third-order models showed favorable driver sparsity compared with the linear first-order model and most benchmarks.
These findings suggest nonlinear modeling improves EDA decomposition, supporting affective state assessment and physiological monitoring.

\end{abstract}


\section{Introduction}
\IEEEPARstart{E}{}lectrodermal activity (EDA) reflects changes in the electrical properties of the skin associated with sympathetically mediated eccrine sweat-gland activity. Although eccrine sweating plays a major role in thermoregulation, sweating on the palms and soles is particularly responsive to psychological stimuli, including emotional arousal and mental stress~\cite{asahina2015sweating}. Such sweating has been proposed to facilitate grip and locomotion by regulating skin moisture and friction~\cite{yum2020fingerprint}. This sensitivity to psychological stimuli has motivated the use of EDA in affective computing and physiological assessment, with applications including stress assessment~\cite{klimek2025wearables}, emotion recognition~\cite{d2025emotion}, pain assessment~\cite{kong2024electrodermal}, and mental workload estimation~\cite{tao2019systematic}.

Skin conductance recordings are commonly decomposed into tonic and phasic components. The tonic component describes the slowly varying background level of skin conductance, often referred to as skin conductance level (SCL), which is influenced by sweat-duct filling, skin hydration, and preceding sudomotor activity. The phasic component comprises transient skin conductance responses (SCRs) associated with bursts of sympathetic sudomotor activity. These responses may follow identifiable stimuli or occur without an obvious external trigger~\cite{society2012publication}.

\IEEEpubidadjcol
Physiological accounts, including the poral valve model, relate SCR morphology to sweat-duct filling, sweat diffusion into the stratum corneum, and pressure-dependent pore opening~\cite{edelberg1993electrodermal,benedek2010decomposition}. Because a new response can begin before preceding responses have recovered, SCRs often overlap. Their prolonged recovery can also be difficult to distinguish from changes in the tonic background. These characteristics complicate separation of SCRs using simple frequency-based filtering and motivate model-based decomposition approaches~\cite{benedek2010decomposition,greco2016cvxeda}.

A common approach to joint tonic--phasic EDA decomposition represents phasic activity as the linear convolution of a sudomotor driver with an impulse response function. Although this formulation accommodates overlapping responses, it assumes that they add linearly and cannot capture nonlinear interactions between driver activity at different times.
Controlled intraneural stimulation experiments supported an approximately linear sudomotor-to-SCR relationship at low stimulation rates, while departures from a fixed linear response model emerged at higher rates~\cite{gerster2018testing}. This motivates evaluating whether nonlinear response models can improve decomposition under conditions that depart from the linear approximation.

Motivated by these findings, we propose VoltEDA, a Volterra--Laguerre framework for joint tonic--phasic EDA decomposition and latent driver estimation. To the best of our knowledge, it is the first such framework to model nonlinear driver--response dynamics during inference.
A truncated Volterra expansion can represent temporal memory and nonlinear interactions among delayed driver inputs~\cite{boyd1985fading}. The Volterra kernels are expanded using a finite set of Laguerre basis functions, providing a compact representation with fewer coefficients than a direct lag-domain parameterization~\cite{marmarelis1993identification}. We hypothesize that this representation can improve tonic--phasic separation when response dynamics depend nonlinearly on recent sudomotor activity.

\section{Related Work}
Early model-based EDA decomposition approaches represented individual SCRs using explicit parametric waveforms. Lim et al.~\cite{lim1997decomposing} introduced a four-parameter sigmoid--exponential model combining a sigmoidal rise with exponential recovery, parameterized by onset time, rise time, decay time constant, and gain. Extensions of this model were fitted to recording segments containing one or two overlapping SCRs, accounting separately for the residual tail of a preceding response and the tonic skin conductance level. This formulation enabled response amplitudes and peak latencies to be estimated while accounting for overlap and the underlying baseline.

Baseline-estimation approaches separate tonic and phasic activity by first estimating the slowly varying background. Choi et al.~\cite{choi2012development} applied regularized least-squares detrending, estimating the tonic component by balancing the squared fitting error against a penalty on the trend's discrete second derivative. A regularization parameter controlled baseline smoothness, and the phasic component was obtained by subtracting the estimated tonic trend from the recording.

Deconvolution-based approaches incorporate a driver--response model into the decomposition procedure, treating phasic conductance as the response to latent sudomotor activations. Ledalab's continuous decomposition analysis (CDA) uses a biexponential impulse response to obtain a continuous driver and estimates its tonic contribution from inter-impulse intervals~\cite{benedek2010continuous}. Discrete decomposition analysis (DDA) uses nonnegative deconvolution to identify discrete responses, together with a remainder that captures deviations from the assumed response shape~\cite{benedek2010decomposition}. Subsequently, cvxEDA combined a physiological response model, a nonnegative sparse sudomotor driver, and a spline-based tonic component within a convex optimization framework~\cite{greco2016cvxeda}. The sparsEDA algorithm employed nonnegative sparse regression with a multiscale SCR dictionary to jointly estimate tonic activity and sparse driver coefficients~\cite{hernando2017feature}. More recently, our work introduced ospEDA, which estimates tonic activity using valley-based spline interpolation followed by orthogonal subspace projection. It then estimates the driver using ridge-regularized nonnegative deconvolution and reconstructs the final phasic component by convolving the estimated driver with a biexponential response kernel~\cite{lee2026ospeda}.

State-space and dynamic approaches extend driver--response modeling to describe fast and slow skin conductance variations within a common system. BayesianEDA introduced a physiological state-space formulation incorporating nonlinear sweat transport through pore opening and diffusion~\cite{amin2022physiological}. To enable scalable inference, however, the state-dependent fractions governing these pathways were replaced with constants, yielding a linear state-space model for the implemented deconvolution.

Similarly, the unified dynamic model (UDM) characterized overall skin conductance using a fourth-order linear time-invariant system and inferred latent sudomotor activity~\cite{wang2024unified}. It introduced a three-component decomposition comprising the free response associated with the initial state and the short- and long-term forced responses generated by the driver. This formulation distinguishes slowly varying input-driven activity from the initial-state contribution, providing an alternative to conventional tonic--phasic separation.

The driver--response mappings in cvxEDA, sparsEDA, and ospEDA and the implemented dynamic models in BayesianEDA and UDM retain linear superposition. These models accommodate overlapping SCRs but do not explicitly represent nonlinear interactions among activations. VoltEDA incorporates such interactions through higher-order Volterra terms acting on delayed driver inputs, with Laguerre basis expansions providing a compact kernel representation.

\section{Algorithms}

\subsection{Model Assumptions and Estimation Goal}

We modeled the observed EDA signal as
\begin{equation}
\label{model_eq1}
\begin{aligned}
y(t) &= T(t)+P(t)+\epsilon(t),\\
P(t) &= \int_0^\infty h_1(\tau)u(t-\tau)\,\mathrm d\tau\\
&\quad+\int_0^\infty\!\int_0^\infty
h_2(\tau_1,\tau_2)\\
&\qquad\times u(t-\tau_1)u(t-\tau_2)\,
\mathrm d\tau_1\,\mathrm d\tau_2+\cdots.
\end{aligned}
\end{equation}
where $T(t)$ and $P(t)\geq0$ denote tonic and phasic activity, respectively, and $u(t)\geq0$ is the latent phasic driver. 
In this work, we model $P(t)$ using a Volterra series expansion up to the third order. 
The functions $h_1$ and $h_2$ are the first- and second-order Volterra kernels.
The additive residual $\epsilon(t)$ accounts for measurement noise and unmodeled dynamics. 
The zeroth-order (DC) term was omitted because any constant baseline contribution was included in the tonic component $T(t)$.

Our model is based on the following physiological assumptions:

\begin{enumerate}
    \item \textbf{Intermittent sudomotor activation.}
    SCRs arise from episodes of sudomotor nerve activity that activate sweat secretion. We therefore represented the underlying activation by a sparse, nonnegative driver, whose amplitude describes activation strength~\cite{greco2016cvxeda}.

    \item \textbf{Causal responses with nonlinear memory.}
    Sweat transport, diffusion, and pore opening introduce temporal dynamics into the conductance response to
    sudomotor activity~\cite{amin2022physiological}. The influence of earlier activity was assumed to diminish as the response recovers. We allowed response magnitude and shape to depend nonlinearly on activation strength and recent activity, motivated by evidence of nonlinear responses at higher stimulation frequencies~\cite{gerster2018testing}.

    \item \textbf{Stable dynamics within a recording.}
    The effective mapping from sudomotor activation to phasic conductance was assumed to remain approximately constant over each recording. Thus, activations within a recording were governed by a common nonlinear mapping, while individual response waveforms could vary with activation strength and preceding activity.

    \item \textbf{Slowly varying tonic background.}
    Transient phasic responses were assumed to be superimposed on a slowly varying tonic background representing changes in baseline skin conductance~\cite{society2012publication}. This motivated an additive decomposition with separate representations for tonic and phasic activity.
\end{enumerate}

Given an observed EDA recording, our goal is to estimate the latent driver and separate tonic and phasic activity. We seek a sparse, nonnegative driver and a smooth tonic component whose combined tonic--phasic reconstruction explains the observed signal. The phasic response is described by Volterra--Laguerre kernels learned from training recordings and either held fixed or adapted to individual recordings. In the rest of the section, we first describe this representation, followed by the optimization objective and estimation procedures.

\subsection{Volterra--Laguerre Modeling for Phasic Component}
\label{sec:volterra_laguerre}

\subsubsection{Volterra Expansion}
For numerical implementation, we used a discrete-time
Volterra expansion with finite order and memory:
\begin{equation}
\label{eq:volterra_expansion}
P[n]=\sum_{q=1}^{Q}P_q[n],
\end{equation}
where $n$ indexes samples at times $t_n=n\Delta t$, $\Delta t$ is the sampling interval, $Q$ is the maximum model order (with nonlinear terms for $Q\geq2$), and $P_q[n]$ denotes the $q$th-order phasic contribution.
Models with $Q\in\{1,2,3\}$ (referred to as Q1, Q2, and Q3) included all terms through their respective maximum orders and were fitted independently.
The order-$q$ contribution is defined as
\begin{equation}
\label{eq:volterra_order}
P_q[n]
=
\sum_{\ell_1=0}^{L-1}
\cdots
\sum_{\ell_q=0}^{L-1}
h_q[\ell_1,\ldots,\ell_q]
\prod_{r=1}^{q}u[n-\ell_r].
\end{equation}
Here, $u[n]$ is the discrete-time driver,
$h_q[\ell_1,\ldots,\ell_q]$ is the $q$th-order
discrete-time Volterra kernel,
$\ell_1,\ldots,\ell_q$ are integer lag indices,
and $L$ is the memory length in samples. We used a 40-second memory window at a sampling rate of 4~Hz ($\Delta t=0.25$~s, $L=160$), which was selected to accommodate prolonged SCR recovery resulting from sweat diffusion and gradual emptying of the sweat ducts~\cite{benedek2010decomposition,society2012publication}.
Driver activity preceding each recording was set to zero, $u[n]=0$ for $n<0$.

\subsubsection{Discrete Laguerre Basis}

We used $K$ discrete Laguerre basis functions
$b_j[\ell]$, $j=0,\ldots,K-1$. 

For $\ell=0,\ldots,L-1$, the basis functions were computed using the discrete-time Laguerre recurrence \cite{marmarelis1993identification}:
\begin{equation}
\label{eq:laguerre_basis_zero}
b_0[\ell]
=\sqrt{1-\alpha}\,\bigl(\sqrt{\alpha}\bigr)^{\ell},
\end{equation}
and, for $j=1,\ldots,K-1$,
\begin{equation}
\label{eq:laguerre_basis_recurrence}
\begin{aligned}
b_j[\ell]
={}&\sqrt{\alpha}\,b_j[\ell-1]
\\
&+\sqrt{\alpha}\,b_{j-1}[\ell]
-b_{j-1}[\ell-1].
\end{aligned}
\end{equation}
The initial conditions were $b_j[-1]=0$ for all $j$, thus, $b_j[0]=\sqrt{\alpha}\,b_{j-1}[0]$ for $j\geq1$. 
Since $b_0[0]=\sqrt{1-\alpha}$, the initial value of each higher-order basis function is given by $b_j[0]=\sqrt{1-\alpha}(\sqrt{\alpha})^j$. 
These initial values, together with the recurrence relation, allow the $K$ Laguerre basis functions to be generated over the prescribed memory length $L$.

The Laguerre parameter was fixed at $\alpha=0.85$
\mbox{($0\leq\alpha<1$)} to provide an approximately 3-s
exponential decay scale, motivated by the 2--4-s slow
SCR time constants considered in
cvxEDA~\cite{greco2016cvxeda}.
Equating the Laguerre decay factor
$(\sqrt{\alpha})^\ell$ with $e^{-\ell\Delta t/\tau_b}$
gives $\tau_b=-2\Delta t/\ln\alpha\approx3.08$~s
at a sampling rate of 4~Hz.

\subsubsection{Kernel Expansion and Compact Representation}

To reduce the number of kernel coefficients, each
Volterra kernel was expanded using these basis functions:
\begin{equation}
  \label{eq:laguerre_kernel}
  h_q[\ell_1,\ldots,\ell_q]
  =
  \sum_{j_1=0}^{K-1}
  \cdots
  \sum_{j_q=0}^{K-1}
  c^{(q)}_{j_1,\ldots,j_q}
  \prod_{r=1}^{q} b_{j_r}[\ell_r].
\end{equation}
Here, $c^{(q)}_{j_1,\ldots,j_q}$ are the kernel expansion
coefficients, and each $j_r$ indexes a Laguerre basis
function.

Define the Laguerre-filtered driver channels as
\begin{equation}
\label{eq:laguerre_filtered_driver}
x_j[n]
=
\sum_{\ell=0}^{L-1}
b_j[\ell]u[n-\ell],
\qquad j=0,\ldots,K-1.
\end{equation}
Substituting Eq.~\eqref{eq:laguerre_kernel} into
Eq.~\eqref{eq:volterra_order} gives
\begin{equation}
\label{eq:filtered_volterra}
P_q[n]
=
\sum_{j_1=0}^{K-1}
\cdots
\sum_{j_q=0}^{K-1}
c^{(q)}_{j_1,\ldots,j_q}
\prod_{r=1}^{q}x_{j_r}[n].
\end{equation}

For the third-order model, the total phasic response is
\begin{equation}
\label{eq:third_order_model}
\begin{aligned}
P[n]
={}&
\sum_{j_1=0}^{K-1} c^{(1)}_{j_1} x_{j_1}[n]
\\
&+
\sum_{j_1=0}^{K-1}
\sum_{j_2=0}^{K-1}
c^{(2)}_{j_1,j_2}x_{j_1}[n]x_{j_2}[n]
\\
&+
\sum_{j_1=0}^{K-1}
\sum_{j_2=0}^{K-1}
\sum_{j_3=0}^{K-1}
c^{(3)}_{j_1,j_2,j_3}x_{j_1}[n]x_{j_2}[n]x_{j_3}[n].
\end{aligned}
\end{equation}
Thus, higher-order terms describe interactions among driver activity at different lags. The kernels remain constant within each recording, while the response depends on driver amplitude and history.

To reduce the number of coefficients, we combined identical products, such as $x_i[n]x_j[n]$ and $x_j[n]x_i[n]$, into a single term by summing their coefficients. 
For each order $q$, let the matrix $\boldsymbol\Phi_q(\mathbf u)$ collect the unique products, and let $\mathbf a_q$ contain their combined coefficients.
Collecting the samples $P_q[n]$ into the vector $\mathbf P_q(\mathbf u)$ gives
\begin{equation}
\label{eq:compact_volterra}
\mathbf P_q(\mathbf u)
=\boldsymbol\Phi_q(\mathbf u)\mathbf a_q.
\end{equation}
For a fixed driver, this representation is linear in the kernel coefficients.
The detailed construction and coefficient counts are provided in Supplementary Appendix~\ref{app:feature_scaling}.

\subsection{Parameter Estimation}
\label{sec:parameter_estimation}

\begin{figure}[!tbp]
\centering
\includegraphics[width=\columnwidth]{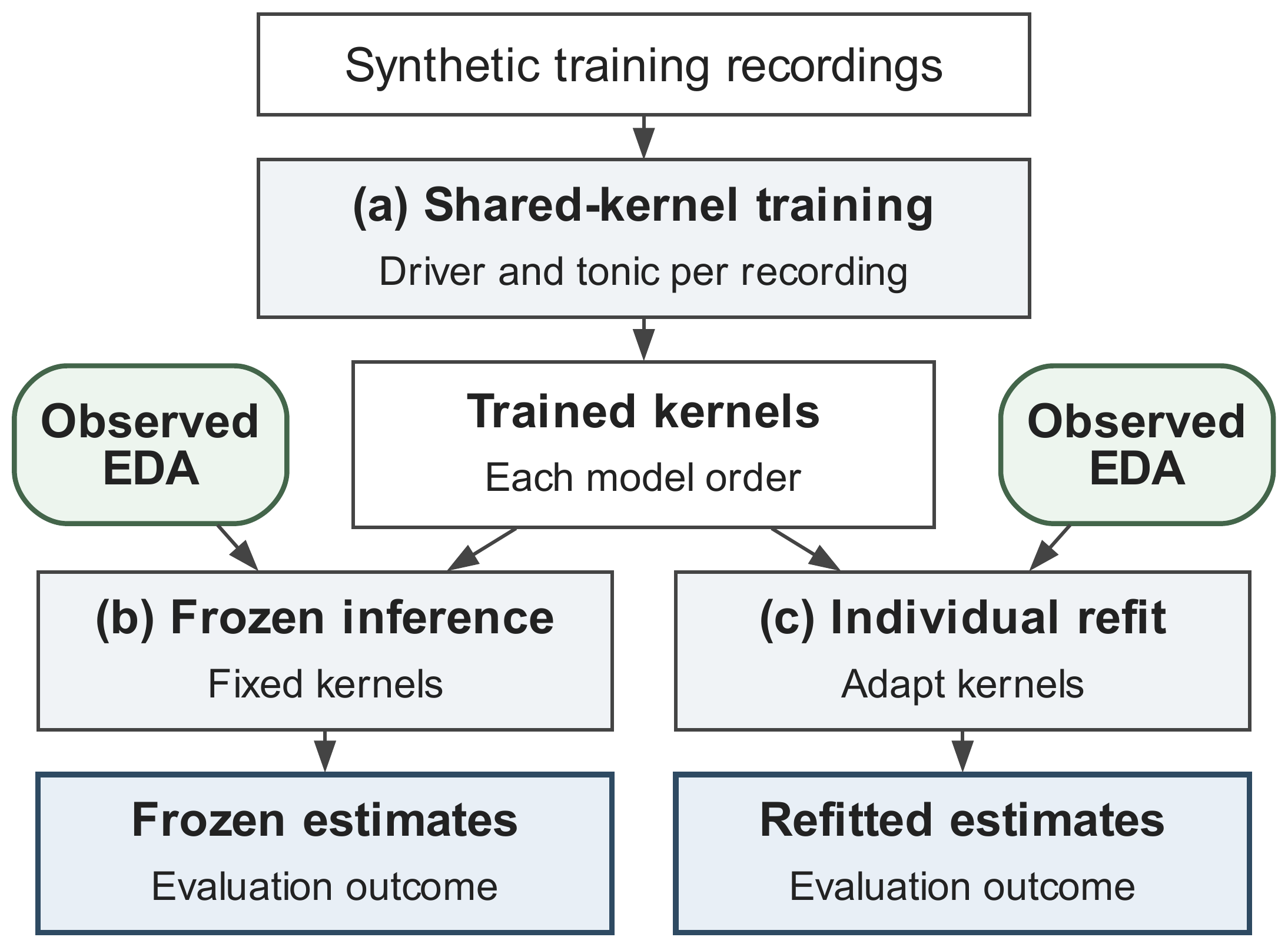}
\caption{Parameter-estimation workflow. Each model order (Q1, Q2, or Q3) is trained independently. Both evaluation branches use the same observed EDA recording. }
\label{fig:parameter_estimation_workflow}
\end{figure}

The Volterra kernels were pretrained using synthetic recordings and used in two inference modes (Fig.~\ref{fig:parameter_estimation_workflow}).
In frozen-kernel inference, the pretrained kernels were held fixed while the driver and tonic component were estimated.
In individual refitting, the pretrained kernels served as initial values for each recording and were updated along with the driver and tonic component using the same alternating update scheme as training.

\subsubsection{Signal Standardization and Coefficient Scaling}

Each recording was standardized as $\tilde{\mathbf y}=(\mathbf y-\bar y)/s_y$ to allow common regularization weights to be used across recordings. 
Estimated tonic and phasic components were transformed back to the original conductance units after fitting.  

Products of Laguerre-filtered driver channels can have different magnitudes across basis functions and Volterra orders. 
To account for these differences when applying ridge regularization, kernel estimation used the scaled coefficients $\boldsymbol\beta_q=\mathbf S_q\mathbf a_q$, where $\mathbf S_q$ is a positive diagonal matrix constructed from the peak absolute values of the feature products generated by a reference driver impulse. 
This matrix was held fixed during optimization.

Given the driver $\mathbf u$ and scaled kernel coefficients
$\boldsymbol\beta_q$, the order-$q$ phasic response is
\begin{equation}
\mathbf P_q(\mathbf u,\boldsymbol\beta_q)
=\boldsymbol\Phi_q(\mathbf u)\mathbf S_q^{-1}
\boldsymbol\beta_q.
\end{equation}
The reference waveform, unique-monomial feature construction, and fixed scaling procedure are detailed in Supplementary Appendix~\ref{app:feature_scaling}.

\subsubsection{Objective and Constraints}

Define the tonic and phasic components as
\begin{equation}
\mathbf T = \mathbf B\mathbf c,
\qquad
\mathbf P(\mathbf u,\boldsymbol\beta)
=\sum_{q=1}^{Q}\mathbf P_q(\mathbf u,\boldsymbol\beta_q),
\end{equation}
where $\mathbf B$ is the cubic B-spline design matrix with interior knots spaced every 10~s, following cvxEDA~\cite{greco2016cvxeda}, and $\mathbf c$ is the vector of tonic spline coefficients. 

The optimization problem is
\begin{equation}
\label{eq:optimization}
\begin{aligned}
\min_{\mathbf u,\mathbf c,\boldsymbol\beta}
\quad &
\frac{1}{2N}
\left\|
\tilde{\mathbf y}
-\mathbf B\mathbf c
-\mathbf P(\mathbf u,\boldsymbol\beta)
\right\|_2^2
\\
&+\frac{\lambda_u}{N}\|\mathbf u\|_1
+\frac{\lambda_T}{2(N-2)}
\left\|\mathbf D_2\mathbf B\mathbf c\right\|_2^2
\\
&+\frac{1}{2}
\sum_{q=1}^{Q}
\lambda_q\|\boldsymbol\beta_q\|_2^2
\\[2pt]
\text{subject to}\quad
&u_n\geq0,
\qquad n=0,\ldots,N-1,
\\
&P_n(\mathbf u,\boldsymbol\beta)\geq0,
\qquad n=0,\ldots,N-1,
\\
&\sum_{\ell=0}^{L-1}
h_1[\ell;\boldsymbol\beta_1]=1.
\end{aligned}
\end{equation}

The unit-sum constraint on the first-order kernel establishes the driver scale, and nonnegativity is imposed on the total phasic response.
The $\lambda_u$ term encourages sparsity in the nonnegative driver.
The $\lambda_T$ term penalizes the discrete second derivative of the tonic component to encourage a smooth baseline, while the $\lambda_q$ terms apply ridge regularization to the scaled kernel coefficients.

Following the second-derivative smoothness regularization used
for tonic estimation by Choi et al.~\cite{choi2012development},
we define the discrete second-derivative operator as
\begin{equation}
(\mathbf D_2\mathbf T)_n
=
\frac{T_{n+2}-2T_{n+1}+T_n}{\Delta t^2},
\qquad n=0,\ldots,N-3.
\end{equation}

The objective function in Eq.~\eqref{eq:optimization} is nonconvex because the phasic response contains products of driver-dependent features and kernel coefficients.
Shared-kernel training and individual refitting alternated between driver and joint kernel--tonic updates.
We refer to one cycle of these two updates as an outer iteration.
Frozen-kernel inference used the same driver update with the trained kernels held fixed, without this alternating loop.

\subsubsection{Driver--Tonic Optimization}

Drivers for training and individual refitting were initialized to zero.
An initial estimate of the tonic baseline was obtained from the standardized recording using a 10-second moving 20th-percentile filter.
The tonic coefficients were then initialized by fitting the spline basis to this baseline estimate using least squares.
The lower percentile was chosen to reduce the influence of upward phasic responses on the initial baseline estimate.

With the kernels held fixed, the driver was optimized using \mbox{L-BFGS-B} subject to $\mathbf u\geq\mathbf0$~\cite{zhu1997lbfgsb}.
The total-phasic nonnegativity constraint was incorporated using an augmented-Lagrangian (AL) formulation~\cite{rockafellar1973dual}, with inequality multipliers and a penalty parameter updated between \mbox{L-BFGS-B} calls. Details are provided in Supplementary Appendix~\ref{app:augmented_lagrangian}.

During each driver solve, the tonic coefficients were optimized analytically for each candidate driver using Cholesky decomposition.
The driver optimization step produced a candidate driver, referred to here as the driver proposal.
If the proposal violated the phasic feasibility tolerance, local feasibility refinement was applied as described in Section~\ref{sec:local_feasibility_refinement}.
Algorithm~\ref{alg:voltedadriver} summarizes the driver optimization procedure.

\begin{algorithm}[!tbp]
\caption{Shared driver subroutine: \textsc{DriverStep}}
\label{alg:voltedadriver}
\small
\begin{algorithmic}[1]
\REQUIRE Current driver, fixed kernels, and a profiled-tonic objective.
\ENSURE Proposed driver and corresponding tonic coefficients.

\STATE Obtain a candidate driver (the driver proposal) using the augmented-Lagrangian (AL) method with L-BFGS-B as the inner solver.
\STATE Compute the total phasic response for the driver proposal.
\IF{the phasic response violates the feasibility tolerance}
    \STATE Apply local feasibility refinement to the driver proposal.
\ENDIF
\STATE Compute the tonic coefficients for the final driver proposal analytically.
\STATE Return the driver proposal and corresponding tonic coefficients.
\end{algorithmic}
\end{algorithm}

\subsubsection{Kernel--Tonic Optimization}

During training and individual refitting, the drivers were held fixed while the kernel and tonic coefficients were jointly updated. With the drivers fixed, the phasic response is linear in the kernel coefficients, making the kernel--tonic objective quadratic and its constraints linear.

The optimal tonic coefficients were expressed analytically as a function of the kernel coefficients using Cholesky decomposition. Substituting this expression into the objective yielded a reduced convex quadratic program (QP), whose single-recording form was as follows:

\begin{equation}
\label{eq:reduced_kernel_qp_main}
\begin{aligned}
\min_{\boldsymbol\beta}\quad
&\frac12\boldsymbol\beta^\top\mathbf H\boldsymbol\beta
+\mathbf q^\top\boldsymbol\beta,\\
\text{subject to}\quad
&\mathbf P(\mathbf u,\boldsymbol\beta)\geq\mathbf0,\\
&\sum_{\ell=0}^{L-1}h_1[\ell;\boldsymbol\beta_1]=1,
\end{aligned}
\end{equation}
where $\mathbf H$ and $\mathbf q$ are the Hessian and linear coefficient vector of the reduced objective. The QP was solved using \mbox{CVXOPT} \cite{cvxopt}, and the corresponding tonic coefficients were then recovered. The analytical reduction, QP solution, and extension to shared-kernel training are detailed in Supplementary Appendix~\ref{app:kernel_tonic_qp}.

\subsubsection{Update Acceptance and Stopping}

Each driver--tonic or kernel--tonic proposal was accepted only if it satisfied the applicable constraints and did not increase the original objective beyond numerical tolerance; otherwise, the previous state was retained. If the driver update was rejected, the kernel--tonic update was still attempted using the retained driver.

Training and refitting stopped upon convergence, stagnation, rejection of both updates, or after 500 outer iterations. Detailed acceptance and stopping criteria are provided in Supplementary Appendix~\ref{app:outer_acceptance_stopping}.

\subsubsection{Local Feasibility Refinement}
\label{sec:local_feasibility_refinement}

If the AL driver proposal violated total-phasic nonnegativity by more than $\varepsilon_P=10^{-8}$ in standardized units, we applied local feasibility refinement with the kernels held fixed. During each of at most 20 refinement iterations, the phasic response was approximated around the current driver as
\begin{equation}
\mathbf P(\mathbf u+\delta\mathbf u,\boldsymbol\beta)
\approx
\mathbf P(\mathbf u,\boldsymbol\beta)
+\mathbf J_P(\mathbf u)\delta\mathbf u,
\end{equation}
where $\mathbf u$ is the current driver estimate, $\delta\mathbf u$ is a proposed correction, and $\mathbf J_P(\mathbf u)$ is the Jacobian of the phasic response with respect to the driver. A local convex QP used this approximation to constrain the phasic response and compute a correction while maintaining driver nonnegativity.

The candidate driver $\mathbf u+\delta\mathbf u$ was evaluated using the original Volterra model. The evaluation considered the phasic constraint violation and, once the current driver was feasible, the objective. If the candidate did not meet the refinement criteria, the correction was repeatedly halved and tested again, with at most 60 candidate evaluations per QP step, including the initial full correction. The refinement criteria are detailed in Supplementary Appendix~\ref{app:augmented_lagrangian}.

\subsection{Training and Inference Procedures}

\subsubsection{Shared-Kernel Training}

During shared-kernel training, each recording had its own driver and tonic coefficients, while the kernel coefficients were shared across recordings.

Each model order was trained independently using three deterministic initializations.
The first-order kernel was initialized from biexponential curves consistent with cvxEDA's response model~\cite{greco2016cvxeda} and the linear-limit phasic impulse response of the sweat-pore model~\cite{amin2022physiological}. We used a fast time constant of 0.7~s and slow time constants of 2, 3, and 4~s, following the fast time constant and slow time constant range used in cvxEDA~\cite{greco2016cvxeda}. Each curve was normalized to unit discrete sum and projected onto the Laguerre basis using the same constrained procedure as the reference waveform in Supplementary Appendix~\ref{app:feature_scaling}. 
Higher-order coefficients were initialized to zero. 

Let $\mathcal J(\mathbf u,\mathbf c,\boldsymbol\beta)$ denote the single-recording objective in Eq.~\eqref{eq:optimization}, and let $\mathcal J_{\mathrm{pool}}$ denote the pooled training objective across recordings.
At outer iteration $k$, each recording's driver was updated with the shared kernels fixed:
\begin{equation}
\label{eq:driver_update}
\mathbf u_i^{(k+1)}
\approx
\operatorname*{arg\,min}_{\mathbf u_i}
\mathcal J\!\left(
\mathbf u_i,
\widehat{\mathbf c}_i(\mathbf u_i,\boldsymbol\beta^{(k)}),
\boldsymbol\beta^{(k)}
\right),
\end{equation}
where $i$ indexes recordings and
\begin{equation}
\label{eq:profiled_tonic}
\widehat{\mathbf c}_i(\mathbf u_i,\boldsymbol\beta)
=
\operatorname*{arg\,min}_{\mathbf c_i}
\mathcal J(\mathbf u_i,\mathbf c_i,\boldsymbol\beta)
\end{equation}
denotes the tonic coefficients optimized analytically for the given driver and shared kernels.

The shared kernels and recording-specific tonic coefficients were then updated with the drivers fixed:
\begin{equation}
\label{eq:kernel_tonic_update}
\left(\boldsymbol\beta^{(k+1)},\{\mathbf c_i^{(k+1)}\}\right)
\approx
\operatorname*{arg\,min}_{\boldsymbol\beta,\{\mathbf c_i\}}
\mathcal J_{\mathrm{pool}}
\!\left(
\{\mathbf u_i^{(k+1)}\},
\{\mathbf c_i\},
\boldsymbol\beta
\right).
\end{equation}
Both updates retained the applicable constraints in Eq.~\eqref{eq:optimization}.
For each model order, the run with the lowest final objective was retained.
Algorithm~\ref{alg:voltedatraining} summarizes the shared-kernel training procedure.

\begin{algorithm}[!t]
\caption{Shared-kernel training}
\label{alg:voltedatraining}
\small
\begin{algorithmic}[1]
\REQUIRE Standardized training recordings and model order $Q$.
\ENSURE Shared kernels and recording-specific decompositions.

\FOR{each of the three first-order kernel initializations}
    \STATE Set higher-order coefficients and all drivers to zero; initialize tonic coefficients from baseline estimates.
    \REPEAT
        \FOR{each recording}
            \STATE Obtain a driver--tonic proposal using \textsc{DriverStep}, with the shared kernels fixed.
            \STATE Accept if the driver and total phasic response are nonnegative and the recording's objective does not increase.
        \ENDFOR
        \IF{the pooled objective increases}
            \STATE Revert accepted pairs whose recording objectives increased.
        \ENDIF
        \STATE Solve the shared kernel QP using the retained drivers and recover the tonic coefficients.
        \STATE Accept if every recording's total phasic response is nonnegative, the first-order kernel has unit sum, and the pooled objective does not increase.
    \UNTIL{convergence, stagnation, rejection of the driver and kernel--tonic updates, or 500 outer iterations}
\ENDFOR
\STATE Return the shared kernels and recording-specific decompositions from the run with the lowest final objective.
\end{algorithmic}
\end{algorithm}

\subsubsection{Frozen-Kernel Inference}

Frozen-kernel inference used the driver update in Eq.~\eqref{eq:driver_update}, with the kernels fixed at their trained values and no subsequent kernel--tonic update.
The tonic coefficients were optimized analytically for each candidate driver as in Eq.~\eqref{eq:profiled_tonic}.
Frozen-kernel inference started from a zero driver and used the same driver solver and conditional phasic refinement.
Algorithm~\ref{alg:voltedafrozen} summarizes the procedure.

\subsubsection{Individual-Recording Refitting}

For individual refitting, the kernels were initialized from the trained coefficients, and the driver and spline tonic baseline were initialized as described above.
Each recording received its own kernel set.
The driver and kernel--tonic coefficients were then updated alternately using the same procedure as in shared-kernel training, applied to a single recording.
Algorithm~\ref{alg:voltedarefit} summarizes the individual refitting procedure.

\section{Benchmarks}

We evaluated VoltEDA and seven benchmark methods using synthetic and real EDA recordings. Synthetic recordings provide known tonic, phasic, and driver signals, enabling direct evaluation of component recovery. Real recordings provide complementary benchmarks of practical utility, although the absence of component-level ground truth precluded direct assessment of decomposition accuracy.

We selected experimental heat-pain and clinical dental cold-test recordings to assess whether the recovered signals could distinguish dental stimulation or pain levels. These recordings involved potentially noxious stimulation, which can activate the sympathetic nervous system and increase EDA response amplitudes~\cite{kong2024electrodermal}. The corresponding stimulation and pain labels therefore provided an external reference for evaluating the utility of the proposed approach.

\subsection{Compared Methods and Configurations}

The main comparisons included six VoltEDA variants (Q1--Q3 with frozen-kernel inference or individual refitting) and seven benchmarks: cvxEDA~\cite{greco2016cvxeda}, ospEDA~\cite{lee2026ospeda}, CDA~\cite{benedek2010continuous}, DDA~\cite{benedek2010decomposition}, sparsEDA~\cite{hernando2017feature}, BayesianEDA~\cite{amin2022physiological}, and UDM~\cite{wang2024unified}. UDM's forced and free responses were used as proxies for phasic and tonic activity, respectively.

All VoltEDA variants used $\lambda_u=\lambda_T=0.01$ and $\lambda_1=0.001$. Q1 used $K=3$ in both modes, whereas Q2 and Q3 used $K=5$ for frozen-kernel inference and $K=4$ for individual refitting. Frozen Q2 used $\lambda_2=0.003$, and frozen Q3 used $\lambda_2=0.01$ and $\lambda_3=0.1$. Refitted Q2 and Q3 used $\lambda_q=0.001$ for all retained orders.

These settings were selected to balance performance across noise levels in synthetic validation, prioritizing phasic and tonic recovery, with driver recovery as a secondary consideration. Detailed validation comparisons are presented in Supplementary Appendix~\ref{app:laguerre_basis}.

\begin{algorithm}[!t]
\caption{Frozen-kernel inference for one recording}
\label{alg:voltedafrozen}
\small
\begin{algorithmic}[1]
\REQUIRE Standardized recording and trained kernels.
\ENSURE Driver, tonic, and phasic estimates.

\STATE Initialize the driver to zero and hold the trained kernels fixed.
\STATE Obtain the driver and tonic coefficients using \textsc{DriverStep}.
\STATE Compute the tonic and phasic components.
\STATE Return the driver, tonic, and phasic estimates.
\end{algorithmic}
\end{algorithm}

\begin{algorithm}[!t]
\caption{Individual-recording refitting}
\label{alg:voltedarefit}
\small
\begin{algorithmic}[1]
\REQUIRE Standardized recording and trained kernels.
\ENSURE Recording-specific kernels and decomposition.

\STATE Initialize the kernels from the trained coefficients.
\STATE Initialize the driver to zero and the tonic coefficients from the baseline estimate.
\REPEAT
    \STATE Obtain a driver--tonic proposal using \textsc{DriverStep}, with the kernels fixed.
    \STATE Accept if the driver and total phasic response are nonnegative and the objective does not increase.
    \STATE Solve the kernel QP using the retained driver and recover the tonic coefficients.
    \STATE Accept if the total phasic response is nonnegative, the first-order kernel has unit sum, and the objective does not increase.
\UNTIL{convergence, stagnation, rejection of the driver and kernel--tonic updates, or 500 outer iterations}

\STATE Compute the tonic and phasic components. %
\STATE Return the kernels and decomposition.
\end{algorithmic}
\end{algorithm}

\subsection{Simulated Data}

Synthetic phasic activity was generated using nonlinear sigmoid pore-opening dynamics adapted from Amin and Faghih~\cite{amin2022physiological}. Whereas their inference method used a linearized model, we retained the nonlinear pore-opening dynamics in the synthetic generator.
For a driver impulse of area $a_i$ at time $t_i$, the duct state $d_i$ and fast phasic state $s_i$ followed
\begin{equation}
\label{eq:synthetic_generator_main}
\begin{aligned}
\dot d_i &= -d_i/\tau_{r,i}+a_i\delta(t-t_i),\\
\dot s_i &= -s_i/\tau_{p,i}
+\frac{d_i}{\tau_{r,i}}\sigma(\alpha_i d_i+\beta_i).
\end{aligned}
\end{equation}
Here, $\delta(\cdot)$ denotes the Dirac delta and $\sigma(z)=(1+e^{-z})^{-1}$ is the sigmoid function. The sigmoid term determines the fraction of duct outflow routed through the pore pathway.
Event responses were simulated independently from zero pre-event states and summed as $P_{\mathrm{syn}}(t)=G\sum_i s_i(t)$, with a common gain $G$.

Driver impulse areas and response parameters, including the sigmoid parameters $\alpha_i$ and $\beta_i$, were sampled for each event. These settings yielded isolated, noise-free SCR peaks of approximately $0.0033$--$3.46~\mu\mathrm S$ across the training and validation events; overlapping responses could produce larger phasic amplitudes.
The independently generated tonic component combined a baseline offset sampled uniformly from $[3,6]~\mu\mathrm S$ with slowly varying natural cubic-spline drift. 
The synthetic driver, phasic activity, and tonic component provided reference signals generated independently of the fitted Volterra--Laguerre model. The full generator specification, parameter distributions, and amplitude scaling are provided in Supplementary Appendix~\ref{app:synthetic_data}.

Each recording lasted 600 s and was sampled at 4 Hz. Shared kernels were trained on 40 synthetic recordings at 33 dB SNR.  Validation and model selection used 20 generating random seeds (Supplementary Appendix~\ref{app:laguerre_basis}).
Final testing used 20 additional seeds, independent of the training and validation seeds.  For each test seed, recordings were generated at 13, 23, and 33~dB SNR, yielding 60 test recordings.
We selected nominal SNR values of 13 and 33~dB based on the cvxEDA simulation study~\cite{greco2016cvxeda}, and included 23~dB as an intermediate condition.
Additive Gaussian noise was scaled to the specified SNR, defined as $10\log_{10}$ of the ratio of the clean signal variance to the mean squared noise.
Synthetic observations received no external low-pass filtering. 

\subsection{Experimental Pain Data}

BioVid Heat Pain Database Part C provided continuous EDA recordings from all 87 available participants (44 males and 43 females, aged 20--65 years) ~\cite{walter2013biovid}. Heat stimuli were delivered to the right arm using a thermode. Stimulation temperatures were calibrated individually: P1 corresponded to the participant's pain threshold and P4 to the pain-tolerance threshold (i.e., the highest tolerable heat-pain level determined during calibration), with P2 and P3 at equally spaced intermediate temperatures. Each level was presented 20 times in randomized order. The target temperature was held for 4 s per stimulus, with pauses randomized between 8 and 12 s. Thus, P1--P4 identify individually calibrated stimulus intensities.

EDA was resampled from 512 to 4 Hz using polyphase resampling with anti-alias filtering, then filtered using a fourth-order Butterworth low-pass filter with a 1-Hz cutoff, applied forward and backward. The reported contrasts were P1--P2, P2--P3, and P3--P4.

\subsection{Clinical Dental Pain Data}

Clinical EDA recordings were drawn from two studies of dental pulp stimulation~\cite{tran2023use,kong2026complexity}. The analyzed cohort comprised 103 participants: 47 males and 56 females, aged 19--72 years. 
Participants were recruited from patients undergoing endodontic treatment at UConn Health, with one tooth requiring root canal treatment and two nearby healthy teeth. Exclusion criteria included age below 18 years, pregnancy, porcelain crowns, medications with anticholinergic effects, prior sympathectomy, and Raynaud's syndrome. The earlier study additionally applied an anxiety exclusion criterion.

The clinical analysis used the Cold-test data. Cold stimuli were applied to the target teeth and two or more nearby normal teeth using cotton sprayed with Endo-Ice refrigerant (Coltene, Altstätten, Switzerland). Responses were categorized by endodontists as $-$ (no response), $+$ (positive response), or the merged $++/+++$ category (intense and/or lingering responses). 
These response patterns are among the key clinical indicators used by endodontists to assess pulp necrosis or inflammation \cite{aae2021aae}.
Sham trials were also included and labeled as $-$ (no response). During these trials, cotton without Endo-Ice refrigerant was applied to the tooth, while the refrigerant was sprayed into the air to reproduce the auditory cue associated with active stimulation.
Prepared dental recordings were sampled at 4 Hz. The acquisition device (GSR Amp; ADInstruments, Dunedin, New Zealand) included a built-in low-pass filter with a 1-Hz cutoff. 

Informed consent and Health Insurance Portability and Accountability Act authorization were obtained before the experiments. Procedures were approved by the Institutional Review Board of the University of Connecticut Health (IRB protocol 20-043-1).

\subsection{Evaluation Metrics}
\label{sec:metrics}

\subsubsection{Synthetic Component Recovery}

For each recording, phasic and tonic recovery were quantified by root-mean-square error (RMSE) against their respective noise-free references. %

Driver events were identified as positive local maxima of the estimated driver. A window extending $\pm0.25$~s around each candidate peak was defined before event rejection. Overlapping windows were split at the midpoint between peaks to prevent reuse of driver samples. For VoltEDA, the driver segment within each window was passed through the fitted Volterra model in isolation, using all retained orders and the full 40-s memory. Candidates were retained if the resulting SCR peak was at least $0.01~\mu$S. Benchmark methods retained their native postprocessing and method-specific evaluation cutoffs. Reference impulses were eligible if their known isolated SCR peak was at least $0.01~\mu$S.

Estimated peaks were matched one-to-one to eligible reference impulses within $\pm0.25$~s. Matched events were counted as true positives (TP), unmatched estimated peaks as false positives (FP), and unmatched eligible reference impulses as false negatives (FN). Driver-event recovery was measured by $\mathrm{F1}=2\mathrm{TP}/(2\mathrm{TP}+\mathrm{FP}+\mathrm{FN})$.

Driver-area normalized RMSE (NRMSE) assessed the recovery of relative strengths among matched reference events. Because driver scales can differ across methods and fitted kernels, a single scaling factor was fitted across the matched events for each model and recording. This adjustment accounts for overall scale differences while retaining errors in relative event strengths.

Let $\widehat A_i$ denote the sum of the nonnegative part of the estimated driver within the window for matched event $i$, and let $A_i$ denote its reference impulse area. The least-squares scaling factor was
\begin{equation}
g^\star
=\arg\min_g\sum_{i=1}^{M}(g\widehat A_i-A_i)^2
=\frac{\sum_{i=1}^{M}\widehat A_i A_i}
       {\sum_{i=1}^{M}\widehat A_i^2},
\end{equation}
where $M$ is the number of matched events. NRMSE was computed only when $M\geq2$ and reported as
\begin{equation}
\operatorname{NRMSE}
=100\sqrt{
\frac{\sum_{i=1}^{M}(g^\star\widehat A_i-A_i)^2}
     {\sum_{i=1}^{M}A_i^2}}
\quad(\%).
\end{equation}

\subsubsection{Real-Data Evaluation}

Each recording was decomposed before trial-level feature extraction. For both BioVid and Cold, phasic and driver areas were calculated over the 10-s window starting at stimulus onset by summing the respective signals and multiplying by the sampling interval, $\Delta t=0.25$~s. These windows extended beyond the 4-s BioVid heat plateau and ended before the next annotated stimulus onset.

Discrimination between heat-pain levels or Cold-response categories was evaluated using the area under the receiver operating characteristic curve (AUROC) for each feature within each subject, treating the higher level or category as positive. Subject-level AUROCs were then averaged with equal weight per subject.

We also assessed how clearly phasic activity increased after stimulation relative to the prestimulus baseline. The response-to-baseline power ratio, $Q=\operatorname{mean}(\widehat P_{\rm post}^{\,2})/\operatorname{mean}(\widehat P_{\rm pre}^{\,2})$, compared mean squared phasic output over the 10-s post-onset window with that over the preceding 3~s. The prestimulus window was selected to reduce carryover from responses to the preceding stimulus.

This contrast complements pain-level discrimination, which can remain high even when the estimated phasic component contains substantial background activity. However, prestimulus phasic activity may also reflect genuine anticipatory arousal. A higher ratio therefore indicates greater contrast but does not by itself establish more accurate decomposition. We interpreted this measure alongside synthetic component-recovery metrics.

Driver sparsity was assessed over each whole recording using the effective active fraction, based on the squared $\ell_1/\ell_2$ norm ratio~\cite{jia2025sparse}, normalized by recording length and expressed as a percentage:
\begin{equation}
\label{eq:driver_effective_active_fraction}
F_{\mathrm{eff}}
=100\frac{\left(\sum_{n=1}^{N}|\widehat u_n|\right)^2}
{N\sum_{n=1}^{N}\widehat u_n^2}.
\end{equation}
Here, $\widehat u_n$ is the estimated driver at sample $n$, and $N$ is the number of samples in the recording. Lower $F_{\mathrm{eff}}$ values indicate that driver activity is concentrated in fewer effective samples. For subjects with multiple recordings, the recording-level scores were averaged with equal weight to obtain one score per subject.

To assess the underlying driver estimates before final postprocessing, $F_{\mathrm{eff}}$ was calculated before smoothing in CDA and DDA, amplitude thresholding and peak selection in ospEDA, and amplitude thresholding and minimum-distance event selection in sparsEDA.

\subsection{Statistics}
\label{sec:stat}

The main synthetic, AUROC, response-to-baseline, and driver-sparsity analyses compared all six VoltEDA variants with seven benchmark methods.

Between-method comparisons used two-sided Wilcoxon signed-rank tests~\cite{wilcoxon1945individual}, with Pratt handling of zero differences~\cite{pratt1959remarks}. Comparisons were paired by recording for synthetic metrics and by subject for AUROCs, median response-to-baseline ratios, and $F_{\mathrm{eff}}$ scores.

Within each method, differences between levels were assessed using trial-level linear mixed-effects models with level as a categorical fixed effect and a subject-specific random intercept~\cite{bates2015fitting}. Pairwise contrasts of estimated marginal means were computed using \texttt{emmeans}, with Satterthwaite degrees of freedom obtained using \texttt{lmerTest}~\cite{kuznetsova2017lmertest}. No singular random-effects fits were detected.

Holm correction~\cite{holm1979simple} was applied separately to each family of multiple comparisons. An adjusted $p<0.05$ indicated statistical significance. In the results tables, win/loss counts indicate the numbers of other methods against which a method performed significantly better or worse, respectively.

\section{Results}

\subsection{Learned Volterra Kernels}

\begin{figure*}[!tbp]
\centering
\includegraphics[width=\textwidth]{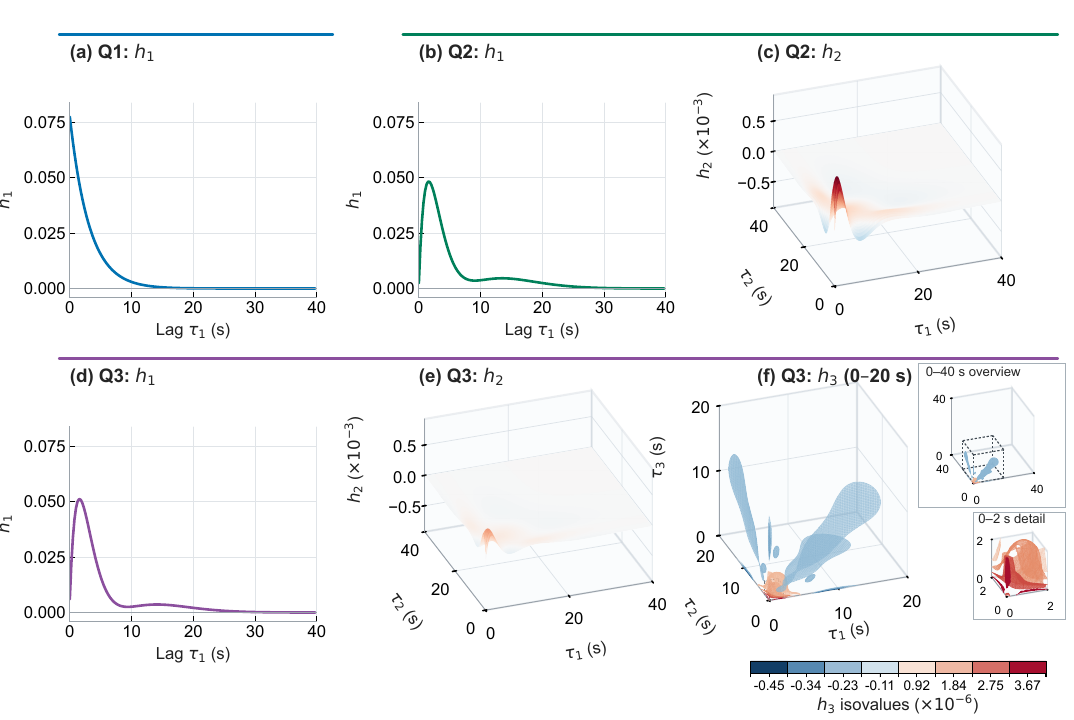}
\caption{Shared learned Volterra kernels held fixed during evaluation.
(a) Q1 first-order kernel; (b,c) Q2 first- and second-order kernels;
(d--f) Q3 first- through third-order kernels.
Lines show $h_1$, surfaces show $h_2$, and signed isosurfaces show $h_3$
at 20\%, 40\%, 60\%, and 80\% of each sign's extremum. In the higher-order panels,
red and blue indicate positive and negative values, respectively.
Kernel amplitudes are in standardized model coordinates (a.u.).}
\label{fig:frozen_volterra_q1_q2_q3}
\end{figure*}

Figure~\ref{fig:frozen_volterra_q1_q2_q3} shows the kernels learned from synthetic training recordings.
The Q1 first-order kernel peaked at zero lag and decayed monotonically.
In contrast, the first-order kernels of Q2 and Q3 peaked at 1.5~s and declined to local minima at 9.0 and 9.5~s, respectively.
Q2 and Q3 then exhibited small secondary maxima at 13.5 and 14.0~s, respectively, with amplitudes of 9.6\% and 7.1\% of their corresponding primary peaks.

The substantial change in the learned first-order kernel after inclusion of second-order terms, together with the improved model fit (shown in Table~\ref{tab:synthetic_eventwise}), suggests that a linear first-order dynamic model alone may be limited in characterizing the phasic EDA response. The results are therefore consistent with the presence of nonlinear dynamics or stimulus--response interactions within the underlying physiological system.

The second- and third-order kernels contained both positive and negative regions. Along the equal-lag diagonal, the second-order kernels of Q2 and Q3 changed from positive to negative between 11.25 and 11.75~s and reached negative local minima at 14.75~s. The Q3 third-order kernel similarly became negative near 11.5~s along its equal-lag diagonal, reaching a negative minimum at 18.75~s. At shorter off-diagonal lags, the minima of Q2's second-order and Q3's third-order kernels occurred at $(0,6.25)$~s and $(0,0,8.25)$~s, respectively.

Therefore, higher-order contributions can enhance or attenuate the modeled phasic response, depending on current and past driver activity. This flexibility may be relevant to physiological observations that sweat-gland responses vary with prior activity~\cite{kunimoto1991neuroeffector,nishiyama2001irregular}. Possible connections to sudomotor physiology are discussed further in Section~\ref{sec:discussion}.

The different kernel shapes may also influence the temporal distribution of the estimated drivers. To explore this possibility, we evaluated driver sparsity in the BioVid and Cold datasets, as reported in Section~\ref{sec:driver_temporal_compactness}.

\subsection{Synthetic Recovery}

Table~\ref{tab:synthetic_eventwise}(a) compares synthetic recovery at 33~dB SNR. All six VoltEDA variants achieved significantly lower phasic RMSE than all seven benchmarks. For tonic RMSE, they significantly outperformed six benchmarks, with no significant differences from ospEDA. Frozen Q3 had the lowest median phasic and tonic RMSE (0.031 and 0.030~$\mu$S), with respective win/loss counts of $7/0$ and $6/0$.

For driver F1, all four Q2/Q3 variants significantly outperformed both Q1 variants and all seven benchmarks. Refitted Q3 achieved the highest median F1 (0.678), significantly outperforming all other methods ($12/0$).

For driver NRMSE, frozen Q2 and Q3 each recorded $5/0$, while refitted Q2 recorded $3/0$. Despite its high F1, refitted Q3 had a median driver NRMSE of 31.2\% and a win/loss count of $2/7$. CDA recorded seven NRMSE wins with no losses, but its driver F1 was low (0.115; $1/11$).

Table~\ref{tab:synthetic_noise}(b,c) reports synthetic recovery at 23 and 13~dB SNR. At 23~dB, all six VoltEDA variants achieved significantly lower phasic and tonic RMSE than all seven benchmarks, each recording $7/0$ for both metrics. Frozen Q2 had the lowest median phasic and tonic RMSE (0.033 and 0.032~$\mu$S, respectively).

For driver F1, frozen Q3 achieved the highest median (0.523; $12/0$), followed by frozen Q2 (0.512; $11/1$) and sparsEDA (0.463; $9/2$). Refitted Q3, ospEDA, and refitted Q2 followed with median F1 scores of 0.443 ($8/2$), 0.419 ($7/3$), and 0.412 ($7/4$), respectively. Frozen Q3 and Q2 had the two lowest median driver NRMSE values (21.4\% and 22.7\%), with respective win/loss counts of $7/0$ and $6/0$. SparsEDA's median driver NRMSE (41.8\%; $1/8$) was higher than those of ospEDA (24.3\%; $6/0$), refitted Q2 (27.6\%; $4/2$), and refitted Q3 (32.6\%; $1/7$).

At 13~dB, frozen Q3 achieved the strongest win/loss counts for phasic RMSE ($12/0$), followed by frozen Q2 ($11/1$) and sparsEDA ($10/2$). For tonic RMSE, frozen Q3 also had the strongest counts ($11/0$), followed by sparsEDA ($10/0$) and frozen Q2 ($10/1$).

SparsEDA achieved the highest median driver F1 (0.465; $12/0$), followed by ospEDA (0.344; $11/1$). SparsEDA's median driver NRMSE was relatively high (44.1\%). Frozen Q2 and Q3 combined moderate F1 scores (0.250 and 0.270) with comparatively low median driver NRMSE (23.0\% for both).

Both frozen Q2 and Q3 achieved significantly lower phasic and tonic RMSE, higher driver F1, and lower driver NRMSE than their individually refitted counterparts at 13~dB. This robustness may reflect the combined effects of retaining the trained kernels, thereby preventing noise-driven kernel adaptation, and the stronger higher-order ridge penalties used to train those kernels.

SparsEDA and ospEDA achieved higher driver F1 than frozen Q2 and Q3. To examine the contribution of their final amplitude- and distance-based driver postprocessing~\cite{hernando2017feature,lee2026ospeda}, we repeated the evaluation on the same 20 recordings without their postprocessing steps. Median driver F1 decreased from 0.465 to 0.391 for sparsEDA and from 0.344 to 0.137 for ospEDA. Without postprocessing, ospEDA's median F1 fell below those of frozen Q2 and Q3. Although sparsEDA's median F1 remained higher, its median driver NRMSE in the original evaluation was higher than that of both frozen variants.

\begin{figure}[!tbp]
\centering
\includegraphics[width=\columnwidth]{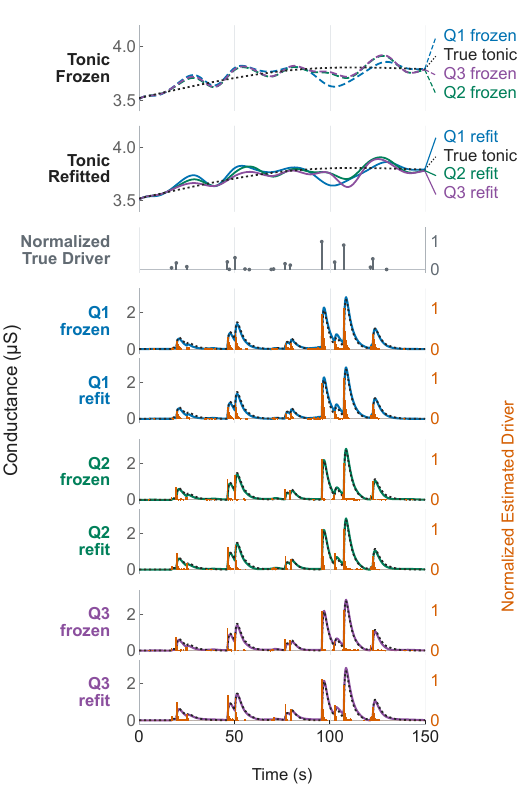}
\caption{Synthetic VoltEDA Q1--Q3 decomposition at 33 dB. Gray stems show the true driver; orange bars show estimated drivers. Each driver is normalized to its maximum over the displayed interval. %
}
\label{fig:synthetic_q1_q2_q3_compact}
\end{figure}

\begin{table*}[!t]
\caption{Synthetic Recovery at 33, 23, and 13~dB ($n=20$ recordings per SNR)}
\label{tab:synthetic_eventwise}
\label{tab:synthetic_noise}
\centering
\begingroup
\setlength{\tabcolsep}{3pt}
\begin{tabular*}{\textwidth}{@{\extracolsep{\fill}}llcccc@{}}
\hline
\multicolumn{6}{l}{\textit{(a) 33 dB SNR}} \\
\hline
Group & Method & \shortstack{Phasic RMSE\\($\mu$S) $\downarrow$} & \shortstack{Tonic RMSE\\($\mu$S) $\downarrow$} & \shortstack{Driver F1 $\uparrow$} & \shortstack{Driver NRMSE\\(\%) $\downarrow$} \\
\hline
 & VoltEDA Q1 & \textbf{0.036}$^{7/0}$\;[0.030,\,0.039] & \textbf{0.035}$^{6/0}$\;[0.029,\,0.038] & 0.467$^{5/4}$\;[0.407,\,0.491] & 31.5$^{0/4}$\;[28.3,\,38.6] \\
Frozen-kernel & VoltEDA Q2 & \textbf{0.032}$^{7/0}$\;[0.027,\,0.041] & \textbf{0.031}$^{6/0}$\;[0.027,\,0.039] & 0.620$^{9/1}$\;[0.589,\,0.645] & 22.1$^{5/0}$\;[20.3,\,24.4] \\
 & VoltEDA Q3 & \textbf{0.031}$^{7/0}$\;[0.029,\,0.040] & \textbf{0.030}$^{6/0}$\;[0.028,\,0.038] & 0.618$^{9/1}$\;[0.577,\,0.631] & 21.4$^{5/0}$\;[19.9,\,24.3] \\
\hline
 & VoltEDA Q1 & \textbf{0.032}$^{7/0}$\;[0.030,\,0.037] & \textbf{0.032}$^{6/0}$\;[0.029,\,0.037] & 0.473$^{5/4}$\;[0.441,\,0.496] & 30.1$^{0/1}$\;[27.5,\,35.8] \\
Individually refitted & VoltEDA Q2 & \textbf{0.034}$^{7/0}$\;[0.029,\,0.039] & \textbf{0.034}$^{6/0}$\;[0.028,\,0.039] & 0.659$^{9/1}$\;[0.615,\,0.684] & 24.9$^{3/0}$\;[22.8,\,27.7] \\
 & VoltEDA Q3 & \textbf{0.033}$^{7/0}$\;[0.030,\,0.036] & \textbf{0.032}$^{6/0}$\;[0.029,\,0.035] & \textbf{0.678}$^{12/0}$\;[0.652,\,0.733] & 31.2$^{2/7}$\;[27.7,\,32.7] \\
\hline
 & cvxEDA & 0.074$^{3/6}$\;[0.056,\,0.092] & \textbf{0.073}$^{3/6}$\;[0.056,\,0.091] & 0.191$^{2/9}$\;[0.183,\,0.197] & 25.2$^{5/0}$\;[23.2,\,27.2] \\
 & ospEDA & 0.069$^{3/6}$\;[0.049,\,0.103] & \textbf{0.062}$^{3/0}$\;[0.030,\,0.102] & 0.490$^{5/4}$\;[0.462,\,0.515] & 24.4$^{4/0}$\;[23.0,\,28.3] \\
 & CDA & 0.063$^{3/6}$\;[0.052,\,0.081] & \textbf{0.062}$^{3/6}$\;[0.051,\,0.080] & 0.115$^{1/11}$\;[0.110,\,0.120] & 24.3$^{7/0}$\;[21.8,\,27.1] \\
Benchmarks & DDA & 0.774$^{0/11}$\;[0.686,\,0.867] & 0.827$^{0/11}$\;[0.726,\,0.908] & 0.031$^{0/12}$\;[0.030,\,0.034] & 53.5$^{0/9}$\;[44.7,\,57.8] \\
 & sparsEDA & 0.080$^{3/6}$\;[0.071,\,0.103] & \textbf{0.079}$^{3/6}$\;[0.071,\,0.102] & 0.448$^{5/4}$\;[0.415,\,0.515] & 41.0$^{0/9}$\;[36.5,\,43.5] \\
 & BayesianEDA & 0.321$^{1/10}$\;[0.282,\,0.364] & 0.321$^{1/10}$\;[0.280,\,0.365] & 0.221$^{3/8}$\;[0.211,\,0.231] & 27.7$^{2/5}$\;[24.7,\,30.3] \\
 & UDM & 0.344$^{0/10}$\;[0.154,\,0.669] & 0.346$^{0/10}$\;[0.158,\,0.669] & 0.213$^{2/8}$\;[0.175,\,0.254] & 26.8$^{3/1}$\;[22.1,\,29.0] \\
\hline
\multicolumn{6}{l}{\textit{(b) 23 dB SNR}} \\
\hline
Group & Method & Phasic RMSE $\downarrow$ & Tonic RMSE $\downarrow$ & Driver F1 $\uparrow$ & Driver NRMSE $\downarrow$ \\
\hline
 & VoltEDA Q1 & \textbf{0.038}$^{7/0}$\;[0.033,\,0.040] & \textbf{0.037}$^{7/0}$\;[0.031,\,0.040] & 0.295$^{5/6}$\;[0.275,\,0.327] & \textbf{38.7}$^{1/7}$\;[29.1,\,48.0] \\
Frozen-kernel & VoltEDA Q2 & \textbf{0.033}$^{7/0}$\;[0.030,\,0.043] & \textbf{0.032}$^{7/0}$\;[0.030,\,0.041] & 0.512$^{11/1}$\;[0.494,\,0.537] & \textbf{22.7}$^{6/0}$\;[20.9,\,27.0] \\
 & VoltEDA Q3 & \textbf{0.034}$^{7/0}$\;[0.029,\,0.042] & \textbf{0.032}$^{7/0}$\;[0.028,\,0.040] & \textbf{0.523}$^{12/0}$\;[0.507,\,0.555] & \textbf{21.4}$^{7/0}$\;[19.9,\,24.2] \\
\hline
 & VoltEDA Q1 & \textbf{0.035}$^{7/0}$\;[0.032,\,0.039] & \textbf{0.034}$^{7/0}$\;[0.030,\,0.038] & 0.301$^{5/6}$\;[0.278,\,0.308] & \textbf{35.3}$^{1/6}$\;[28.6,\,46.3] \\
Individually refitted & VoltEDA Q2 & \textbf{0.038}$^{7/0}$\;[0.031,\,0.040] & \textbf{0.037}$^{7/0}$\;[0.030,\,0.039] & 0.412$^{7/4}$\;[0.386,\,0.430] & \textbf{27.6}$^{4/2}$\;[23.6,\,31.7] \\
 & VoltEDA Q3 & \textbf{0.035}$^{7/0}$\;[0.032,\,0.039] & \textbf{0.033}$^{7/0}$\;[0.031,\,0.039] & 0.443$^{8/2}$\;[0.416,\,0.473] & \textbf{32.6}$^{1/7}$\;[26.7,\,36.0] \\
\hline
 & cvxEDA & 0.214$^{3/9}$\;[0.184,\,0.226] & 0.213$^{3/9}$\;[0.183,\,0.225] & 0.140$^{2/9}$\;[0.130,\,0.145] & \textbf{24.6}$^{8/0}$\;[22.7,\,26.8] \\
 & ospEDA & 0.084$^{5/6}$\;[0.061,\,0.109] & 0.079$^{4/6}$\;[0.050,\,0.109] & 0.419$^{7/3}$\;[0.394,\,0.434] & \textbf{24.3}$^{6/0}$\;[22.6,\,28.6] \\
 & CDA & 0.119$^{4/7}$\;[0.094,\,0.150] & 0.117$^{4/6}$\;[0.092,\,0.148] & 0.099$^{1/11}$\;[0.093,\,0.106] & \textbf{26.5}$^{5/0}$\;[20.8,\,28.8] \\
Benchmarks & DDA & 0.998$^{0/11}$\;[0.898,\,1.127] & 1.007$^{0/11}$\;[0.901,\,1.129] & 0.046$^{0/12}$\;[0.042,\,0.051] & 60.0$^{0/12}$\;[55.4,\,68.6] \\
 & sparsEDA & 0.091$^{4/6}$\;[0.075,\,0.103] & 0.088$^{4/6}$\;[0.072,\,0.100] & 0.463$^{9/2}$\;[0.417,\,0.507] & \textbf{41.8}$^{1/8}$\;[37.6,\,43.4] \\
 & BayesianEDA & 0.325$^{2/10}$\;[0.286,\,0.369] & 0.325$^{2/10}$\;[0.283,\,0.370] & 0.215$^{4/8}$\;[0.200,\,0.224] & \textbf{27.8}$^{2/4}$\;[25.1,\,30.1] \\
 & UDM & 0.999$^{0/11}$\;[0.545,\,1.442] & 1.000$^{0/11}$\;[0.546,\,1.442] & 0.138$^{2/9}$\;[0.130,\,0.142] & \textbf{26.1}$^{5/1}$\;[22.6,\,28.2] \\
\hline
\multicolumn{6}{l}{\textit{(c) 13 dB SNR}} \\
\hline
Group & Method & Phasic RMSE $\downarrow$ & Tonic RMSE $\downarrow$ & Driver F1 $\uparrow$ & Driver NRMSE $\downarrow$ \\
\hline
 & VoltEDA Q1 & 0.183$^{8/3}$\;[0.170,\,0.208] & 0.179$^{8/3}$\;[0.166,\,0.204] & 0.120$^{6/5}$\;[0.114,\,0.126] & 54.0$^{3/8}$\;[44.2,\,64.1] \\
Frozen-kernel & VoltEDA Q2 & 0.098$^{11/1}$\;[0.091,\,0.116] & \textbf{0.094}$^{10/1}$\;[0.090,\,0.114] & 0.250$^{9/3}$\;[0.230,\,0.255] & \textbf{23.0}$^{9/0}$\;[21.8,\,25.5] \\
 & VoltEDA Q3 & \textbf{0.075}$^{12/0}$\;[0.069,\,0.088] & \textbf{0.075}$^{11/0}$\;[0.066,\,0.086] & 0.270$^{10/2}$\;[0.253,\,0.289] & \textbf{23.0}$^{10/0}$\;[21.6,\,25.1] \\
\hline
 & VoltEDA Q1 & 0.240$^{6/5}$\;[0.209,\,0.268] & 0.234$^{6/4}$\;[0.204,\,0.262] & 0.093$^{3/9}$\;[0.089,\,0.095] & 57.9$^{3/8}$\;[44.2,\,63.9] \\
Individually refitted & VoltEDA Q2 & 0.291$^{4/7}$\;[0.268,\,0.322] & 0.284$^{4/7}$\;[0.261,\,0.314] & 0.090$^{1/10}$\;[0.083,\,0.092] & 66.9$^{0/10}$\;[61.9,\,69.6] \\
 & VoltEDA Q3 & 0.344$^{3/8}$\;[0.298,\,0.367] & 0.338$^{3/8}$\;[0.290,\,0.360] & 0.088$^{1/10}$\;[0.083,\,0.091] & 66.2$^{0/10}$\;[62.9,\,71.0] \\
\hline
 & cvxEDA & 1.795$^{1/10}$\;[1.625,\,1.959] & 1.794$^{1/10}$\;[1.624,\,1.958] & 0.110$^{5/7}$\;[0.106,\,0.120] & 36.3$^{5/5}$\;[33.6,\,38.4] \\
 & ospEDA & 0.163$^{8/3}$\;[0.143,\,0.224] & 0.166$^{6/3}$\;[0.140,\,0.223] & 0.344$^{11/1}$\;[0.324,\,0.359] & \textbf{25.5}$^{10/0}$\;[21.2,\,28.1] \\
 & CDA & 0.249$^{6/5}$\;[0.219,\,0.263] & 0.234$^{6/4}$\;[0.205,\,0.251] & 0.095$^{4/8}$\;[0.092,\,0.102] & 34.0$^{6/5}$\;[29.6,\,39.6] \\
Benchmarks & DDA & 1.982$^{0/11}$\;[1.774,\,2.193] & 1.986$^{0/11}$\;[1.774,\,2.194] & 0.064$^{0/12}$\;[0.059,\,0.070] & 75.3$^{0/10}$\;[69.7,\,78.6] \\
 & sparsEDA & 0.120$^{10/2}$\;[0.102,\,0.137] & \textbf{0.086}$^{10/0}$\;[0.073,\,0.101] & \textbf{0.465}$^{12/0}$\;[0.389,\,0.507] & 44.1$^{5/6}$\;[36.1,\,47.4] \\
 & BayesianEDA & 0.339$^{3/7}$\;[0.302,\,0.388] & 0.340$^{3/7}$\;[0.300,\,0.389] & 0.199$^{8/4}$\;[0.185,\,0.219] & \textbf{28.8}$^{8/3}$\;[23.3,\,31.3] \\
 & UDM & 2.387$^{0/10}$\;[1.830,\,2.923] & 2.388$^{0/10}$\;[1.831,\,2.924] & 0.119$^{6/5}$\;[0.114,\,0.130] & \textbf{26.2}$^{8/2}$\;[24.4,\,30.7] \\
\hline
\end{tabular*}
\endgroup
\par\vspace{4pt}\noindent
\parbox{\textwidth}{\footnotesize
Median [95\% CI]. Each bold method significantly outperforms every nonbold method within the same metric. Superscript $a/b$: significant wins/losses. UDM uses its free/forced responses as approximate tonic/phasic components, respectively. Wilcoxon--Pratt tests were performed with Holm correction ($p_{\mathrm{adj}}<0.05$). %
}
\end{table*}

\subsection{Phasic Response Contrast Against Prestimulus Baseline}

Tables~\ref{tab:phasic_response_background} and~\ref{tab:driver_indistinctness} report response-to-baseline power ratios for BioVid and Cold across all methods. The aim of this section is to compare methods based on poststimulus phasic power relative to prestimulus phasic power, using the expected increase after stimulation as an indirect assessment of decomposition performance rather than pain quantification.

In BioVid, VoltEDA's advantages were clearest at the higher stimulation levels, P3 and P4. Frozen Q1 significantly outperformed all seven benchmarks at both levels, with overall win/loss counts of $11/0$ and $10/0$, respectively. Refitted Q1 outperformed five benchmarks at P3 and all seven at P4. Both frozen and refitted Q2/Q3 outperformed ospEDA, DDA, sparsEDA, BayesianEDA, and UDM at these levels, with no significant differences from cvxEDA or CDA. Advantages were less consistent at P1 and P2.

Among the higher-order VoltEDA models, frozen Q3 had more favorable win/loss counts than frozen Q2 across all four pain levels, including $6/1$ versus $5/2$ at both P3 and P4. Refitted Q2 had more favorable counts than refitted Q3 at P1--P3, while both recorded $5/0$ at P4.

In Cold, all six VoltEDA variants recorded significant benchmark wins without significant benchmark losses across the three response categories. The frozen variants and refitted Q1 generally had more favorable win/loss counts than refitted Q2 and Q3 at $-$ and $+$. Frozen Q3 recorded $8/0$ and $9/0$, respectively. Refitted Q2 and Q3 recorded $4/1$ and $4/0$ at $-$, respectively, and both recorded $4/4$ at $+$, with all four losses occurring against other VoltEDA variants. At $++/+++$, all frozen variants and refitted Q1 recorded $4/0$, whereas refitted Q2 and Q3 recorded $2/0$, with no significant differences among the six variants.

Lower response-to-baseline ratios at mild BioVid stimulation levels do not necessarily indicate poorer decomposition, as small evoked responses may be comparable to ongoing prestimulus activity. Conversely, Cold $-$ trials, including sham trials, may evoke responses through anticipation of potentially painful dental testing~\cite{bradley2008fear}.

In BioVid, frozen Q1 showed higher median response-to-baseline ratios than frozen Q2 and Q3 at P3 and P4. One possible explanation is that the models represent phasic response dynamics differently. The Q1 kernel peaks at zero lag, whereas the first-order kernels of Q2 and Q3 rise more gradually and their higher-order terms can modify the response over time. Because the ratio is calculated over fixed windows, these differences may affect how much estimated phasic activity falls within the poststimulus window relative to the prestimulus baseline. A higher ratio therefore indicates greater response contrast, but does not by itself establish more accurate decomposition. The driver sparsity results below provide a complementary comparison of the estimated drivers.

\begin{table*}[t]
\caption{BioVid: Phasic Contrast and Whole-Recording Driver Sparsity}
\label{tab:phasic_response_background}
\centering\begingroup\footnotesize
\setlength{\tabcolsep}{3pt}\renewcommand{\arraystretch}{1.10}
\begin{tabular*}{\textwidth}{@{\extracolsep{\fill}}llccccc@{}}
\hline
Mode & Model & \multicolumn{4}{c}{Response-to-baseline power ratio} & $F_{\mathrm{eff}}$ (\%) \\
\cline{3-6}\cline{7-7}
 & & P1 & P2 & P3 & P4 & All \\
 & & \shortstack{$n=87$\\[-1pt]$s=1{,}427$} & \shortstack{$n=85$\\[-1pt]$s=1{,}435$} & \shortstack{$n=83$\\[-1pt]$s=1{,}476$} & \shortstack{$n=86$\\[-1pt]$s=1{,}472$} & $n=87$ \\
\hline
 & Q1 & \shortstack[c]{$1.039^{0/0}$\\[-1pt]{\fontsize{7}{8}\selectfont$[0.703,\,1.901]$}} & \shortstack[c]{$2.516^{9/0}$\\[-1pt]{\fontsize{7}{8}\selectfont$[1.471,\,4.515]$}} & \shortstack[c]{$\mathbf{10.96}^{11/0}$\\[-1pt]{\fontsize{7}{8}\selectfont$[6.088,\,14.44]$}} & \shortstack[c]{$\mathbf{28.11}^{10/0}$\\[-1pt]{\fontsize{7}{8}\selectfont$[19.57,\,40.87]$}} & \shortstack[c]{$6.65^{3/5}$\\[-1pt]{\fontsize{7}{8}\selectfont$[3.98,\,7.70]$}} \\
Frozen-kernel & Q2 & \shortstack[c]{$1.105^{0/2}$\\[-1pt]{\fontsize{7}{8}\selectfont$[0.743,\,1.626]$}} & \shortstack[c]{$1.764^{3/2}$\\[-1pt]{\fontsize{7}{8}\selectfont$[1.157,\,2.586]$}} & \shortstack[c]{$\mathbf{5.713}^{5/2}$\\[-1pt]{\fontsize{7}{8}\selectfont$[4.342,\,8.557]$}} & \shortstack[c]{$\mathbf{18.64}^{5/2}$\\[-1pt]{\fontsize{7}{8}\selectfont$[10.16,\,23.82]$}} & \shortstack[c]{$4.38^{8/3}$\\[-1pt]{\fontsize{7}{8}\selectfont$[3.01,\,5.55]$}} \\
 & Q3 & \shortstack[c]{$1.242^{4/0}$\\[-1pt]{\fontsize{7}{8}\selectfont$[0.901,\,1.766]$}} & \shortstack[c]{$2.019^{6/1}$\\[-1pt]{\fontsize{7}{8}\selectfont$[1.231,\,2.836]$}} & \shortstack[c]{$\mathbf{6.302}^{6/1}$\\[-1pt]{\fontsize{7}{8}\selectfont$[5.018,\,10.28]$}} & \shortstack[c]{$\mathbf{20.42}^{6/1}$\\[-1pt]{\fontsize{7}{8}\selectfont$[11.28,\,27.08]$}} & \shortstack[c]{$3.62^{9/2}$\\[-1pt]{\fontsize{7}{8}\selectfont$[2.97,\,4.77]$}} \\
\hline
 & Q1 & \shortstack[c]{$0.651^{0/0}$\\[-1pt]{\fontsize{7}{8}\selectfont$[0.373,\,1.068]$}} & \shortstack[c]{$1.535^{2/1}$\\[-1pt]{\fontsize{7}{8}\selectfont$[0.784,\,2.546]$}} & \shortstack[c]{$\mathbf{6.191}^{5/1}$\\[-1pt]{\fontsize{7}{8}\selectfont$[2.702,\,10.45]$}} & \shortstack[c]{$\mathbf{17.83}^{7/1}$\\[-1pt]{\fontsize{7}{8}\selectfont$[12.64,\,26.01]$}} & \shortstack[c]{$5.93^{5/5}$\\[-1pt]{\fontsize{7}{8}\selectfont$[3.28,\,7.45]$}} \\
Individual refit & Q2 & \shortstack[c]{$1.158^{1/0}$\\[-1pt]{\fontsize{7}{8}\selectfont$[0.751,\,1.640]$}} & \shortstack[c]{$1.931^{5/0}$\\[-1pt]{\fontsize{7}{8}\selectfont$[0.906,\,3.644]$}} & \shortstack[c]{$\mathbf{5.522}^{6/0}$\\[-1pt]{\fontsize{7}{8}\selectfont$[3.011,\,10.47]$}} & \shortstack[c]{$\mathbf{14.35}^{5/0}$\\[-1pt]{\fontsize{7}{8}\selectfont$[8.522,\,25.47]$}} & \shortstack[c]{$6.34^{3/6}$\\[-1pt]{\fontsize{7}{8}\selectfont$[4.44,\,7.80]$}} \\
 & Q3 & \shortstack[c]{$1.059^{0/1}$\\[-1pt]{\fontsize{7}{8}\selectfont$[0.602,\,1.540]$}} & \shortstack[c]{$1.624^{3/2}$\\[-1pt]{\fontsize{7}{8}\selectfont$[0.811,\,3.328]$}} & \shortstack[c]{$\mathbf{4.871}^{5/2}$\\[-1pt]{\fontsize{7}{8}\selectfont$[3.155,\,8.958]$}} & \shortstack[c]{$\mathbf{16.30}^{5/0}$\\[-1pt]{\fontsize{7}{8}\selectfont$[8.391,\,29.31]$}} & \shortstack[c]{$6.13^{3/6}$\\[-1pt]{\fontsize{7}{8}\selectfont$[3.90,\,7.64]$}} \\
\hline
 & cvxEDA & \shortstack[c]{$1.463^{3/0}$\\[-1pt]{\fontsize{7}{8}\selectfont$[1.142,\,1.933]$}} & \shortstack[c]{$2.138^{5/0}$\\[-1pt]{\fontsize{7}{8}\selectfont$[1.602,\,2.966]$}} & \shortstack[c]{$\mathbf{5.483}^{5/1}$\\[-1pt]{\fontsize{7}{8}\selectfont$[3.472,\,8.564]$}} & \shortstack[c]{$\mathbf{15.88}^{5/2}$\\[-1pt]{\fontsize{7}{8}\selectfont$[11.84,\,20.09]$}} & \shortstack[c]{$6.34^{3/5}$\\[-1pt]{\fontsize{7}{8}\selectfont$[4.29,\,7.29]$}} \\
 & ospEDA$^{*}$ & \shortstack[c]{$1.104^{3/0}$\\[-1pt]{\fontsize{7}{8}\selectfont$[0.922,\,1.254]$}} & \shortstack[c]{$1.280^{3/4}$\\[-1pt]{\fontsize{7}{8}\selectfont$[1.135,\,1.455]$}} & \shortstack[c]{$2.109^{3/8}$\\[-1pt]{\fontsize{7}{8}\selectfont$[1.690,\,3.356]$}} & \shortstack[c]{$7.897^{4/8}$\\[-1pt]{\fontsize{7}{8}\selectfont$[5.121,\,11.41]$}} & \shortstack[c]{$34.88^{0/11}$\\[-1pt]{\fontsize{7}{8}\selectfont$[34.09,\,38.88]$}} \\
 & CDA$^{*}$ & \shortstack[c]{$1.485^{5/0}$\\[-1pt]{\fontsize{7}{8}\selectfont$[1.134,\,2.070]$}} & \shortstack[c]{$2.343^{5/0}$\\[-1pt]{\fontsize{7}{8}\selectfont$[1.784,\,3.543]$}} & \shortstack[c]{$\mathbf{4.924}^{5/1}$\\[-1pt]{\fontsize{7}{8}\selectfont$[2.891,\,7.904]$}} & \shortstack[c]{$\mathbf{14.43}^{5/2}$\\[-1pt]{\fontsize{7}{8}\selectfont$[8.947,\,19.25]$}} & \shortstack[c]{$11.12^{2/10}$\\[-1pt]{\fontsize{7}{8}\selectfont$[10.21,\,12.86]$}} \\
Benchmarks & DDA$^{*}$ & \shortstack[c]{$0.906^{0/6}$\\[-1pt]{\fontsize{7}{8}\selectfont$[0.858,\,0.959]$}} & \shortstack[c]{$1.017^{0/10}$\\[-1pt]{\fontsize{7}{8}\selectfont$[0.968,\,1.082]$}} & \shortstack[c]{$1.188^{1/10}$\\[-1pt]{\fontsize{7}{8}\selectfont$[1.060,\,1.354]$}} & \shortstack[c]{$2.051^{1/10}$\\[-1pt]{\fontsize{7}{8}\selectfont$[1.718,\,2.380]$}} & \shortstack[c]{$23.10^{0/11}$\\[-1pt]{\fontsize{7}{8}\selectfont$[18.21,\,53.55]$}} \\
 & sparsEDA$^{*}$ & \shortstack[c]{$1.065^{1/1}$\\[-1pt]{\fontsize{7}{8}\selectfont$[0.931,\,1.254]$}} & \shortstack[c]{$1.348^{3/5}$\\[-1pt]{\fontsize{7}{8}\selectfont$[1.144,\,1.563]$}} & \shortstack[c]{$1.764^{3/8}$\\[-1pt]{\fontsize{7}{8}\selectfont$[1.280,\,2.277]$}} & \shortstack[c]{$5.680^{3/9}$\\[-1pt]{\fontsize{7}{8}\selectfont$[4.227,\,7.664]$}} & \shortstack[c]{$\mathbf{1.35}^{11/0}$\\[-1pt]{\fontsize{7}{8}\selectfont$[1.13,\,1.62]$}} \\
 & BayesianEDA & \shortstack[c]{$0.993^{1/4}$\\[-1pt]{\fontsize{7}{8}\selectfont$[0.955,\,1.010]$}} & \shortstack[c]{$1.041^{2/10}$\\[-1pt]{\fontsize{7}{8}\selectfont$[0.994,\,1.098]$}} & \shortstack[c]{$1.233^{1/10}$\\[-1pt]{\fontsize{7}{8}\selectfont$[1.155,\,1.468]$}} & \shortstack[c]{$1.967^{1/10}$\\[-1pt]{\fontsize{7}{8}\selectfont$[1.556,\,2.193]$}} & \shortstack[c]{$3.23^{8/2}$\\[-1pt]{\fontsize{7}{8}\selectfont$[2.80,\,3.62]$}} \\
 & UDM & \shortstack[c]{$0.965^{0/4}$\\[-1pt]{\fontsize{7}{8}\selectfont$[0.946,\,0.984]$}} & \shortstack[c]{$0.993^{0/11}$\\[-1pt]{\fontsize{7}{8}\selectfont$[0.969,\,1.006]$}} & \shortstack[c]{$1.020^{0/12}$\\[-1pt]{\fontsize{7}{8}\selectfont$[1.006,\,1.082]$}} & \shortstack[c]{$1.156^{0/12}$\\[-1pt]{\fontsize{7}{8}\selectfont$[1.117,\,1.208]$}} & \shortstack[c]{$\mathbf{1.71}^{11/0}$\\[-1pt]{\fontsize{7}{8}\selectfont$[1.17,\,2.02]$}} \\
\hline\end{tabular*}\endgroup
\par\vspace{4pt}\noindent
\parbox{\textwidth}{\footnotesize Median [95\% CI]. $n$: subjects; $s$: segments. Superscript $a/b$: significant wins/losses against the other methods. Each bold method has higher contrast or lower $F_{\mathrm{eff}}$ than every nonbold method in that column. $^{*}$Final driver postprocessing was omitted for $F_{\mathrm{eff}}$. UDM uses its forced-response phasic proxy. Wilcoxon--Pratt tests used separate Holm correction for each dataset and metric ($p_{\mathrm{adj}}<0.05$).}
\end{table*}

\subsection{Driver Sparsity}
\label{sec:driver_temporal_compactness}

Tables~\ref{tab:phasic_response_background} and~\ref{tab:driver_indistinctness} also report the whole-recording effective active fraction $F_{\mathrm{eff}}$, with lower values indicating greater driver sparsity.

In BioVid, median $F_{\mathrm{eff}}$ ranged from 3.62\% to 6.65\% across the six VoltEDA configurations. Frozen Q3 had the lowest median among these configurations (3.62\%), followed by frozen Q2 (4.38\%). Among all methods, sparsEDA and UDM had the lowest medians, at 1.35\% and 1.71\%, respectively; both had significantly lower $F_{\mathrm{eff}}$ than the remaining 11 methods.

In Cold, median $F_{\mathrm{eff}}$ ranged from 6.14\% to 13.84\% across the VoltEDA configurations. Frozen Q3 again had the lowest median among these configurations (6.14\%), followed by refitted Q3 (6.60\%). SparsEDA had the lowest median overall (1.31\%) and significantly lower $F_{\mathrm{eff}}$ than all other methods. In both datasets, frozen Q3 had significantly lower $F_{\mathrm{eff}}$ than frozen Q1 and Q2.

In BioVid, frozen Q1 showed higher median phasic contrast than frozen Q2 and Q3 at P3 and P4, whereas Q2 and Q3 showed lower median $F_{\mathrm{eff}}$. SparsEDA had the lowest median $F_{\mathrm{eff}}$ in both datasets but generally showed lower phasic contrast than the VoltEDA configurations.

\begin{table*}[t]
\caption{Cold: Phasic Contrast and Whole-Recording Driver Sparsity}
\label{tab:driver_indistinctness}
\centering\begingroup\footnotesize
\setlength{\tabcolsep}{3pt}\renewcommand{\arraystretch}{1.10}
\begin{tabular*}{\textwidth}{@{\extracolsep{\fill}}llcccc@{}}
\hline
Mode & Model & \multicolumn{3}{c}{Response-to-baseline power ratio} & $F_{\mathrm{eff}}$ (\%) \\
\cline{3-5}\cline{6-6}
 & & $-$ & $+$ & $++/+++$ & All \\
 & & \shortstack{$n=87$\\[-1pt]$s=146$} & \shortstack{$n=75$\\[-1pt]$s=161$} & \shortstack{$n=44$\\[-1pt]$s=68$} & $n=89$ \\
\hline
 & Q1 & \shortstack[c]{$4.814^{8/0}$\\[-1pt]{\fontsize{7}{8}\selectfont$[2.599,\,9.444]$}} & \shortstack[c]{$20.92^{8/0}$\\[-1pt]{\fontsize{7}{8}\selectfont$[9.524,\,33.65]$}} & \shortstack[c]{$16.57^{4/0}$\\[-1pt]{\fontsize{7}{8}\selectfont$[6.692,\,50.44]$}} & \shortstack[c]{$13.84^{4/8}$\\[-1pt]{\fontsize{7}{8}\selectfont$[11.41,\,15.61]$}} \\
Frozen-kernel & Q2 & \shortstack[c]{$4.968^{7/1}$\\[-1pt]{\fontsize{7}{8}\selectfont$[2.273,\,9.182]$}} & \shortstack[c]{$19.55^{8/1}$\\[-1pt]{\fontsize{7}{8}\selectfont$[7.558,\,38.65]$}} & \shortstack[c]{$17.73^{4/0}$\\[-1pt]{\fontsize{7}{8}\selectfont$[7.382,\,38.41]$}} & \shortstack[c]{$6.89^{6/3}$\\[-1pt]{\fontsize{7}{8}\selectfont$[6.42,\,8.57]$}} \\
 & Q3 & \shortstack[c]{$5.522^{8/0}$\\[-1pt]{\fontsize{7}{8}\selectfont$[2.306,\,11.00]$}} & \shortstack[c]{$20.85^{9/0}$\\[-1pt]{\fontsize{7}{8}\selectfont$[8.524,\,35.96]$}} & \shortstack[c]{$17.64^{4/0}$\\[-1pt]{\fontsize{7}{8}\selectfont$[7.353,\,41.46]$}} & \shortstack[c]{$6.14^{7/2}$\\[-1pt]{\fontsize{7}{8}\selectfont$[5.40,\,6.95]$}} \\
\hline
 & Q1 & \shortstack[c]{$5.162^{7/0}$\\[-1pt]{\fontsize{7}{8}\selectfont$[1.524,\,8.698]$}} & \shortstack[c]{$26.68^{8/0}$\\[-1pt]{\fontsize{7}{8}\selectfont$[8.031,\,66.95]$}} & \shortstack[c]{$14.10^{4/0}$\\[-1pt]{\fontsize{7}{8}\selectfont$[6.544,\,46.78]$}} & \shortstack[c]{$10.34^{5/5}$\\[-1pt]{\fontsize{7}{8}\selectfont$[7.75,\,13.76]$}} \\
Individual refit & Q2 & \shortstack[c]{$3.563^{4/1}$\\[-1pt]{\fontsize{7}{8}\selectfont$[1.709,\,10.10]$}} & \shortstack[c]{$13.14^{4/4}$\\[-1pt]{\fontsize{7}{8}\selectfont$[6.114,\,39.26]$}} & \shortstack[c]{$9.484^{2/0}$\\[-1pt]{\fontsize{7}{8}\selectfont$[5.614,\,16.28]$}} & \shortstack[c]{$6.69^{5/3}$\\[-1pt]{\fontsize{7}{8}\selectfont$[5.25,\,8.71]$}} \\
 & Q3 & \shortstack[c]{$3.234^{4/0}$\\[-1pt]{\fontsize{7}{8}\selectfont$[1.749,\,10.22]$}} & \shortstack[c]{$12.57^{4/4}$\\[-1pt]{\fontsize{7}{8}\selectfont$[4.436,\,35.21]$}} & \shortstack[c]{$11.55^{2/0}$\\[-1pt]{\fontsize{7}{8}\selectfont$[5.932,\,20.23]$}} & \shortstack[c]{$6.60^{5/3}$\\[-1pt]{\fontsize{7}{8}\selectfont$[5.34,\,8.99]$}} \\
\hline
 & cvxEDA & \shortstack[c]{$2.197^{3/4}$\\[-1pt]{\fontsize{7}{8}\selectfont$[1.957,\,3.190]$}} & \shortstack[c]{$4.098^{1/6}$\\[-1pt]{\fontsize{7}{8}\selectfont$[2.285,\,6.515]$}} & \shortstack[c]{$4.485^{2/4}$\\[-1pt]{\fontsize{7}{8}\selectfont$[2.982,\,8.611]$}} & \shortstack[c]{$15.65^{3/9}$\\[-1pt]{\fontsize{7}{8}\selectfont$[13.60,\,16.54]$}} \\
 & ospEDA$^{*}$ & \shortstack[c]{$2.029^{2/7}$\\[-1pt]{\fontsize{7}{8}\selectfont$[1.181,\,2.855]$}} & \shortstack[c]{$5.743^{3/0}$\\[-1pt]{\fontsize{7}{8}\selectfont$[3.051,\,8.966]$}} & \shortstack[c]{$6.984^{2/0}$\\[-1pt]{\fontsize{7}{8}\selectfont$[3.862,\,14.85]$}} & \shortstack[c]{$44.05^{1/11}$\\[-1pt]{\fontsize{7}{8}\selectfont$[41.29,\,46.14]$}} \\
 & CDA$^{*}$ & \shortstack[c]{$2.883^{4/4}$\\[-1pt]{\fontsize{7}{8}\selectfont$[1.672,\,4.397]$}} & \shortstack[c]{$7.132^{3/4}$\\[-1pt]{\fontsize{7}{8}\selectfont$[3.735,\,14.97]$}} & \shortstack[c]{$7.248^{3/0}$\\[-1pt]{\fontsize{7}{8}\selectfont$[4.014,\,15.19]$}} & \shortstack[c]{$33.42^{2/10}$\\[-1pt]{\fontsize{7}{8}\selectfont$[29.35,\,35.14]$}} \\
Benchmarks & DDA$^{*}$ & \shortstack[c]{$1.313^{0/10}$\\[-1pt]{\fontsize{7}{8}\selectfont$[1.063,\,1.800]$}} & \shortstack[c]{$2.360^{0/10}$\\[-1pt]{\fontsize{7}{8}\selectfont$[1.480,\,3.410]$}} & \shortstack[c]{$2.434^{0/9}$\\[-1pt]{\fontsize{7}{8}\selectfont$[1.774,\,3.721]$}} & \shortstack[c]{$81.87^{0/12}$\\[-1pt]{\fontsize{7}{8}\selectfont$[78.67,\,83.09]$}} \\
 & sparsEDA$^{*}$ & \shortstack[c]{$2.154^{2/4}$\\[-1pt]{\fontsize{7}{8}\selectfont$[0.992,\,3.057]$}} & \shortstack[c]{$5.134^{3/4}$\\[-1pt]{\fontsize{7}{8}\selectfont$[3.487,\,8.799]$}} & \shortstack[c]{$4.844^{0/0}$\\[-1pt]{\fontsize{7}{8}\selectfont$[3.547,\,6.389]$}} & \shortstack[c]{$\mathbf{1.31}^{12/0}$\\[-1pt]{\fontsize{7}{8}\selectfont$[1.19,\,1.48]$}} \\
 & BayesianEDA & \shortstack[c]{$1.247^{0/8}$\\[-1pt]{\fontsize{7}{8}\selectfont$[1.020,\,1.801]$}} & \shortstack[c]{$2.017^{0/9}$\\[-1pt]{\fontsize{7}{8}\selectfont$[1.581,\,3.185]$}} & \shortstack[c]{$2.505^{0/5}$\\[-1pt]{\fontsize{7}{8}\selectfont$[1.991,\,4.593]$}} & \shortstack[c]{$3.44^{11/1}$\\[-1pt]{\fontsize{7}{8}\selectfont$[2.99,\,3.98]$}} \\
 & UDM & \shortstack[c]{$1.208^{0/10}$\\[-1pt]{\fontsize{7}{8}\selectfont$[1.069,\,1.388]$}} & \shortstack[c]{$1.891^{0/9}$\\[-1pt]{\fontsize{7}{8}\selectfont$[1.580,\,2.356]$}} & \shortstack[c]{$1.854^{0/9}$\\[-1pt]{\fontsize{7}{8}\selectfont$[1.602,\,2.426]$}} & \shortstack[c]{$5.46^{8/2}$\\[-1pt]{\fontsize{7}{8}\selectfont$[4.46,\,6.75]$}} \\
\hline\end{tabular*}\endgroup
\par\vspace{4pt}\noindent
\parbox{\textwidth}{\footnotesize Median [95\% CI]. $n$: subjects; $s$: segments. Cold sham trials enter $-$. Superscript $a/b$: significant wins/losses against the other methods. Each bold method has higher contrast or lower $F_{\mathrm{eff}}$ than every nonbold method in that column. $^{*}$Final driver postprocessing was omitted for $F_{\mathrm{eff}}$. UDM uses its forced-response phasic proxy. Wilcoxon--Pratt tests used separate Holm correction for each dataset and metric ($p_{\mathrm{adj}}<0.05$).}
\end{table*}

\subsection{Pain-Level Discrimination}

Table~\ref{tab:pain_auroc} reports within-subject AUROCs for phasic and driver areas. In BioVid, the clearest advantages occurred for phasic area at P2--P3 and P3--P4, where all six VoltEDA variants significantly outperformed ospEDA, DDA, sparsEDA, and UDM. No significant differences were established against cvxEDA, CDA, or BayesianEDA. Frozen Q1 recorded the most favorable overall win/loss count at P3--P4 ($7/0$), with a mean AUROC of 0.718, close to the highest benchmark mean of 0.719 for CDA. At P1--P2, significant advantages were limited to refitted Q1 ($2/0$).

BioVid driver-area comparisons showed fewer significant differences, with VoltEDA variants recording zero to two wins and no losses across the contrasts. Significant wins were confined to comparisons against DDA and sparsEDA, and no significant differences were established among VoltEDA variants.

In Cold, the strongest discrimination occurred between $-$ and $++/+++$, with mean VoltEDA driver-area AUROCs of 0.774--0.836. Significant VoltEDA advantages over benchmarks were limited to phasic area for $-$ versus $+$, where all six variants recorded $1/0$ against UDM. No significant VoltEDA--benchmark differences were established for driver area or the other phasic-area contrasts, and no VoltEDA variant recorded a significant benchmark loss. BayesianEDA and UDM yielded the highest mean driver-area AUROCs, but neither significantly outperformed a VoltEDA variant.

Within-method linear mixed-effects analyses detected significant differences for both features across all three BioVid contrasts in every VoltEDA variant. In Cold, all variants showed significant differences between $-$ and both higher response categories. For $+$ versus $++/+++$, no VoltEDA variant showed a significant phasic-area difference, whereas frozen Q2 and refitted Q3 showed significant driver-area differences. These findings describe within-method sensitivity to response level and complement the between-method AUROC comparisons.

\begin{table*}[!t]
\caption{Pain-Level Discrimination Using Phasic and Driver Areas}
\label{tab:pain_auroc}
\centering\begingroup\footnotesize
\setlength{\tabcolsep}{2pt}
\renewcommand{\arraystretch}{1.08}
\begin{tabular*}{\textwidth}{@{\extracolsep{\fill}}llcccccc@{}}
\hline
Group & Method & \multicolumn{3}{c}{BioVid} & \multicolumn{3}{c}{Cold} \\
\cline{3-5}\cline{6-8}
 & & P1--P2 & P2--P3 & P3--P4 & $-\text{ vs. }+$ & $+\text{ vs. }++/+++$ & $-\text{ vs. }++/+++$ \\
 & & \shortstack{$n=87$\\[-1pt]$s=3{,}480$} & \shortstack{$n=87$\\[-1pt]$s=3{,}480$} & \shortstack{$n=87$\\[-1pt]$s=3{,}480$} & \shortstack{$n=93$\\[-1pt]$s=379$} & \shortstack{$n=47$\\[-1pt]$s=159$} & \shortstack{$n=55$\\[-1pt]$s=170$} \\
\hline
\multicolumn{8}{l}{\textit{(a) Phasic area}} \\
 & VoltEDA Q1 & \shortstack[c]{$0.574^{0/0}$\\[-1pt]{\fontsize{7}{8}\selectfont$[0.548,\,0.601]^{*}$}} & \shortstack[c]{$\mathbf{0.644}^{4/0}$\\[-1pt]{\fontsize{7}{8}\selectfont$[0.613,\,0.675]^{**}$}} & \shortstack[c]{$\mathbf{0.718}^{7/0}$\\[-1pt]{\fontsize{7}{8}\selectfont$[0.689,\,0.751]^{**}$}} & \shortstack[c]{$0.649^{1/0}$\\[-1pt]{\fontsize{7}{8}\selectfont$[0.576,\,0.715]^{**}$}} & \shortstack[c]{$0.607^{0/0}$\\[-1pt]{\fontsize{7}{8}\selectfont$[0.485,\,0.729]$}} & \shortstack[c]{$0.723^{0/0}$\\[-1pt]{\fontsize{7}{8}\selectfont$[0.618,\,0.824]^{**}$}} \\
Frozen-kernel & VoltEDA Q2 & \shortstack[c]{$0.571^{0/0}$\\[-1pt]{\fontsize{7}{8}\selectfont$[0.545,\,0.595]^{*}$}} & \shortstack[c]{$\mathbf{0.637}^{4/0}$\\[-1pt]{\fontsize{7}{8}\selectfont$[0.605,\,0.668]^{**}$}} & \shortstack[c]{$\mathbf{0.711}^{4/1}$\\[-1pt]{\fontsize{7}{8}\selectfont$[0.681,\,0.743]^{**}$}} & \shortstack[c]{$0.656^{1/0}$\\[-1pt]{\fontsize{7}{8}\selectfont$[0.584,\,0.723]^{*}$}} & \shortstack[c]{$0.618^{0/0}$\\[-1pt]{\fontsize{7}{8}\selectfont$[0.498,\,0.739]$}} & \shortstack[c]{$0.732^{0/0}$\\[-1pt]{\fontsize{7}{8}\selectfont$[0.629,\,0.829]^{**}$}} \\
 & VoltEDA Q3 & \shortstack[c]{$0.572^{0/0}$\\[-1pt]{\fontsize{7}{8}\selectfont$[0.546,\,0.596]^{*}$}} & \shortstack[c]{$\mathbf{0.638}^{4/0}$\\[-1pt]{\fontsize{7}{8}\selectfont$[0.606,\,0.670]^{**}$}} & \shortstack[c]{$\mathbf{0.712}^{4/0}$\\[-1pt]{\fontsize{7}{8}\selectfont$[0.682,\,0.744]^{**}$}} & \shortstack[c]{$0.658^{1/0}$\\[-1pt]{\fontsize{7}{8}\selectfont$[0.583,\,0.724]^{*}$}} & \shortstack[c]{$0.621^{0/0}$\\[-1pt]{\fontsize{7}{8}\selectfont$[0.501,\,0.742]$}} & \shortstack[c]{$0.709^{0/0}$\\[-1pt]{\fontsize{7}{8}\selectfont$[0.604,\,0.811]^{**}$}} \\
\hline
 & VoltEDA Q1 & \shortstack[c]{$0.578^{2/0}$\\[-1pt]{\fontsize{7}{8}\selectfont$[0.553,\,0.602]^{*}$}} & \shortstack[c]{$\mathbf{0.631}^{4/0}$\\[-1pt]{\fontsize{7}{8}\selectfont$[0.598,\,0.664]^{**}$}} & \shortstack[c]{$\mathbf{0.712}^{4/0}$\\[-1pt]{\fontsize{7}{8}\selectfont$[0.683,\,0.744]^{**}$}} & \shortstack[c]{$0.659^{1/0}$\\[-1pt]{\fontsize{7}{8}\selectfont$[0.585,\,0.726]^{**}$}} & \shortstack[c]{$0.596^{0/0}$\\[-1pt]{\fontsize{7}{8}\selectfont$[0.467,\,0.725]$}} & \shortstack[c]{$0.710^{0/0}$\\[-1pt]{\fontsize{7}{8}\selectfont$[0.609,\,0.808]^{**}$}} \\
Individual refit & VoltEDA Q2 & \shortstack[c]{$0.572^{0/0}$\\[-1pt]{\fontsize{7}{8}\selectfont$[0.548,\,0.596]^{*}$}} & \shortstack[c]{$\mathbf{0.630}^{4/0}$\\[-1pt]{\fontsize{7}{8}\selectfont$[0.598,\,0.662]^{**}$}} & \shortstack[c]{$\mathbf{0.706}^{4/1}$\\[-1pt]{\fontsize{7}{8}\selectfont$[0.676,\,0.738]^{**}$}} & \shortstack[c]{$0.666^{1/0}$\\[-1pt]{\fontsize{7}{8}\selectfont$[0.591,\,0.735]^{**}$}} & \shortstack[c]{$0.590^{0/0}$\\[-1pt]{\fontsize{7}{8}\selectfont$[0.466,\,0.718]$}} & \shortstack[c]{$0.707^{0/0}$\\[-1pt]{\fontsize{7}{8}\selectfont$[0.607,\,0.809]^{**}$}} \\
 & VoltEDA Q3 & \shortstack[c]{$0.573^{0/0}$\\[-1pt]{\fontsize{7}{8}\selectfont$[0.550,\,0.596]^{*}$}} & \shortstack[c]{$\mathbf{0.632}^{4/0}$\\[-1pt]{\fontsize{7}{8}\selectfont$[0.601,\,0.664]^{**}$}} & \shortstack[c]{$\mathbf{0.705}^{4/1}$\\[-1pt]{\fontsize{7}{8}\selectfont$[0.675,\,0.737]^{**}$}} & \shortstack[c]{$0.673^{1/0}$\\[-1pt]{\fontsize{7}{8}\selectfont$[0.597,\,0.741]^{**}$}} & \shortstack[c]{$0.573^{0/0}$\\[-1pt]{\fontsize{7}{8}\selectfont$[0.446,\,0.702]$}} & \shortstack[c]{$0.729^{0/0}$\\[-1pt]{\fontsize{7}{8}\selectfont$[0.632,\,0.824]^{**}$}} \\
\hline
 & cvxEDA & \shortstack[c]{$0.576^{0/0}$\\[-1pt]{\fontsize{7}{8}\selectfont$[0.548,\,0.603]^{*}$}} & \shortstack[c]{$\mathbf{0.651}^{4/0}$\\[-1pt]{\fontsize{7}{8}\selectfont$[0.621,\,0.682]^{**}$}} & \shortstack[c]{$\mathbf{0.716}^{4/0}$\\[-1pt]{\fontsize{7}{8}\selectfont$[0.687,\,0.746]^{**}$}} & \shortstack[c]{$0.601^{0/0}$\\[-1pt]{\fontsize{7}{8}\selectfont$[0.529,\,0.671]^{*}$}} & \shortstack[c]{$0.624^{0/0}$\\[-1pt]{\fontsize{7}{8}\selectfont$[0.501,\,0.744]$}} & \shortstack[c]{$0.684^{0/0}$\\[-1pt]{\fontsize{7}{8}\selectfont$[0.582,\,0.785]^{**}$}} \\
 & ospEDA & \shortstack[c]{$0.534^{0/1}$\\[-1pt]{\fontsize{7}{8}\selectfont$[0.511,\,0.558]^{*}$}} & \shortstack[c]{$0.573^{0/9}$\\[-1pt]{\fontsize{7}{8}\selectfont$[0.541,\,0.604]^{**}$}} & \shortstack[c]{$0.655^{0/9}$\\[-1pt]{\fontsize{7}{8}\selectfont$[0.627,\,0.683]^{**}$}} & \shortstack[c]{$0.588^{0/0}$\\[-1pt]{\fontsize{7}{8}\selectfont$[0.511,\,0.664]$}} & \shortstack[c]{$0.527^{0/0}$\\[-1pt]{\fontsize{7}{8}\selectfont$[0.410,\,0.644]$}} & \shortstack[c]{$0.604^{0/0}$\\[-1pt]{\fontsize{7}{8}\selectfont$[0.493,\,0.711]^{*}$}} \\
 & CDA & \shortstack[c]{$0.574^{0/0}$\\[-1pt]{\fontsize{7}{8}\selectfont$[0.548,\,0.599]^{*}$}} & \shortstack[c]{$\mathbf{0.645}^{4/0}$\\[-1pt]{\fontsize{7}{8}\selectfont$[0.613,\,0.677]^{**}$}} & \shortstack[c]{$\mathbf{0.719}^{4/0}$\\[-1pt]{\fontsize{7}{8}\selectfont$[0.691,\,0.750]^{**}$}} & \shortstack[c]{$0.665^{1/0}$\\[-1pt]{\fontsize{7}{8}\selectfont$[0.596,\,0.735]^{**}$}} & \shortstack[c]{$0.631^{0/0}$\\[-1pt]{\fontsize{7}{8}\selectfont$[0.519,\,0.743]^{*}$}} & \shortstack[c]{$0.759^{0/0}$\\[-1pt]{\fontsize{7}{8}\selectfont$[0.652,\,0.854]^{**}$}} \\
Benchmarks & DDA & \shortstack[c]{$0.544^{0/1}$\\[-1pt]{\fontsize{7}{8}\selectfont$[0.521,\,0.567]^{*}$}} & \shortstack[c]{$0.567^{0/9}$\\[-1pt]{\fontsize{7}{8}\selectfont$[0.539,\,0.595]$}} & \shortstack[c]{$0.627^{0/9}$\\[-1pt]{\fontsize{7}{8}\selectfont$[0.602,\,0.653]^{**}$}} & \shortstack[c]{$0.673^{1/0}$\\[-1pt]{\fontsize{7}{8}\selectfont$[0.612,\,0.730]$}} & \shortstack[c]{$0.555^{0/0}$\\[-1pt]{\fontsize{7}{8}\selectfont$[0.443,\,0.666]^{*}$}} & \shortstack[c]{$0.737^{0/0}$\\[-1pt]{\fontsize{7}{8}\selectfont$[0.643,\,0.824]^{**}$}} \\
 & sparsEDA & \shortstack[c]{$0.549^{0/0}$\\[-1pt]{\fontsize{7}{8}\selectfont$[0.525,\,0.572]^{*}$}} & \shortstack[c]{$0.557^{0/9}$\\[-1pt]{\fontsize{7}{8}\selectfont$[0.531,\,0.585]^{*}$}} & \shortstack[c]{$0.645^{0/9}$\\[-1pt]{\fontsize{7}{8}\selectfont$[0.619,\,0.671]^{**}$}} & \shortstack[c]{$0.621^{1/0}$\\[-1pt]{\fontsize{7}{8}\selectfont$[0.548,\,0.695]$}} & \shortstack[c]{$0.532^{0/0}$\\[-1pt]{\fontsize{7}{8}\selectfont$[0.410,\,0.657]$}} & \shortstack[c]{$0.660^{0/0}$\\[-1pt]{\fontsize{7}{8}\selectfont$[0.555,\,0.767]^{*}$}} \\
 & BayesianEDA & \shortstack[c]{$0.566^{0/0}$\\[-1pt]{\fontsize{7}{8}\selectfont$[0.540,\,0.593]$}} & \shortstack[c]{$\mathbf{0.625}^{4/0}$\\[-1pt]{\fontsize{7}{8}\selectfont$[0.592,\,0.656]^{**}$}} & \shortstack[c]{$\mathbf{0.712}^{4/0}$\\[-1pt]{\fontsize{7}{8}\selectfont$[0.685,\,0.740]^{**}$}} & \shortstack[c]{$0.731^{1/0}$\\[-1pt]{\fontsize{7}{8}\selectfont$[0.661,\,0.802]^{**}$}} & \shortstack[c]{$0.660^{0/0}$\\[-1pt]{\fontsize{7}{8}\selectfont$[0.536,\,0.780]$}} & \shortstack[c]{$0.754^{0/0}$\\[-1pt]{\fontsize{7}{8}\selectfont$[0.660,\,0.840]^{**}$}} \\
 & UDM & \shortstack[c]{$0.525^{0/0}$\\[-1pt]{\fontsize{7}{8}\selectfont$[0.503,\,0.547]$}} & \shortstack[c]{$0.568^{0/9}$\\[-1pt]{\fontsize{7}{8}\selectfont$[0.532,\,0.607]^{**}$}} & \shortstack[c]{$0.615^{0/9}$\\[-1pt]{\fontsize{7}{8}\selectfont$[0.592,\,0.637]^{**}$}} & \shortstack[c]{$0.437^{0/10}$\\[-1pt]{\fontsize{7}{8}\selectfont$[0.366,\,0.511]$}} & \shortstack[c]{$0.603^{0/0}$\\[-1pt]{\fontsize{7}{8}\selectfont$[0.499,\,0.705]$}} & \shortstack[c]{$0.512^{0/0}$\\[-1pt]{\fontsize{7}{8}\selectfont$[0.404,\,0.628]$}} \\
\hline
\multicolumn{8}{l}{\textit{(b) Driver area}} \\
 & VoltEDA Q1 & \shortstack[c]{$0.586^{0/0}$\\[-1pt]{\fontsize{7}{8}\selectfont$[0.559,\,0.612]^{**}$}} & \shortstack[c]{$0.642^{1/0}$\\[-1pt]{\fontsize{7}{8}\selectfont$[0.611,\,0.674]^{**}$}} & \shortstack[c]{$0.728^{2/0}$\\[-1pt]{\fontsize{7}{8}\selectfont$[0.698,\,0.759]^{**}$}} & \shortstack[c]{$0.690^{0/0}$\\[-1pt]{\fontsize{7}{8}\selectfont$[0.618,\,0.755]^{**}$}} & \shortstack[c]{$0.629^{0/0}$\\[-1pt]{\fontsize{7}{8}\selectfont$[0.515,\,0.743]$}} & \shortstack[c]{$0.782^{0/0}$\\[-1pt]{\fontsize{7}{8}\selectfont$[0.689,\,0.876]^{**}$}} \\
Frozen-kernel & VoltEDA Q2 & \shortstack[c]{$0.577^{0/0}$\\[-1pt]{\fontsize{7}{8}\selectfont$[0.551,\,0.604]^{**}$}} & \shortstack[c]{$0.642^{2/0}$\\[-1pt]{\fontsize{7}{8}\selectfont$[0.611,\,0.673]^{**}$}} & \shortstack[c]{$0.718^{1/0}$\\[-1pt]{\fontsize{7}{8}\selectfont$[0.689,\,0.750]^{**}$}} & \shortstack[c]{$0.701^{0/0}$\\[-1pt]{\fontsize{7}{8}\selectfont$[0.631,\,0.764]^{**}$}} & \shortstack[c]{$0.645^{0/0}$\\[-1pt]{\fontsize{7}{8}\selectfont$[0.528,\,0.759]^{*}$}} & \shortstack[c]{$0.804^{0/0}$\\[-1pt]{\fontsize{7}{8}\selectfont$[0.715,\,0.894]^{**}$}} \\
 & VoltEDA Q3 & \shortstack[c]{$0.579^{0/0}$\\[-1pt]{\fontsize{7}{8}\selectfont$[0.553,\,0.606]^{*}$}} & \shortstack[c]{$0.639^{1/0}$\\[-1pt]{\fontsize{7}{8}\selectfont$[0.608,\,0.670]^{**}$}} & \shortstack[c]{$0.720^{1/0}$\\[-1pt]{\fontsize{7}{8}\selectfont$[0.691,\,0.752]^{**}$}} & \shortstack[c]{$0.713^{0/0}$\\[-1pt]{\fontsize{7}{8}\selectfont$[0.643,\,0.773]^{**}$}} & \shortstack[c]{$0.620^{0/0}$\\[-1pt]{\fontsize{7}{8}\selectfont$[0.500,\,0.741]$}} & \shortstack[c]{$0.777^{0/0}$\\[-1pt]{\fontsize{7}{8}\selectfont$[0.685,\,0.872]^{**}$}} \\
\hline
 & VoltEDA Q1 & \shortstack[c]{$0.586^{0/0}$\\[-1pt]{\fontsize{7}{8}\selectfont$[0.560,\,0.612]^{*}$}} & \shortstack[c]{$0.639^{1/0}$\\[-1pt]{\fontsize{7}{8}\selectfont$[0.607,\,0.670]^{**}$}} & \shortstack[c]{$0.726^{2/0}$\\[-1pt]{\fontsize{7}{8}\selectfont$[0.696,\,0.758]^{**}$}} & \shortstack[c]{$0.717^{0/0}$\\[-1pt]{\fontsize{7}{8}\selectfont$[0.651,\,0.781]^{**}$}} & \shortstack[c]{$0.663^{0/0}$\\[-1pt]{\fontsize{7}{8}\selectfont$[0.547,\,0.775]$}} & \shortstack[c]{$0.836^{0/0}$\\[-1pt]{\fontsize{7}{8}\selectfont$[0.755,\,0.909]^{**}$}} \\
Individual refit & VoltEDA Q2 & \shortstack[c]{$0.580^{0/0}$\\[-1pt]{\fontsize{7}{8}\selectfont$[0.554,\,0.605]^{**}$}} & \shortstack[c]{$0.637^{1/0}$\\[-1pt]{\fontsize{7}{8}\selectfont$[0.605,\,0.667]^{**}$}} & \shortstack[c]{$0.716^{1/0}$\\[-1pt]{\fontsize{7}{8}\selectfont$[0.687,\,0.747]^{**}$}} & \shortstack[c]{$0.689^{0/0}$\\[-1pt]{\fontsize{7}{8}\selectfont$[0.618,\,0.759]^{**}$}} & \shortstack[c]{$0.607^{0/0}$\\[-1pt]{\fontsize{7}{8}\selectfont$[0.487,\,0.727]$}} & \shortstack[c]{$0.777^{0/0}$\\[-1pt]{\fontsize{7}{8}\selectfont$[0.683,\,0.872]^{**}$}} \\
 & VoltEDA Q3 & \shortstack[c]{$0.583^{0/0}$\\[-1pt]{\fontsize{7}{8}\selectfont$[0.558,\,0.609]^{**}$}} & \shortstack[c]{$0.636^{1/0}$\\[-1pt]{\fontsize{7}{8}\selectfont$[0.604,\,0.667]^{**}$}} & \shortstack[c]{$0.714^{0/0}$\\[-1pt]{\fontsize{7}{8}\selectfont$[0.684,\,0.745]^{**}$}} & \shortstack[c]{$0.698^{0/0}$\\[-1pt]{\fontsize{7}{8}\selectfont$[0.628,\,0.766]^{**}$}} & \shortstack[c]{$0.617^{0/0}$\\[-1pt]{\fontsize{7}{8}\selectfont$[0.495,\,0.737]^{*}$}} & \shortstack[c]{$0.774^{0/0}$\\[-1pt]{\fontsize{7}{8}\selectfont$[0.680,\,0.867]^{**}$}} \\
\hline
 & cvxEDA & \shortstack[c]{$0.583^{0/0}$\\[-1pt]{\fontsize{7}{8}\selectfont$[0.554,\,0.611]^{**}$}} & \shortstack[c]{$0.659^{3/0}$\\[-1pt]{\fontsize{7}{8}\selectfont$[0.628,\,0.689]^{**}$}} & \shortstack[c]{$0.724^{1/0}$\\[-1pt]{\fontsize{7}{8}\selectfont$[0.693,\,0.755]^{**}$}} & \shortstack[c]{$0.657^{0/0}$\\[-1pt]{\fontsize{7}{8}\selectfont$[0.588,\,0.723]^{*}$}} & \shortstack[c]{$0.631^{0/0}$\\[-1pt]{\fontsize{7}{8}\selectfont$[0.514,\,0.745]$}} & \shortstack[c]{$0.722^{0/0}$\\[-1pt]{\fontsize{7}{8}\selectfont$[0.620,\,0.823]^{**}$}} \\
 & ospEDA & \shortstack[c]{$0.573^{0/0}$\\[-1pt]{\fontsize{7}{8}\selectfont$[0.548,\,0.599]^{*}$}} & \shortstack[c]{$0.616^{1/3}$\\[-1pt]{\fontsize{7}{8}\selectfont$[0.585,\,0.647]^{**}$}} & \shortstack[c]{$0.703^{0/0}$\\[-1pt]{\fontsize{7}{8}\selectfont$[0.673,\,0.734]^{**}$}} & \shortstack[c]{$0.719^{0/0}$\\[-1pt]{\fontsize{7}{8}\selectfont$[0.657,\,0.778]^{*}$}} & \shortstack[c]{$0.575^{0/0}$\\[-1pt]{\fontsize{7}{8}\selectfont$[0.463,\,0.687]$}} & \shortstack[c]{$0.757^{0/0}$\\[-1pt]{\fontsize{7}{8}\selectfont$[0.662,\,0.845]^{**}$}} \\
 & CDA & \shortstack[c]{$0.580^{0/0}$\\[-1pt]{\fontsize{7}{8}\selectfont$[0.553,\,0.607]^{*}$}} & \shortstack[c]{$0.649^{3/0}$\\[-1pt]{\fontsize{7}{8}\selectfont$[0.616,\,0.682]^{**}$}} & \shortstack[c]{$0.722^{1/0}$\\[-1pt]{\fontsize{7}{8}\selectfont$[0.694,\,0.753]^{**}$}} & \shortstack[c]{$0.721^{0/0}$\\[-1pt]{\fontsize{7}{8}\selectfont$[0.656,\,0.782]^{**}$}} & \shortstack[c]{$0.646^{0/0}$\\[-1pt]{\fontsize{7}{8}\selectfont$[0.530,\,0.759]^{*}$}} & \shortstack[c]{$0.810^{0/0}$\\[-1pt]{\fontsize{7}{8}\selectfont$[0.711,\,0.902]^{**}$}} \\
Benchmarks & DDA & \shortstack[c]{$0.569^{0/0}$\\[-1pt]{\fontsize{7}{8}\selectfont$[0.545,\,0.592]^{*}$}} & \shortstack[c]{$0.584^{0/4}$\\[-1pt]{\fontsize{7}{8}\selectfont$[0.556,\,0.612]^{*}$}} & \shortstack[c]{$0.677^{0/7}$\\[-1pt]{\fontsize{7}{8}\selectfont$[0.650,\,0.705]^{**}$}} & \shortstack[c]{$0.738^{0/0}$\\[-1pt]{\fontsize{7}{8}\selectfont$[0.681,\,0.792]^{*}$}} & \shortstack[c]{$0.521^{0/0}$\\[-1pt]{\fontsize{7}{8}\selectfont$[0.411,\,0.635]$}} & \shortstack[c]{$0.744^{0/0}$\\[-1pt]{\fontsize{7}{8}\selectfont$[0.644,\,0.835]^{**}$}} \\
 & sparsEDA & \shortstack[c]{$0.553^{0/0}$\\[-1pt]{\fontsize{7}{8}\selectfont$[0.536,\,0.571]^{*}$}} & \shortstack[c]{$0.579^{0/11}$\\[-1pt]{\fontsize{7}{8}\selectfont$[0.553,\,0.605]^{**}$}} & \shortstack[c]{$0.694^{0/2}$\\[-1pt]{\fontsize{7}{8}\selectfont$[0.668,\,0.722]^{**}$}} & \shortstack[c]{$0.624^{0/0}$\\[-1pt]{\fontsize{7}{8}\selectfont$[0.561,\,0.685]$}} & \shortstack[c]{$0.624^{0/0}$\\[-1pt]{\fontsize{7}{8}\selectfont$[0.533,\,0.716]$}} & \shortstack[c]{$0.700^{0/1}$\\[-1pt]{\fontsize{7}{8}\selectfont$[0.606,\,0.789]^{*}$}} \\
 & BayesianEDA & \shortstack[c]{$0.578^{0/0}$\\[-1pt]{\fontsize{7}{8}\selectfont$[0.554,\,0.604]^{*}$}} & \shortstack[c]{$0.640^{1/0}$\\[-1pt]{\fontsize{7}{8}\selectfont$[0.609,\,0.669]^{**}$}} & \shortstack[c]{$0.714^{0/0}$\\[-1pt]{\fontsize{7}{8}\selectfont$[0.684,\,0.745]^{**}$}} & \shortstack[c]{$0.753^{0/0}$\\[-1pt]{\fontsize{7}{8}\selectfont$[0.691,\,0.812]^{**}$}} & \shortstack[c]{$0.675^{0/0}$\\[-1pt]{\fontsize{7}{8}\selectfont$[0.564,\,0.783]^{*}$}} & \shortstack[c]{$0.868^{0/0}$\\[-1pt]{\fontsize{7}{8}\selectfont$[0.784,\,0.938]^{**}$}} \\
 & UDM & \shortstack[c]{$0.581^{0/0}$\\[-1pt]{\fontsize{7}{8}\selectfont$[0.552,\,0.610]^{*}$}} & \shortstack[c]{$0.664^{3/0}$\\[-1pt]{\fontsize{7}{8}\selectfont$[0.635,\,0.694]^{**}$}} & \shortstack[c]{$0.721^{0/0}$\\[-1pt]{\fontsize{7}{8}\selectfont$[0.687,\,0.755]^{**}$}} & \shortstack[c]{$0.774^{0/0}$\\[-1pt]{\fontsize{7}{8}\selectfont$[0.712,\,0.832]^{**}$}} & \shortstack[c]{$0.685^{0/0}$\\[-1pt]{\fontsize{7}{8}\selectfont$[0.587,\,0.782]^{*}$}} & \shortstack[c]{$0.884^{1/0}$\\[-1pt]{\fontsize{7}{8}\selectfont$[0.817,\,0.945]^{**}$}} \\
\hline\end{tabular*}\endgroup
\par\vspace{4pt}\noindent
\parbox{\textwidth}{\footnotesize Mean within-subject AUROC [95\% CI]. $n$: subjects; $s$: segments. Cold sham trials enter $-$. Superscript $a/b$: significant wins/losses against the other methods. Each bold method outperforms every nonbold method within that feature/contrast. Asterisks after CIs indicate trial-level LMER differences: $*p_{\rm Holm}<0.05$, $**p_{\rm Holm}<0.001$. UDM uses its forced-response phasic proxy. Wilcoxon--Pratt tests were performed with Holm correction ($p_{\mathrm{adj}}<0.05$).}
\end{table*}

\begin{figure}[!tbp]
\centering
\includegraphics[width=\columnwidth]{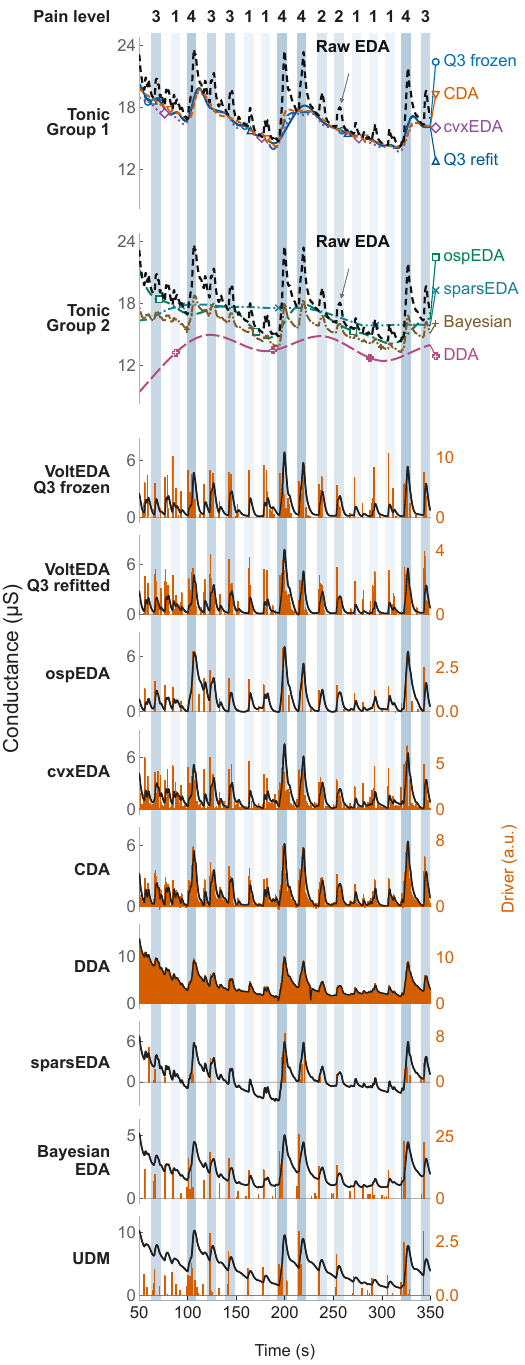}
\caption{BioVid Database decomposition example.
VoltEDA Q3 was selected as representative of VoltEDA.  Darker shading indicates a higher pain level.}
\label{fig:biovid_decomposition_all_methods}
\end{figure}

\begin{figure}[!tbp]
\centering
\includegraphics[width=\columnwidth]{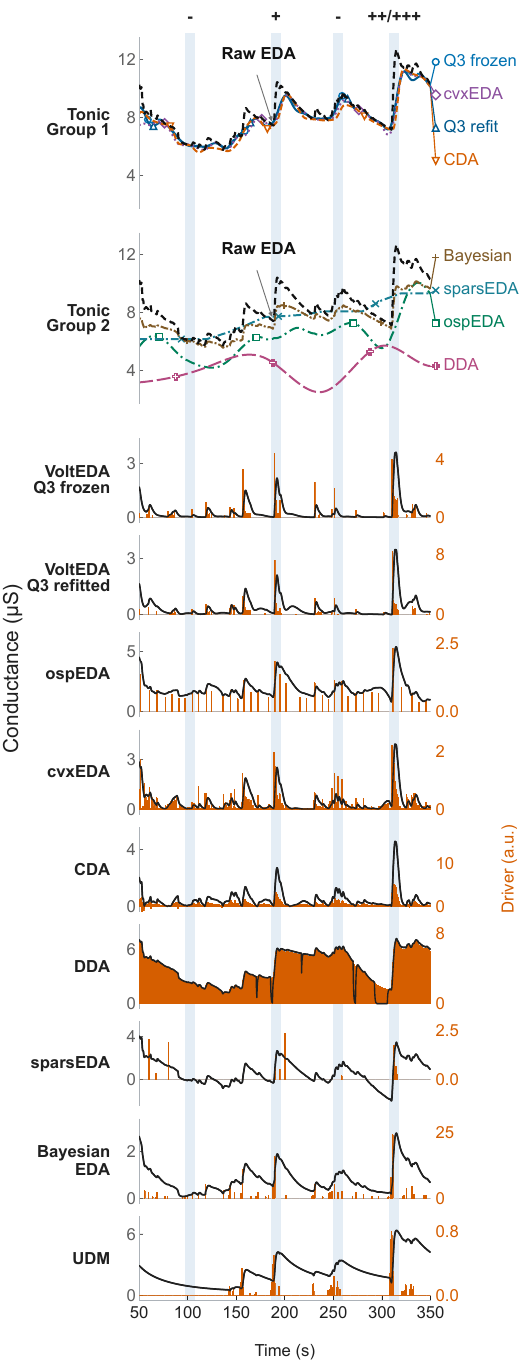}
\caption{Cold-test decomposition examples. VoltEDA Q3 was selected as representative of VoltEDA.}
\label{fig:cold_decomposition_all_methods}
\end{figure}

Figure~\ref{fig:biovid_decomposition_all_methods} compares VoltEDA Q3 and benchmark decompositions for one BioVid participant. Figure~\ref{fig:cold_decomposition_all_methods} shows the corresponding comparison for a Cold-test recording containing all three response categories.

\section{Discussion}
\label{sec:discussion}

We developed VoltEDA to decompose EDA into tonic and phasic components using a Volterra--Laguerre representation that allows nonlinear interactions among delayed driver inputs. The framework builds on earlier decomposition approaches: its sparse, nonnegative driver follows cvxEDA and sparsEDA~\cite{greco2016cvxeda,hernando2017feature}, and its spline-based tonic representation draws on cvxEDA~\cite{greco2016cvxeda}. The tonic second-derivative penalty was inspired by the regularized least-squares detrending approach of Choi et al.~\cite{choi2012development}. The nonlinear physiological model underlying BayesianEDA, particularly its description of state-dependent pore opening and sweat transport, provided further motivation for modeling nonlinear phasic dynamics~\cite{amin2022physiological}.

\subsection{Overall Decomposition Performance Relative to Benchmarks}

Synthetic recordings provide known tonic, phasic, and driver references, whereas real recordings capture physiological variability but lack component-level ground truth. Successful discrimination between stimulus or response levels also does not by itself establish accurate tonic--phasic separation. We therefore evaluated synthetic recovery together with real-data response-to-baseline contrast, driver sparsity, and within-subject discrimination.

Synthetic results provided the clearest evidence of VoltEDA's component-recovery advantages across noise levels. At 13~dB, sparsEDA and ospEDA achieved higher driver F1 than frozen Q2 and Q3. After removal of their final postprocessing steps~\cite{hernando2017feature,lee2026ospeda}, sparsEDA retained a higher median F1, whereas ospEDA's median F1 fell below those of both frozen variants. However, in the original evaluation, sparsEDA had a higher driver-area NRMSE than frozen Q2 and Q3, indicating less accurate recovery of the relative strengths of matched events.

In real data, VoltEDA showed higher response-to-baseline contrast at higher BioVid stimulation levels and better discrimination between some adjacent pain levels than several benchmarks. Fewer between-method differences were established in the Cold AUROC comparisons.

\subsection{Linear and Nonlinear Models}

The six VoltEDA variants combined three model orders with frozen-kernel and individually refitted inference. Q1 represents a linear driver-to-phasic relationship, whereas Q2 and Q3 add nonlinear contributions through products of Laguerre-filtered driver channels. These terms allow the phasic response to depend on driver amplitude and combinations of recent driver activity.

Q2 and Q3 exhibited first-order kernels with an initial rise and subsequent decay, whereas the Q1 kernel peaked at zero lag. The delayed rise in Q2 and Q3 is qualitatively consistent with the time required for sweat-gland activation and transport through the duct. During intraneural stimulation, Kunimoto et al. observed delayed skin-resistance responses and changes in response amplitude with repeated stimulation~\cite{kunimoto1991neuroeffector}. They suggested that duct filling or potentiation of sweat production could contribute to the delayed responses.

Higher-order terms can enhance or attenuate the phasic response, depending on current and past driver activity. This flexibility is relevant to the changes observed during repeated stimulation by Kunimoto et al. and to the findings of Nishiyama et al., who observed that individual glands sometimes failed to secrete after closely spaced sudomotor bursts~\cite{nishiyama2001irregular}. However, the learned kernels are phenomenological representations, and their individual features cannot be uniquely attributed to specific sweat-gland mechanisms. Further investigation is needed to clarify their physiological interpretation.

Reconstructing a gradually rising SCR with the Q1 kernel, which peaked at zero lag, may require driver activity to be distributed over a longer interval. In both datasets, frozen Q2 and Q3 showed significantly lower $F_{\mathrm{eff}}$ than both Q1 configurations. Although it does not establish the physiological accuracy of the estimated drivers, this greater sparsity is consistent with the assumption of sparse driver activity.

Q1 nevertheless produced useful real-data features. Phasic area summarizes activity over a response window and may remain informative despite differences in how individual responses are reconstructed. Thus, Q1's favorable response contrast and pain-level discrimination do not contradict the synthetic driver-recovery advantages of Q2 and Q3.

For the selected configurations, Q3 showed its clearest advantages in frozen-kernel component recovery under substantial noise and synthetic driver-event detection. These gains did not consistently extend to driver-area accuracy or real-data pain discrimination. Q2 remains a less computationally demanding alternative when its component-recovery performance is sufficient, whereas Q3 offers additional flexibility when component and event recovery are priorities.

\subsection{Frozen-Kernel Inference and Individual Refitting}

Frozen inference retains the kernels learned from synthetic training, whereas individual refitting adapts them to each recording. Keeping the kernels fixed reduces the number of recording-specific unknowns and prevents kernel adaptation to noise.

At 13~dB, frozen Q2 and Q3 were more robust than their refitted counterparts. These comparisons also involved different basis counts and ridge weights: the frozen configurations used $K=5$ and stronger higher-order penalties, whereas individual refitting used $K=4$ and equal ridge weights. The frozen settings may limit noise sensitivity, while refitting allows greater adaptation to recording-specific fluctuations.

The larger basis provided a richer representation of the shared kernels learned from 40 training recordings without adding recording-specific kernel parameters during frozen inference. For individual refitting, selecting $K=4$ may have helped control overfitting while retaining flexibility.

Refitted Q3 achieved significantly higher driver F1 than frozen Q3 at 33~dB, suggesting that individual refitting may improve event recovery when noise is relatively limited. The limited real-data gains may indicate that the trained kernels already captured useful response structure. In BioVid, refitted Q2 and Q3 had significantly higher $F_{\mathrm{eff}}$ than their frozen counterparts, indicating reduced driver sparsity after refitting.

These findings support frozen-kernel inference as a reasonable default when noise robustness and computational efficiency are priorities. Individual refitting provides an additional option when adaptation to recording-specific morphology is important.

\subsection{Limitations}

Although VoltEDA showed advantages in component recovery and driver F1 under several conditions, driver recovery remained challenging under substantial noise. At 13~dB, frozen Q2 and Q3 retained comparatively low component errors, but their median driver F1 scores were 0.250 and 0.270, respectively. Noise fluctuations can be represented by additional driver activity, while small true events may be suppressed by regularization or become difficult to distinguish from noise.

Reducing $\lambda_u$ from $0.01$ to $0.003$ increased median small-event recall in most configurations (Supplementary Table~\ref{tab:lambda_u_sensitivity}). However, it significantly increased phasic and tonic RMSE across all configurations and generally reduced driver F1 and increased driver-area NRMSE. Weaker regularization can retain more small responses while also permitting additional driver activity that does not improve recovery of the true components. The appropriate penalty therefore depends on the balance between sensitivity to small events and robustness of component recovery, particularly under noise.

Comparisons across methods are also affected by differences in how phasic components and drivers are defined. In our benchmark, sparsEDA's phasic component was obtained by subtracting its estimated tonic component from the observed EDA, preserving transient structure together with residual noise. Its phasic output was therefore not restricted to the reconstruction produced by its estimated driver. Methods also differ in their driver outputs: some produce continuous estimates, whereas others apply postprocessing to remove small or closely spaced events.

Our aim was to evaluate both phasic decomposition and driver estimation. We therefore retained each method's phasic estimate and native driver postprocessing in the main synthetic and stimulus-level analyses. Common event-matching rules were used for synthetic driver recovery. These results reflect the complete estimation pipelines, although our additional analysis examined the effect of removing the final postprocessing steps of sparsEDA and ospEDA on F1. For real-data $F_{\mathrm{eff}}$, driver estimates were evaluated before final postprocessing. Differences in driver definitions and estimation procedures nevertheless limit direct comparisons.

The synthetic generator simulated each event response independently and summed the resulting responses. Although individual responses depended nonlinearly on activation amplitude, the generator did not include a shared sweat-gland state through which earlier activations could modify subsequent responses. The synthetic evaluation therefore assessed component and driver recovery under nonlinear response variability and overlapping responses within the chosen generator family. Further validation is needed to determine whether the learned interactions capture history-dependent sweat-gland behavior in real recordings.

Computational cost increased with model order and was particularly pronounced for individual refitting, which repeatedly updates drivers, kernels, and tonic coefficients. Across models and datasets, median refitting times ranged from $0.20$ to $15$~s per minute of recording. Higher orders introduce additional kernel coefficients and feature products, while conditional local QP refinement adds data-dependent computation. Frozen inference avoids repeated kernel-estimation steps and had median runtimes of $0.017$--$0.62$~s/min, compared with $0.004$--$6.3$~s/min across the seven benchmarks. Computation times are summarized in Supplementary Appendix~\ref{app:computation_time}.

The model parameters and evaluation protocol were developed at 4~Hz, including the discrete kernel representation, Laguerre basis parameters, and other sampling-dependent numerical settings. Recordings acquired at other sampling rates must therefore be resampled to 4~Hz before applying the current VoltEDA settings. That said, a 4-Hz sampling rate is practical for many EDA applications. Previous spectral analysis reported that most EDA power was concentrated below 0.25~Hz under the investigated conditions~\cite{posada2016spectral}, and the Empatica E4 records EDA at 4~Hz~\cite{empatica2021e4data}. The ADInstruments GSR Amp used with PowerLab for the dental recordings incorporates a 1-Hz low-pass filter, and this cutoff is also commonly used in EDA preprocessing~\cite{posada2020innovations}. The cutoff is below the 2-Hz Nyquist frequency associated with 4-Hz sampling. Together, these considerations support 4~Hz for tonic--phasic EDA analysis under comparable bandwidth requirements.

\section{Conclusion}

We developed VoltEDA, a Volterra--Laguerre framework for joint tonic--phasic EDA decomposition and driver estimation. To the best of our knowledge, VoltEDA is the first Volterra--Laguerre framework for this task that can model a nonlinear driver-to-phasic relationship during inference. Evaluation against seven benchmark methods using synthetic recordings, experimental heat-pain data ($n=87$), and clinical dental-pain data ($n=103$) demonstrated advantages in synthetic component and driver recovery. In real recordings, VoltEDA achieved higher phasic response-to-baseline power ratios than several benchmarks and showed comparable or better pain-level discrimination in some comparisons.

The linear Q1 variant also provided useful real-data features. Q3 showed particularly strong synthetic component recovery with frozen kernels and advantages in driver detection, while Q2 combined lower computational cost with strong driver-area recovery. These findings support VoltEDA for pain-related EDA analysis and motivate further evaluation in affective computing applications, including stress and emotion assessment. In summary, refitted kernels may not be optimal when the data contain substantial noise. This limitation may be mitigated by pre-filtering the EDA signal using established noise-reduction techniques prior to kernel estimation~\cite{lee2026memory,hossain2022deep}.

\FloatBarrier

\section*{Acknowledgments}
The VoltEDA code and library will be made available on GitHub (\url{https://github.com/ykong-phd}) before final publication of this article. The authors used ChatGPT (OpenAI) to improve the grammar and readability of the manuscript and to assist with drafting and revising code; the authors reviewed and edited the text and code.

\begingroup
\makeatletter
\edef\@currentlabel{\arabic{table}}
\label{manuscript:table_count}
\edef\@currentlabel{\arabic{equation}}
\label{manuscript:equation_count}
\makeatother
\endgroup

\vspace{11pt}

\vfill

\clearpage
\makeatletter
\let\maketitle\arxivmaketitle
\let\@maketitle\arxivinternalmaketitle
\@IEEEusingpubidfalse
\def\@IEEEpubid{\relax}
\makeatother
\relpenalty=\arxivrelpenalty\relax
\binoppenalty=\arxivbinoppenalty\relax
\newcounter{arxivtableanchor}
\renewcommand{\theHtable}{\arabic{table}.\arabic{arxivtableanchor}}
\title{Supplementary Material for\\
VoltEDA: Nonlinear Electrodermal Activity Decomposition Using Volterra--Laguerre Modeling}
\author{Youngsun Kong, Yongbin Lee, I-Ping Chen, and Ki H Chon}
\markboth{Supplementary Material}{Supplementary Material}
\maketitle

\appendices
\setcounter{equation}{\getrefnumber{manuscript:equation_count}}
\setcounter{table}{\getrefnumber{manuscript:table_count}}
\section{Feature Matrix Construction and Coefficient Scaling}
\label{app:feature_scaling}

\subsection{Unique Monomials and Coefficient Conversion}

Products of Laguerre-filtered driver channels are invariant to permutations of their indices; for example, $x_i[n]x_j[n]=x_j[n]x_i[n]$. Therefore, coefficients associated with permutations of the same index tuple multiply the same monomial and contribute to the response through their sum. We retained each unique monomial once and represented its contribution using a combined coefficient.
Each monomial was indexed by a tuple of Laguerre basis indices $\boldsymbol j=(j_1,\ldots,j_q)$, ordered as \mbox{$0\leq j_1\leq\cdots\leq j_q<K$}.

The number of unique monomials, and hence combined coefficients, at order $q$ is
\begin{equation}
d_q=\binom{K+q-1}{q}.
\end{equation}
For example, with $K=5$, the first-, second-, and third-order kernels contain $d_1=5$, $d_2=15$, and $d_3=35$ unique coefficients, respectively. Models including all terms through maximum orders $Q=1$, $Q=2$, and $Q=3$ therefore contain $5$, $5+15=20$, and $5+15+35=55$ kernel coefficients, respectively.

The same response can be represented by a full symmetric coefficient tensor. Let $c^{(q)}_{\boldsymbol j}$ denote a coefficient in this symmetric expansion, and let $a^{(q)}_{\boldsymbol j}$ be the combined coefficient multiplying the corresponding unique monomial. Permutation multiplicities were absorbed into the combined coefficients:
\begin{equation}
\label{eq:unique_coefficients}
a^{(q)}_{\boldsymbol j}
=m_{\boldsymbol j}c^{(q)}_{\boldsymbol j},
\qquad
m_{\boldsymbol j}=\frac{q!}{\prod_{i=0}^{K-1}\nu_i!},
\end{equation}
where $\nu_i$ is the number of occurrences of basis index $i$ in $\boldsymbol j$, and $m_{\boldsymbol j}$ counts the distinct permutations of $\boldsymbol j$. For example, $a^{(2)}_{j_1,j_2}=2c^{(2)}_{j_1,j_2}$ for $j_1<j_2$, whereas $a^{(2)}_{j_1,j_1}=c^{(2)}_{j_1,j_1}$.
The vector $\mathbf a_q\in\mathbb R^{d_q}$ collects these combined coefficients. To reconstruct the full symmetric coefficient tensor, $a^{(q)}_{\boldsymbol j}/m_{\boldsymbol j}$ is assigned to each distinct permutation of $\boldsymbol j$.

\subsection{Feature Matrix Construction}

For a recording of $N$ samples, let $\boldsymbol\Phi_q(\mathbf u)\in\mathbb R^{N\times d_q}$ denote the unique-monomial feature matrix, with columns ordered as in $\mathbf a_q$. Its entries are
\begin{equation}
\label{eq:feature_matrix_entries}
\bigl(\boldsymbol\Phi_q(\mathbf u)\bigr)_{n,\boldsymbol j}
=\prod_{r=1}^{q}x_{j_r}[n],
\qquad n=0,\ldots,N-1.
\end{equation}
Each sample of the order-$q$ response is
\begin{equation}
\label{eq:unique_monomial_sum}
P_q[n]
=\sum_{0\leq j_1\leq\cdots\leq j_q<K}
a^{(q)}_{\boldsymbol j}
\prod_{r=1}^{q}x_{j_r}[n],
\end{equation}
giving the matrix representation
$\mathbf P_q(\mathbf u)=\boldsymbol\Phi_q(\mathbf u)\mathbf a_q$
in Eq.~\eqref{eq:compact_volterra}.

\subsection{Fixed Coefficient Scaling}

Fixed feature scales were used to account for differences in magnitude among linear and higher-order Laguerre features when applying ridge regularization.

We used a biexponential skin conductance response (SCR) reference of the form used in cvxEDA~\cite{supp-greco2016cvxeda}. The fast time constant was set to 0.7~s following that study, and the slow time constant was set to 3~s, the midpoint of the 2--4~s range considered in that study. The sampled reference was
\begin{equation}
\label{eq:scaling_reference}
r[\ell]\propto
e^{-\ell\Delta t/(3\,\mathrm{s})}
-e^{-\ell\Delta t/(0.7\,\mathrm{s})},
\qquad \ell=0,\ldots,L-1.
\end{equation}
The reference was normalized to unit discrete sum, $\sum_{\ell=0}^{L-1}r[\ell]=1$. The fitted Volterra kernels remained free to depart from this reference waveform.

The correspondence with the pore model follows from its constant-routing phasic pathway~\cite{supp-amin2022physiological}. Setting the pore-opening slope to $\alpha_i=0$ makes the routing fraction $\eta_p=\sigma(\beta_i)$ constant. Omitting the event index, the duct and phasic states satisfy
\begin{equation}
\label{eq:linear_pore_states}
\begin{aligned}
\dot d(t) &= -\frac{d(t)}{\tau_r}+u(t),\\
\dot s(t) &= -\frac{s(t)}{\tau_p}
             +\frac{\eta_p}{\tau_r}d(t).
\end{aligned}
\end{equation}

For a unit impulse $u(t)=\delta(t)$ applied to zero pre-impulse states, the duct state increases to $d(0^+)=1$, where $\delta(t)$ denotes the Dirac delta. For $t>0$, the input is zero, so $\dot d(t)=-d(t)/\tau_r$, with solution $d(t)=e^{-t/\tau_r}$.

Solving the second state equation with $s(0)=0$ using the integrating factor $e^{t/\tau_p}$ gives the phasic impulse response $h_P(t)=s(t)$, up to a constant conductance gain:
\begin{equation}
\label{eq:linear_pore_impulse}
\begin{aligned}
h_P(t)
&=\frac{\eta_p}{\tau_r}
  \int_0^t e^{-(t-v)/\tau_p}e^{-v/\tau_r}\,dv\\
&=\frac{\eta_p\tau_p}{\tau_p-\tau_r}
  \left(e^{-t/\tau_p}-e^{-t/\tau_r}\right),
\end{aligned}
\end{equation}
where $t\geq0$ and $\tau_p>\tau_r>0$. Choosing $\tau_r=0.7$~s and $\tau_p=3$~s and sampling at $t=\ell\Delta t$ gives the biexponential shape in Eq.~\eqref{eq:scaling_reference}.

We approximated the normalized reference $r[\ell]$ using the $K$ Laguerre basis functions:
\begin{equation}
h_{\mathrm{ref}}[\ell]
=\sum_{j=0}^{K-1}w_j b_j[\ell],
\end{equation}
where $w_j$ are reference-projection coefficients. The coefficients were estimated by solving the following convex quadratic program using CVXOPT:
\begin{equation}
\begin{aligned}
\min_{\mathbf w}\quad&
\frac12\sum_{\ell=0}^{L-1}
\left(h_{\mathrm{ref}}[\ell]-r[\ell]\right)^2\\
\text{subject to}\quad&
h_{\mathrm{ref}}[\ell]\geq0,
\quad \ell=0,\ldots,L-1,\\
&\sum_{\ell=0}^{L-1}h_{\mathrm{ref}}[\ell]=1.
\end{aligned}
\end{equation}

The reference driver impulse amplitude was defined as $A_{\mathrm{ref}}=(\max_{\ell}h_{\mathrm{ref}}[\ell])^{-1}$. An impulse of amplitude $A_{\mathrm{ref}}$ therefore produces a unit-peak response through the first-order reference kernel $h_{\mathrm{ref}}$ in standardized output coordinates. The corresponding Laguerre-filtered channels were $x^{\mathrm{ref}}_j[\ell]=A_{\mathrm{ref}}b_j[\ell]$.

For each unique index tuple $\boldsymbol j$, we assigned a positive feature scale $s^{(q)}_{\boldsymbol j}$ based on the peak absolute magnitude of the corresponding reference feature. These scales were collected in the diagonal matrix $\mathbf S_q\in\mathbb R^{d_q\times d_q}$:
\begin{equation}
\label{eq:feature_scale}
\begin{aligned}
s^{(q)}_{\boldsymbol j}
&=\max\!\left\{10^{-12},\,
\max_{0\leq\ell<L}
\left|\prod_{r=1}^{q}x^{\mathrm{ref}}_{j_r}[\ell]\right|\right\},
\\
\mathbf S_q&=\operatorname{diag}
\bigl(s^{(q)}_{\boldsymbol j}\bigr).
\end{aligned}
\end{equation}
The same reference waveform was used for all initialization starts, and the scales were held fixed during optimization. The numerical floor $10^{-12}$ ensures that $\mathbf S_q$ is invertible.

Using this matrix, we defined the scaled coefficients and feature matrix as
\begin{equation}
\label{eq:coefficient_scaling}
\boldsymbol\beta_q=\mathbf S_q\mathbf a_q,
\qquad
\widetilde{\boldsymbol\Phi}_q(\mathbf u)
=\boldsymbol\Phi_q(\mathbf u)\mathbf S_q^{-1}.
\end{equation}
Equation~\eqref{eq:compact_volterra} then becomes
\begin{equation}
\mathbf P_q(\mathbf u,\boldsymbol\beta_q)
=\widetilde{\boldsymbol\Phi}_q(\mathbf u)
\boldsymbol\beta_q.
\end{equation}
The ridge penalty in Eq.~\eqref{eq:optimization} acts on $\boldsymbol\beta_q$, so the reference scaling also determines the regularization of $\mathbf a_q$.
\section{Augmented-Lagrangian Driver Optimization}
\label{app:augmented_lagrangian}

This appendix describes the augmented-Lagrangian (AL) formulation, solver settings, and local feasibility refinement used in the driver step in Algorithm~\ref{alg:voltedadriver}. The kernel coefficients $\boldsymbol\beta$ were held fixed during each driver solve. Let $f(\mathbf u)$ denote the unaugmented driver objective obtained from Eq.~\eqref{eq:optimization}, with the tonic coefficients optimized analytically for each candidate driver and terms constant in $\mathbf u$ omitted.
For brevity, let $\mathbf P(\mathbf u)=\mathbf P(\mathbf u,\boldsymbol\beta)$ denote the total phasic response in standardized output coordinates. The constraints were $\mathbf u\geq\mathbf0$ and $\mathbf P(\mathbf u)\geq\mathbf0$.

\subsection{AL Formulation and Updates}

To enforce phasic nonnegativity, we used the Powell--Hestenes--Rockafellar augmented-Lagrangian formulation~\cite{supp-rockafellar1973dual}:
\begin{equation}
\label{eq:driver_augmented_objective}
\begin{aligned}
\mathcal L_\rho(\mathbf u;\boldsymbol\mu)
&=f(\mathbf u)\\
&\quad+\frac{
\left\|[\boldsymbol\mu-\rho\mathbf P(\mathbf u)]_+\right\|_2^2
-\|\boldsymbol\mu\|_2^2}{2\rho N},
\end{aligned}
\end{equation}
where $[\cdot]_+$ denotes the elementwise operation $[x]_+=\max\{x,0\}$, $\boldsymbol\mu\geq\mathbf0$ contains the inequality multipliers, and $\rho>0$ is the penalty parameter. The factor $1/N$ matches the recording-length normalization of the driver objective.

Let $r$ index the AL stages within one driver solve. Each solve started from the current driver, with $\boldsymbol\mu^{(0)}=\mathbf0$ and $\rho_0=10$. At stage $r$, \mbox{L-BFGS-B} approximately solved
\begin{equation}
\label{eq:driver_al_inner_update}
\mathbf u^{(r+1)}
\approx\operatorname*{arg\,min}_{\mathbf u\geq0}
\mathcal L_{\rho_r}(\mathbf u;\boldsymbol\mu^{(r)}).
\end{equation}
Thus, driver nonnegativity was enforced through optimizer bounds, while phasic nonnegativity was incorporated into the augmented objective. After each L-BFGS-B call, the multipliers were updated as
\begin{equation}
\label{eq:driver_al_multiplier_update}
\boldsymbol\mu^{(r+1)}
=\left[\boldsymbol\mu^{(r)}
-\rho_r\mathbf P(\mathbf u^{(r+1)})\right]_+.
\end{equation}
The maximum phasic-constraint violation was
\begin{equation}
\label{eq:driver_al_violation}
v^{(r+1)}
=\max\!\left\{0,-\min_n P_n(\mathbf u^{(r+1)})\right\}.
\end{equation}
If the stopping conditions were not met, the penalty
was updated based on the change in violation between
successive AL stages:
\begin{equation}
\label{eq:driver_al_penalty_update}
\rho_{r+1}=
\begin{cases}
10\rho_r,&v^{(r+1)}>0.5v^{(r)},\\
\rho_r,&\text{otherwise}.
\end{cases}
\end{equation}
The penalty increased tenfold when the maximum violation failed to decrease by at least half. 

\subsection{Solver Settings and AL Termination}

In shared-kernel training, frozen-kernel inference, and individual-recording refitting, the driver solver operated in scaled coordinates $\mathbf u_{\mathrm{scaled}}=\mathbf u/s$.
Before each driver solve, the scale $s$ was computed from the peak absolute magnitude of the current first-order kernel:
\begin{equation}
\label{eq:driver_al_parameter_scale}
s=\frac{1}{\max\!\left\{10^{-12},
\max_{0\leq\ell<L}|h_1[\ell]|\right\}}.
\end{equation}
Here, $h_1$ is the first-order kernel in standardized output coordinates.
The scale normalized the driver's first-order effect across kernel sets and was held fixed during each driver solve.
When the kernel peak exceeded the numerical floor, a unit impulse in $\mathbf u_{\mathrm{scaled}}$ produced a first-order phasic response with unit peak absolute magnitude.

Each \mbox{L-BFGS-B} call minimized $N\mathcal L_{\rho_r}(s\mathbf u_{\mathrm{scaled}};\boldsymbol\mu^{(r)})$ subject to $\mathbf u_{\mathrm{scaled}}\geq0$.
The function tolerance was $10^{-12}$, and the projected-gradient tolerance in $\mathbf u_{\mathrm{scaled}}$ coordinates was $s\times10^{-5}$.

Each \mbox{L-BFGS-B} call was limited to 100 iterations. Each driver solve was limited to 20 AL stages and a total of 1,000 \mbox{L-BFGS-B} iterations across all calls.

An AL solve was considered converged only when \mbox{L-BFGS-B} met either the function tolerance or the projected-gradient tolerance specified above, and the
following two conditions held:
\begin{equation}
\label{eq:driver_al_stopping}
\begin{aligned}
v^{(r+1)}&\leq\varepsilon_P/2,\\
\max_n\left|\mu_n^{(r+1)}
P_n(\mathbf u^{(r+1)})\right|&\leq10^{-5}
\end{aligned}
\end{equation}
where $\varepsilon_P=10^{-8}$ in standardized output units. The first condition uses half the tolerance used to trigger local refinement. The second checks approximate complementarity between the multipliers and phasic response.
Otherwise, the AL solve continued until an AL-stage or iteration limit was reached. The final AL iterate formed the initial driver proposal.

\subsection{Local Feasibility Refinement}
\label{app:local_feasibility_refinement}

The AL solve promoted total-phasic nonnegativity but could leave residual constraint violations. Local feasibility refinement was applied when
\begin{equation}
\label{eq:refinement_trigger}
\min_n P_n(\mathbf u,\boldsymbol\beta)<-\varepsilon_P.
\end{equation}
The tolerance $\varepsilon_P=10^{-8}$ avoided triggering refinement for negligible negative values arising from finite-precision arithmetic and solver tolerances.

To reduce any remaining violations, we used a two-step approach within each of at most 20 iterations: (1) a local QP computed a correction to the current driver estimate, and (2) a backtracking procedure evaluated the correction and reduced it if necessary~\cite{supp-boyd2004convex}.

In the first step, the local QP was solved using \mbox{CVXOPT} in the same scaled driver coordinates as the preceding AL solve. The kernel coefficients and scale $s$ remained fixed during refinement. For clarity, the following equations are expressed in the original driver coordinates $\mathbf u$.
Because the phasic response can depend nonlinearly on the driver, we used a first-order approximation around the current driver estimate to construct a linear constraint:
\begin{equation}
\label{eq:sparse_local_qp_linear_constraints}
\mathbf P(\mathbf u)
+\mathbf J_P(\mathbf u)\,\delta\mathbf u
\geq-\frac{\varepsilon_P}{2}\mathbf1,
\end{equation}
where $\delta\mathbf u$ is the proposed correction, giving the candidate driver $\mathbf u+\delta\mathbf u$,
and $\mathbf J_P(\mathbf u)$ is the phasic Jacobian, with entries $[\mathbf J_P]_{nm}=\partial P_n/\partial u_m$ evaluated at the current driver.
The product $\mathbf J_P(\mathbf u)\delta\mathbf u$ approximates the change in the phasic response. With $\mathbf u$ and its Jacobian fixed, the constraint is linear in $\delta\mathbf u$. Each QP also enforced the nonnegative driver bound $\mathbf u+\delta\mathbf u\geq\mathbf0$.

As defined above, $f(\mathbf u)$ is the unaugmented driver objective with the kernels fixed and the tonic coefficients optimized analytically for each candidate driver. For the local QP, we used $Nf(\mathbf u)$, where $N$ is the number of recording samples. Multiplying the entire objective by $N$ removes the averaging from the fitting term and matches the scale of the curvature approximation described below.

We constructed a local quadratic approximation to $Nf(\mathbf u+\delta\mathbf u)$ using a positive diagonal approximation $\mathbf D$ to the Hessian of $Nf$:
\begin{equation}
\label{eq:driver_refinement_qp_objective}
\begin{gathered}
\begin{aligned}
Nf(\mathbf u+\delta\mathbf u)
&\approx Nf(\mathbf u)\\
&\quad+N\nabla f(\mathbf u)^\top\delta\mathbf u\\
&\quad+\frac12\delta\mathbf u^\top
\mathbf D\,\delta\mathbf u,
\end{aligned}
\\[4pt]
\text{therefore,}\quad
\min_{\delta\mathbf u}\quad
N\nabla f(\mathbf u)^\top\delta\mathbf u
+\frac12\delta\mathbf u^\top\mathbf D\,\delta\mathbf u.
\end{gathered}
\end{equation}
The QP was subject to Eq.~\eqref{eq:sparse_local_qp_linear_constraints} and the nonnegative driver bound.

To construct $\mathbf D$, we used a diagonal Gauss--Newton-type curvature approximation. Gauss--Newton methods approximate least-squares curvature using Jacobian products~\cite{supp-nocedal2006numerical}. We retained the diagonal entries of $\mathbf J_P^\top\mathbf J_P$ and imposed a positive numerical floor:
\begin{equation}
\label{eq:driver_refinement_curvature}
\begin{aligned}
\mathbf D
&=\operatorname{diag}(d_0,\ldots,d_{N-1}),\\
d_m
&=\max\!\left\{\varepsilon_D,
[\mathbf J_P(\mathbf u)^\top
 \mathbf J_P(\mathbf u)]_{mm}\right\}.
\end{aligned}
\end{equation}
Each diagonal entry sums the squared sensitivities of all phasic samples to one driver sample, subject to the positive floor $\varepsilon_D$. This floor ensured that $\mathbf D$ was positive definite and the local QP was strictly convex.
The curvature floor was $10^{-12}$ in the solver's $\mathbf u_{\mathrm{scaled}}$ coordinates. In Eq.~\eqref{eq:driver_refinement_curvature}, expressed in the original $\mathbf u$ coordinates, this corresponds to $\varepsilon_D=10^{-12}/s^2$, where $s$ is the driver-scaling factor used in the preceding AL solve.

In the second step, the full candidate update $\mathbf u+\delta\mathbf u$ was substituted into the Volterra model to recompute the total phasic response. If the candidate was not accepted, backtracking repeatedly halved the correction and evaluated the resulting candidate~\cite{supp-boyd2004convex}. At most 60 candidates were evaluated per QP step, including the initial full update.
After an update was accepted, the next QP was constructed at the updated driver estimate. If no candidate was accepted, refinement terminated.

While the current solution was infeasible, a candidate was accepted only if it reduced the maximum phasic constraint violation measured relative to $\varepsilon_P$. During this feasibility-restoration phase, the objective could increase. Once the current solution was feasible, accepted updates preserved feasibility and did not increase the objective within numerical tolerance.
Refinement could terminate before feasibility was restored. During training and individual refitting, the driver proposal was then evaluated using the outer acceptance criteria in Appendix~\ref{app:outer_acceptance_stopping}. 

\section{Kernel--Tonic Quadratic Optimization}
\label{app:kernel_tonic_qp}

This appendix describes the kernel--tonic update in Algorithms~\ref{alg:voltedatraining} and~\ref{alg:voltedarefit}. The accepted or retained driver was held fixed throughout this update. We first present the single-recording formulation and then extend it to shared-kernel training. The recording and component outputs are expressed in the standardized coordinates used in Eq.~\eqref{eq:optimization}.

For the scaled kernel coefficient vector $\boldsymbol\beta$ used in the main text, define
\begin{equation}
\label{eq:kernel_qp_features}
\begin{aligned}
\mathbf F
&=\bigl[\boldsymbol\Phi_1(\mathbf u)\mathbf S_1^{-1}
\;\cdots\;
\boldsymbol\Phi_Q(\mathbf u)\mathbf S_Q^{-1}\bigr],\\
\mathbf P&=\mathbf F\boldsymbol\beta.
\end{aligned}
\end{equation}
The feature matrix $\mathbf F$ is known because the driver is fixed. Define $\mathbf C=\mathbf D_2\mathbf B$, and let $\boldsymbol\Lambda$ be block diagonal with blocks $\lambda_q\mathbf I_{d_q}$, where $d_q$ is the number of coefficients at order $q$. Omitting the constant driver penalty, the joint objective is
\begin{equation}
\label{eq:kernel_tonic_quadratic_objective}
\begin{aligned}
\mathcal J_{\rm KT}(\boldsymbol\beta,\mathbf c)
&=\frac{1}{2N}
\|\tilde{\mathbf y}-\mathbf F\boldsymbol\beta-\mathbf B\mathbf c\|_2^2\\
&\quad+\frac{\lambda_T}{2(N-2)}\|\mathbf C\mathbf c\|_2^2
+\frac12\boldsymbol\beta^\top\boldsymbol\Lambda\boldsymbol\beta.
\end{aligned}
\end{equation}

\subsection{Analytical Tonic Elimination}

For any candidate $\boldsymbol\beta$, the optimal tonic coefficients satisfy the linear system obtained by setting the derivative of Eq.~\eqref{eq:kernel_tonic_quadratic_objective} with respect to $\mathbf c$ to zero:
\begin{equation}
\label{eq:kernel_tonic_normal_system}
\mathbf A\widehat{\mathbf c}(\boldsymbol\beta)
=\mathbf b_0-\mathbf G\boldsymbol\beta,
\end{equation}
where
\begin{equation}
\label{eq:kernel_tonic_normal_matrices}
\begin{aligned}
\mathbf A
&=\frac{\mathbf B^\top\mathbf B}{N}
+\frac{\lambda_T}{N-2}\mathbf C^\top\mathbf C,\\
\mathbf b_0&=\frac{\mathbf B^\top\tilde{\mathbf y}}{N},
\qquad
\mathbf G=\frac{\mathbf B^\top\mathbf F}{N}.
\end{aligned}
\end{equation}
With the driver fixed, $\mathbf A$, $\mathbf b_0$, and $\mathbf G$ remain constant while $\boldsymbol\beta$ varies.
To obtain $\widehat{\mathbf c}(\boldsymbol\beta)$ without solving Eq.~\eqref{eq:kernel_tonic_normal_system} again for every candidate $\boldsymbol\beta$, we first computed the reference tonic coefficient vector $\mathbf c_0$ and the auxiliary matrix $\mathbf M$ using Cholesky factorization. The optimal tonic coefficients can then be expressed as
\begin{equation}
\label{eq:kernel_tonic_affine_recovery}
\begin{aligned}
\mathbf A\mathbf c_0&=\mathbf b_0,
\qquad \mathbf A\mathbf M=\mathbf G,\\
\widehat{\mathbf c}(\boldsymbol\beta)
&=\mathbf c_0-\mathbf M\boldsymbol\beta.
\end{aligned}
\end{equation}

Here, $\mathbf c_0$ is the reference tonic coefficient vector obtained analytically from Eq.~\eqref{eq:kernel_tonic_quadratic_objective} with the modeled phasic contribution omitted. The term $\mathbf M\boldsymbol\beta$ gives the coefficients of the regularized spline fit to the modeled phasic response $\mathbf F\boldsymbol\beta$, using the same smoothness penalty.

Substituting this expression into the objective leaves a QP in the kernel coefficients alone.

\subsection{Reduced Kernel QP and Tonic Recovery}

After substitution and omission of terms constant in $\boldsymbol\beta$, the reduced quadratic has Hessian $\mathbf H$ and linear coefficient $\mathbf q$:
\begin{equation}
\label{eq:reduced_kernel_quadratic_matrices}
\begin{aligned}
\mathbf H
&=\frac{\mathbf F^\top\mathbf F}{N}
-\mathbf G^\top\mathbf M+\boldsymbol\Lambda,\\
\mathbf q
&=-\frac{\mathbf F^\top\tilde{\mathbf y}}{N}
+\mathbf G^\top\mathbf c_0.
\end{aligned}
\end{equation}
Here, $\mathbf H$ is the exact Hessian of the reduced quadratic objective. The kernel update solved
\begin{equation}
\label{eq:reduced_kernel_qp}
\begin{aligned}
\min_{\boldsymbol\beta}\quad
&\frac12\boldsymbol\beta^\top\mathbf H\boldsymbol\beta
+\mathbf q^\top\boldsymbol\beta,\\
\text{subject to}\quad
&\mathbf F\boldsymbol\beta\geq\mathbf0,\\
&\sum_{\ell=0}^{L-1}h_1[\ell;\boldsymbol\beta_1]=1.
\end{aligned}
\end{equation}

The phasic nonnegativity requirement contains one constraint per recording sample, $P_n\geq0$. To reduce computation, we used constraint generation~\cite{supp-lin2022augmented,supp-joachims2009cutting}, adding constraints in batches rather than including all sample constraints in the initial QP. After each solve, we computed the proposed phasic response at every sample. If violations exceeded the numerical tolerance, we added constraints for up to 128 samples with the largest violations and solved the QP again. Each kernel--tonic update was limited to a cumulative total of 500 \mbox{CVXOPT} iterations across all QP solves. In principle, an optimal solution of a reduced QP that satisfies all omitted constraints is also optimal for the full QP.

For the kernel proposal $\boldsymbol\beta_{\rm new}$, the tonic coefficients and components were recovered as
\begin{equation}
\label{eq:kernel_tonic_recovered_components}
\begin{aligned}
\mathbf c_{\rm new}&=\mathbf c_0-\mathbf M\boldsymbol\beta_{\rm new},\\
\mathbf T_{\rm new}&=\mathbf B\mathbf c_{\rm new},
\qquad
\mathbf P_{\rm new}=\mathbf F\boldsymbol\beta_{\rm new}.
\end{aligned}
\end{equation}
The kernel--tonic proposal was then evaluated using the original objective and applicable constraints. The acceptance criteria and retention of the previous state are described in Appendix~\ref{app:outer_acceptance_stopping}.

\subsection{Shared-Kernel Training}

For $R$ training recordings, let $N_r$ and $\tilde{\mathbf y}_r$ denote the number of samples and standardized observations for recording $r$, respectively. During the kernel--tonic update, each recording's driver was held fixed. Each recording had its own feature matrix $\mathbf F_r$, spline matrix $\mathbf B_r$, curvature matrix $\mathbf C_r=\mathbf D_{2,r}\mathbf B_r$, and tonic coefficient vector $\mathbf c_r$, while the kernel coefficients $\boldsymbol\beta$ were shared across recordings.

Omitting the constant driver penalties, the pooled kernel--tonic objective was
\begin{equation}
\label{eq:shared_kernel_tonic_objective}
\begin{aligned}
\mathcal J_{\rm KT}^{\rm shared}
&=\frac{1}{2\sum_{r=1}^{R}N_r}
\sum_{r=1}^{R}
\|\tilde{\mathbf y}_r-\mathbf F_r\boldsymbol\beta
-\mathbf B_r\mathbf c_r\|_2^2\\
&\quad+\frac{\lambda_T}{2\sum_{r=1}^{R}(N_r-2)}
\sum_{r=1}^{R}\|\mathbf C_r\mathbf c_r\|_2^2
+\frac12\boldsymbol\beta^\top\boldsymbol\Lambda\boldsymbol\beta.
\end{aligned}
\end{equation}

The residual term was normalized by the total number of samples, and the tonic penalty was normalized by the total number of within-recording second differences. The shared kernel ridge penalty was included once.

The tonic coefficients were eliminated separately for each recording using Cholesky factorization, with the tonic smoothness penalty applied within each recording. The resulting contributions were pooled into a single shared kernel QP. The phasic nonnegativity constraint was applied to each recording, and the tonic coefficients were recovered after solving the QP.
\section{Outer Block Acceptance and Termination}
\label{app:outer_acceptance_stopping}

\subsection{Outer Block Acceptance}

For shared-kernel training and individual refitting, each outer iteration consisted of a driver step followed by a kernel--tonic step. 
The driver step also produced the corresponding tonic coefficients. 
Each proposed driver--tonic or kernel--tonic update was accepted only if it satisfied the applicable constraints and did not increase the original objective beyond numerical tolerance.
Let $\mathcal J_{\mathrm{old}}$ and $\mathcal J_{\mathrm{cand}}$ denote the objective values for the current accepted state and the proposed state, respectively. The objective acceptance condition was
\begin{equation}
\label{eq:outer_objective_acceptance}
\mathcal J_{\mathrm{cand}}
\leq\mathcal J_{\mathrm{old}}
+\max\!\left\{10^{-12},10^{-12}|\mathcal J_{\mathrm{old}}|\right\}.
\end{equation}
This tolerance permits negligible objective increases that may arise from finite-precision calculations, reducing the chance that numerically equivalent updates are rejected. 

The acceptance checks required $\mathbf u\geq\mathbf0$, $\min_n P_n\geq-10^{-8}$ in standardized units, and a first-order kernel whose sampled values summed to 1 within $10^{-8}$.
Rejected proposals left the previous driver--tonic or kernel--tonic pair unchanged. When a driver proposal was rejected, the kernel--tonic update was still attempted using the retained driver.

During shared training, each recording's driver--tonic proposal was first tested separately using its recording-specific objective and applicable constraints. The accepted pairs were then combined, and the pooled objective was checked using Eq.~\eqref{eq:outer_objective_acceptance}. If this check failed, locally accepted pairs whose recording-specific objectives had increased were reverted. %

\subsection{Convergence and Termination}

Changes in the objective and model parameters were used to assess convergence and stagnation. Let $\mathcal J^{(k)}$ denote the accepted objective after outer iteration $k$. A small objective change required
\begin{equation}
\label{eq:outer_relative_decrease}
\left|\mathcal J^{(k)}-\mathcal J^{(k-1)}\right|
<
10^{-5}\max\!\left\{
|\mathcal J^{(k-1)}|,10^{-12}
\right\}.
\end{equation}

Let $\mathbf z$ denote the kernel coefficient vector or a recording's driver or tonic coefficient vector. For each of these vectors, a small change required
\begin{equation}
\label{eq:outer_parameter_change}
\operatorname{RMS}(\mathbf z^{(k)}-\mathbf z^{(k-1)})
\leq10^{-8}+10^{-3}\,
\operatorname{RMS}(\mathbf z^{(k-1)}),
\end{equation}
where $\operatorname{RMS}$ denotes root mean square. The absolute and relative tolerances were $10^{-8}$ and $10^{-3}$, respectively.

The procedure stopped upon convergence when both small-change conditions held, all update proposals were accepted, and the driver and kernel--tonic solvers terminated successfully.

It also stopped after 10 consecutive outer iterations satisfying both small-change conditions with a feasible accepted state, without requiring the solvers to terminate successfully. A separate rule stopped the procedure after 10 consecutive outer iterations with exactly unchanged drivers, kernel coefficients, tonic coefficients, and objective, regardless of feasibility.

The procedure stopped immediately after an outer iteration in which neither the driver nor the kernel--tonic update was accepted, or after reaching 500 outer iterations.
\section{Synthetic Data Generation}
\label{app:synthetic_data}

Synthetic phasic activity was generated using nonlinear sigmoid pore-opening dynamics adapted from Amin and Faghih~\cite{supp-amin2022physiological}. In their study, these equations were linearized for Bayesian inference, whereas we retained the pore model's nonlinearity in the synthetic generator. For a driver impulse of area $a_i$ at time $t_i$, the duct state $d_i(t)$ and fast phasic state $s_i(t)$ are described in Eq.~\eqref{eq:synthetic_pore_generator}.
\begin{equation}
\label{eq:synthetic_pore_generator}
\begin{aligned}
\dot d_i(t) &= -\frac{d_i(t)}{\tau_{r,i}} + a_i\delta(t-t_i),\\
\dot s_i(t) &= -\frac{s_i(t)}{\tau_{p,i}}
+ \frac{d_i(t)}{\tau_{r,i}}\sigma\!\left(\alpha_i d_i(t)+\beta_i\right),\\
P_{\mathrm{syn}}(t) &= G\sum_i s_i(t),
\qquad \sigma(z)=\frac{1}{1+e^{-z}}.
\end{aligned}
\end{equation}
The states were zero before each event. %
The sigmoid specifies the fraction of duct outflow routed through the pore pathway into the fast state. Impulse areas were sampled log-uniformly over $[0.01,3]$ in normalized duct-input units. Time constants were sampled independently as $\tau_{r,i}\sim\mathcal U(0.6,0.8)$~s and $\tau_{p,i}\sim\mathcal U(2,4)$~s. A common gain $G\approx2.184$ set the sampled peak of a unit-area reference response ($\alpha=\beta=0$, $\tau_r=0.7$~s, $\tau_p=3$~s) to $0.7~\mu\mathrm S$ at 4~Hz. Under these reference parameters, the input-area range corresponds to peak amplitudes of $0.007$--$2.1~\mu\mathrm S$. Across all generated training and validation events, the sampled parameters yielded isolated, noise-free SCR peaks of approximately $0.0033$--$3.46~\mu\mathrm S$ due to variation in the pore-routing parameters and time constants; overlapping responses can produce larger summed phasic amplitudes.

To introduce response variability, the fraction of duct outflow entering the pore-opening pathway at zero duct
state was sampled uniformly between 25\% and 75\%. This fraction was allowed to increase with duct filling. The upper limit at the reference duct state $d_{\mathrm{ref}}=3$ varied from approximately 50\% to 90\%, depending on the fraction at zero duct state. This was implemented by allowing a maximum one-unit increase in the sigmoid input, yielding upper limits of 47.5\% and 89.1\% for starting fractions of 25\% and 75\%, respectively.

Let $b_i$ and $r_i$ denote the fractions at zero and reference duct states, respectively. The sigmoid parameters were then obtained as
\begin{equation}
\label{eq:synthetic_routing_parameters}
\begin{aligned}
b_i &\sim \mathcal U(0.25,0.75),\\
\beta_i &= \operatorname{logit}(b_i),\\
r_i\mid\beta_i &\sim
\mathcal U\!\left(\sigma(\beta_i),\sigma(\beta_i+1)\right),\\
\alpha_i &=
\frac{\operatorname{logit}(r_i)-\beta_i}{d_{\mathrm{ref}}}.
\end{aligned}
\end{equation}
Here, $\operatorname{logit}(z)=\ln[z/(1-z)]$, and $d_{\mathrm{ref}}=3$ equals the maximum impulse area. These chosen parameter values imply $\alpha_i\in[0,1/3]$ and $\beta_i\in[-\ln3,\ln3]$. Parameters were fixed throughout each event response and varied across events.

Event onsets were generated in a shuffled sequence of 120-s blocks, each with a hazard rate of 0.05, 0.10, or 0.20~Hz. A minimum interval of 1~s was enforced between events.

The tonic component was generated independently as a baseline offset sampled uniformly from $[3,6]~\mu\mathrm S$ plus natural cubic-spline drift. 
Eight knots were evenly spaced across each recording. %

The drift values at the knots were sampled independently from a zero-mean Gaussian distribution with a standard deviation of $0.15~\mu\mathrm S$, yielding tonic-signal standard deviations of $0.054$--$0.200~\mu\mathrm S$ across the generated recordings.
Additive Gaussian noise was scaled according to the SNR definition in the main text and added to obtain the observed signal. Thus, reference tonic, phasic, and driver signals were available independently of the fitted Volterra--Laguerre representation.

\section{Synthetic Sensitivity Analyses}
\label{app:laguerre_basis}

\subsection{Ridge and Basis Validation Grids}

Tables~\ref{tab:validation_grid_q1} and~\ref{tab:validation_grid_q2_q3} compare kernel ridge weights and Laguerre basis counts of $K=3,4,5$ for frozen-kernel inference and individual refitting. The same 20 underlying synthetic validation recordings were evaluated at 13, 23, and 33~dB SNR. These recordings were separate from the held-out test recordings used in the main paper.
For these grids, the driver and tonic penalties were fixed at $\lambda_u=\lambda_T=0.01$. Evaluation metrics and statistical procedures are described in the main text (Sections~\ref{sec:metrics} and~\ref{sec:stat}, respectively).

\subsection{First-Order Ridge Weight}

Q1 was evaluated with $\lambda_1=10^{-4},10^{-3},10^{-2}$ at each basis count and in each inference mode. At 23 and 33~dB, $\lambda_1=10^{-3}$ yielded significantly lower phasic and tonic RMSE than both alternatives across all tested basis counts and inference modes.
This pattern also held for frozen-kernel inference at 13~dB. For individual refitting at 13~dB, however, $\lambda_1=10^{-4}$ yielded significantly lower component RMSE than both alternatives. Differences in driver F1 and driver-area NRMSE varied with basis count, noise level, and ridge weight (Table~\ref{tab:validation_grid_q1}).

\begin{table*}[tbp]
\caption{Q1 Ridge and Laguerre Basis Sensitivity}
\label{tab:validation_grid_q1}
\centering\begingroup\footnotesize
\setlength{\tabcolsep}{2pt}\renewcommand{\arraystretch}{1.02}
\begin{tabular*}{\textwidth}{@{\extracolsep{\fill}}llcccccc@{}}
\hline
\multicolumn{8}{l}{\textit{(a) 33 dB SNR}} \\
\hline
 &  & \multicolumn{3}{c}{Frozen-kernel} & \multicolumn{3}{c}{Individual refit} \\
\cline{3-5}\cline{6-8}
$\lambda_1$ & Metric & $K=3$ & $K=4$ & $K=5$ & $K=3$ & $K=4$ & $K=5$ \\
\hline
$10^{-4}$ & Phasic RMSE $\downarrow$ & \shortstack[c]{$\mathbf{0.064}^{1/1}$\\[-1pt]{\fontsize{6.5}{7.2}\selectfont$[0.055,\,0.074]$}} & \shortstack[c]{$0.067^{1/1}$\\[-1pt]{\fontsize{6.5}{7.2}\selectfont$[0.058,\,0.078]$}} & \shortstack[c]{$0.067^{1/1}$\\[-1pt]{\fontsize{6.5}{7.2}\selectfont$[0.058,\,0.078]$}} & \shortstack[c]{$\mathbf{0.064}^{1/1}$\\[-1pt]{\fontsize{6.5}{7.2}\selectfont$[0.055,\,0.075]$}} & \shortstack[c]{$0.068^{1/1}$\\[-1pt]{\fontsize{6.5}{7.2}\selectfont$[0.058,\,0.079]$}} & \shortstack[c]{$0.071^{1/1}$\\[-1pt]{\fontsize{6.5}{7.2}\selectfont$[0.060,\,0.081]$}} \\
 & Tonic RMSE $\downarrow$ & \shortstack[c]{$\mathbf{0.063}^{1/1}$\\[-1pt]{\fontsize{6.5}{7.2}\selectfont$[0.055,\,0.074]$}} & \shortstack[c]{$0.067^{1/1}$\\[-1pt]{\fontsize{6.5}{7.2}\selectfont$[0.057,\,0.077]$}} & \shortstack[c]{$0.067^{1/1}$\\[-1pt]{\fontsize{6.5}{7.2}\selectfont$[0.057,\,0.077]$}} & \shortstack[c]{$\mathbf{0.064}^{1/1}$\\[-1pt]{\fontsize{6.5}{7.2}\selectfont$[0.054,\,0.075]$}} & \shortstack[c]{$0.067^{1/1}$\\[-1pt]{\fontsize{6.5}{7.2}\selectfont$[0.058,\,0.078]$}} & \shortstack[c]{$0.071^{1/1}$\\[-1pt]{\fontsize{6.5}{7.2}\selectfont$[0.060,\,0.081]$}} \\
 & Driver F1 $\uparrow$ & \shortstack[c]{$\mathbf{0.317}^{0/2}$\\[-1pt]{\fontsize{6.5}{7.2}\selectfont$[0.297,\,0.336]$}} & \shortstack[c]{$0.295^{0/2}$\\[-1pt]{\fontsize{6.5}{7.2}\selectfont$[0.276,\,0.311]$}} & \shortstack[c]{$0.289^{0/2}$\\[-1pt]{\fontsize{6.5}{7.2}\selectfont$[0.272,\,0.309]$}} & \shortstack[c]{$\mathbf{0.315}^{0/2}$\\[-1pt]{\fontsize{6.5}{7.2}\selectfont$[0.293,\,0.329]$}} & \shortstack[c]{$0.286^{0/2}$\\[-1pt]{\fontsize{6.5}{7.2}\selectfont$[0.273,\,0.298]$}} & \shortstack[c]{$0.274^{0/2}$\\[-1pt]{\fontsize{6.5}{7.2}\selectfont$[0.257,\,0.281]$}} \\
 & Driver NRMSE $\downarrow$ & \shortstack[c]{$\mathbf{28.5}^{1/0}$\\[-1pt]{\fontsize{6.5}{7.2}\selectfont$[25.7,\,33.3]$}} & \shortstack[c]{$28.9^{0/0}$\\[-1pt]{\fontsize{6.5}{7.2}\selectfont$[26.3,\,33.9]$}} & \shortstack[c]{$29.0^{0/0}$\\[-1pt]{\fontsize{6.5}{7.2}\selectfont$[26.4,\,34.0]$}} & \shortstack[c]{$\mathbf{28.6}^{1/0}$\\[-1pt]{\fontsize{6.5}{7.2}\selectfont$[25.9,\,33.4]$}} & \shortstack[c]{$29.0^{0/0}$\\[-1pt]{\fontsize{6.5}{7.2}\selectfont$[26.3,\,34.1]$}} & \shortstack[c]{$31.1^{0/0}$\\[-1pt]{\fontsize{6.5}{7.2}\selectfont$[27.4,\,34.5]$}} \\
\cline{1-8}
$10^{-3}$ & Phasic RMSE $\downarrow$ & \shortstack[c]{$\mathbf{0.031}^{2/0}$\\[-1pt]{\fontsize{6.5}{7.2}\selectfont$[0.026,\,0.043]$}} & \shortstack[c]{$0.053^{2/0}$\\[-1pt]{\fontsize{6.5}{7.2}\selectfont$[0.048,\,0.066]$}} & \shortstack[c]{$0.054^{2/0}$\\[-1pt]{\fontsize{6.5}{7.2}\selectfont$[0.051,\,0.068]$}} & \shortstack[c]{$\mathbf{0.030}^{2/0}$\\[-1pt]{\fontsize{6.5}{7.2}\selectfont$[0.026,\,0.039]$}} & \shortstack[c]{$0.054^{2/0}$\\[-1pt]{\fontsize{6.5}{7.2}\selectfont$[0.049,\,0.066]$}} & \shortstack[c]{$0.055^{2/0}$\\[-1pt]{\fontsize{6.5}{7.2}\selectfont$[0.051,\,0.067]$}} \\
 & Tonic RMSE $\downarrow$ & \shortstack[c]{$\mathbf{0.031}^{2/0}$\\[-1pt]{\fontsize{6.5}{7.2}\selectfont$[0.026,\,0.042]$}} & \shortstack[c]{$0.052^{2/0}$\\[-1pt]{\fontsize{6.5}{7.2}\selectfont$[0.047,\,0.065]$}} & \shortstack[c]{$0.054^{2/0}$\\[-1pt]{\fontsize{6.5}{7.2}\selectfont$[0.050,\,0.068]$}} & \shortstack[c]{$\mathbf{0.030}^{2/0}$\\[-1pt]{\fontsize{6.5}{7.2}\selectfont$[0.025,\,0.039]$}} & \shortstack[c]{$0.054^{2/0}$\\[-1pt]{\fontsize{6.5}{7.2}\selectfont$[0.049,\,0.065]$}} & \shortstack[c]{$0.055^{2/0}$\\[-1pt]{\fontsize{6.5}{7.2}\selectfont$[0.051,\,0.067]$}} \\
 & Driver F1 $\uparrow$ & \shortstack[c]{$0.486^{2/0}$\\[-1pt]{\fontsize{6.5}{7.2}\selectfont$[0.467,\,0.508]$}} & \shortstack[c]{$0.475^{1/0}$\\[-1pt]{\fontsize{6.5}{7.2}\selectfont$[0.434,\,0.511]$}} & \shortstack[c]{$0.465^{1/0}$\\[-1pt]{\fontsize{6.5}{7.2}\selectfont$[0.435,\,0.513]$}} & \shortstack[c]{$0.498^{2/0}$\\[-1pt]{\fontsize{6.5}{7.2}\selectfont$[0.477,\,0.510]$}} & \shortstack[c]{$0.469^{1/0}$\\[-1pt]{\fontsize{6.5}{7.2}\selectfont$[0.449,\,0.506]$}} & \shortstack[c]{$0.479^{1/0}$\\[-1pt]{\fontsize{6.5}{7.2}\selectfont$[0.456,\,0.514]$}} \\
 & Driver NRMSE $\downarrow$ & \shortstack[c]{$30.3^{1/0}$\\[-1pt]{\fontsize{6.5}{7.2}\selectfont$[24.4,\,36.2]$}} & \shortstack[c]{$30.0^{0/0}$\\[-1pt]{\fontsize{6.5}{7.2}\selectfont$[23.3,\,34.8]$}} & \shortstack[c]{$28.9^{0/0}$\\[-1pt]{\fontsize{6.5}{7.2}\selectfont$[23.3,\,34.8]$}} & \shortstack[c]{$30.2^{1/0}$\\[-1pt]{\fontsize{6.5}{7.2}\selectfont$[25.2,\,36.1]$}} & \shortstack[c]{$28.7^{0/0}$\\[-1pt]{\fontsize{6.5}{7.2}\selectfont$[23.3,\,31.1]$}} & \shortstack[c]{$26.8^{0/0}$\\[-1pt]{\fontsize{6.5}{7.2}\selectfont$[22.5,\,29.8]$}} \\
\cline{1-8}
$10^{-2}$ & Phasic RMSE $\downarrow$ & \shortstack[c]{$0.205^{0/2}$\\[-1pt]{\fontsize{6.5}{7.2}\selectfont$[0.169,\,0.240]$}} & \shortstack[c]{$\mathbf{0.127}^{0/2}$\\[-1pt]{\fontsize{6.5}{7.2}\selectfont$[0.112,\,0.152]$}} & \shortstack[c]{$0.137^{0/2}$\\[-1pt]{\fontsize{6.5}{7.2}\selectfont$[0.123,\,0.152]$}} & \shortstack[c]{$0.202^{0/2}$\\[-1pt]{\fontsize{6.5}{7.2}\selectfont$[0.185,\,0.226]$}} & \shortstack[c]{$\mathbf{0.132}^{0/2}$\\[-1pt]{\fontsize{6.5}{7.2}\selectfont$[0.114,\,0.143]$}} & \shortstack[c]{$0.146^{0/2}$\\[-1pt]{\fontsize{6.5}{7.2}\selectfont$[0.129,\,0.155]$}} \\
 & Tonic RMSE $\downarrow$ & \shortstack[c]{$0.205^{0/2}$\\[-1pt]{\fontsize{6.5}{7.2}\selectfont$[0.168,\,0.240]$}} & \shortstack[c]{$\mathbf{0.127}^{0/2}$\\[-1pt]{\fontsize{6.5}{7.2}\selectfont$[0.112,\,0.152]$}} & \shortstack[c]{$0.136^{0/2}$\\[-1pt]{\fontsize{6.5}{7.2}\selectfont$[0.122,\,0.151]$}} & \shortstack[c]{$0.202^{0/2}$\\[-1pt]{\fontsize{6.5}{7.2}\selectfont$[0.185,\,0.226]$}} & \shortstack[c]{$\mathbf{0.132}^{0/2}$\\[-1pt]{\fontsize{6.5}{7.2}\selectfont$[0.114,\,0.143]$}} & \shortstack[c]{$0.146^{0/2}$\\[-1pt]{\fontsize{6.5}{7.2}\selectfont$[0.128,\,0.155]$}} \\
 & Driver F1 $\uparrow$ & \shortstack[c]{$0.354^{1/1}$\\[-1pt]{\fontsize{6.5}{7.2}\selectfont$[0.319,\,0.370]$}} & \shortstack[c]{$\mathbf{0.502}^{1/0}$\\[-1pt]{\fontsize{6.5}{7.2}\selectfont$[0.449,\,0.524]$}} & \shortstack[c]{$0.472^{1/0}$\\[-1pt]{\fontsize{6.5}{7.2}\selectfont$[0.440,\,0.496]$}} & \shortstack[c]{$0.336^{1/1}$\\[-1pt]{\fontsize{6.5}{7.2}\selectfont$[0.325,\,0.367]$}} & \shortstack[c]{$\mathbf{0.501}^{1/0}$\\[-1pt]{\fontsize{6.5}{7.2}\selectfont$[0.467,\,0.533]$}} & \shortstack[c]{$0.458^{1/0}$\\[-1pt]{\fontsize{6.5}{7.2}\selectfont$[0.435,\,0.484]$}} \\
 & Driver NRMSE $\downarrow$ & \shortstack[c]{$55.4^{0/2}$\\[-1pt]{\fontsize{6.5}{7.2}\selectfont$[39.9,\,58.7]$}} & \shortstack[c]{$\mathbf{31.9}^{0/0}$\\[-1pt]{\fontsize{6.5}{7.2}\selectfont$[27.5,\,37.3]$}} & \shortstack[c]{$\mathbf{29.5}^{0/0}$\\[-1pt]{\fontsize{6.5}{7.2}\selectfont$[22.9,\,34.2]$}} & \shortstack[c]{$55.1^{0/2}$\\[-1pt]{\fontsize{6.5}{7.2}\selectfont$[39.8,\,58.8]$}} & \shortstack[c]{$\mathbf{31.2}^{0/0}$\\[-1pt]{\fontsize{6.5}{7.2}\selectfont$[24.3,\,35.9]$}} & \shortstack[c]{$\mathbf{27.5}^{0/0}$\\[-1pt]{\fontsize{6.5}{7.2}\selectfont$[22.6,\,34.3]$}} \\
\hline\end{tabular*}\endgroup
\par\vspace{4pt}\noindent
\parbox{\textwidth}{\footnotesize Synthetic validation at 33 dB; median [95\% bootstrap CI], $n=20$ paired recordings. $K$: Laguerre basis count; $\lambda_u=\lambda_T=0.01$. RMSE is in $\mu$S; driver NRMSE is in percent. Superscript $a/b$ counts significant wins/losses against the other two $\lambda_1$ values at the same SNR, $K$, inference mode, and metric. Bolding compares $K=3,4,5$ within each fixed SNR, $\lambda_1$, inference mode, and metric. Each bold basis count significantly outperforms every nonbold basis count in that block. Wilcoxon--Pratt tests were performed with Holm correction ($p_{\mathrm{adj}}<0.05$).}
\end{table*}

\begin{table*}[!b]
\addtocounter{table}{-1}
\stepcounter{arxivtableanchor}
\caption{Q1 Ridge and Laguerre Basis Sensitivity (continued)}
\centering\begingroup\footnotesize
\setlength{\tabcolsep}{2pt}\renewcommand{\arraystretch}{1.02}
\begin{tabular*}{\textwidth}{@{\extracolsep{\fill}}llcccccc@{}}
\hline
\multicolumn{8}{l}{\textit{(b) 23 dB SNR}} \\
\hline
 &  & \multicolumn{3}{c}{Frozen-kernel} & \multicolumn{3}{c}{Individual refit} \\
\cline{3-5}\cline{6-8}
$\lambda_1$ & Metric & $K=3$ & $K=4$ & $K=5$ & $K=3$ & $K=4$ & $K=5$ \\
\hline
$10^{-4}$ & Phasic RMSE $\downarrow$ & \shortstack[c]{$\mathbf{0.065}^{1/1}$\\[-1pt]{\fontsize{6.5}{7.2}\selectfont$[0.057,\,0.077]$}} & \shortstack[c]{$0.070^{1/1}$\\[-1pt]{\fontsize{6.5}{7.2}\selectfont$[0.060,\,0.081]$}} & \shortstack[c]{$0.070^{1/1}$\\[-1pt]{\fontsize{6.5}{7.2}\selectfont$[0.059,\,0.080]$}} & \shortstack[c]{$\mathbf{0.076}^{1/1}$\\[-1pt]{\fontsize{6.5}{7.2}\selectfont$[0.063,\,0.086]$}} & \shortstack[c]{$0.081^{1/1}$\\[-1pt]{\fontsize{6.5}{7.2}\selectfont$[0.067,\,0.089]$}} & \shortstack[c]{$0.082^{1/1}$\\[-1pt]{\fontsize{6.5}{7.2}\selectfont$[0.070,\,0.092]$}} \\
 & Tonic RMSE $\downarrow$ & \shortstack[c]{$\mathbf{0.065}^{1/1}$\\[-1pt]{\fontsize{6.5}{7.2}\selectfont$[0.056,\,0.075]$}} & \shortstack[c]{$0.069^{1/1}$\\[-1pt]{\fontsize{6.5}{7.2}\selectfont$[0.059,\,0.079]$}} & \shortstack[c]{$0.069^{1/1}$\\[-1pt]{\fontsize{6.5}{7.2}\selectfont$[0.058,\,0.079]$}} & \shortstack[c]{$\mathbf{0.075}^{1/1}$\\[-1pt]{\fontsize{6.5}{7.2}\selectfont$[0.062,\,0.084]$}} & \shortstack[c]{$0.080^{1/1}$\\[-1pt]{\fontsize{6.5}{7.2}\selectfont$[0.066,\,0.088]$}} & \shortstack[c]{$0.081^{1/1}$\\[-1pt]{\fontsize{6.5}{7.2}\selectfont$[0.069,\,0.090]$}} \\
 & Driver F1 $\uparrow$ & \shortstack[c]{$\mathbf{0.203}^{0/2}$\\[-1pt]{\fontsize{6.5}{7.2}\selectfont$[0.182,\,0.211]$}} & \shortstack[c]{$0.190^{0/2}$\\[-1pt]{\fontsize{6.5}{7.2}\selectfont$[0.168,\,0.200]$}} & \shortstack[c]{$0.190^{0/2}$\\[-1pt]{\fontsize{6.5}{7.2}\selectfont$[0.167,\,0.199]$}} & \shortstack[c]{$\mathbf{0.177}^{0/2}$\\[-1pt]{\fontsize{6.5}{7.2}\selectfont$[0.159,\,0.187]$}} & \shortstack[c]{$0.157^{0/2}$\\[-1pt]{\fontsize{6.5}{7.2}\selectfont$[0.145,\,0.168]$}} & \shortstack[c]{$0.138^{0/2}$\\[-1pt]{\fontsize{6.5}{7.2}\selectfont$[0.128,\,0.143]$}} \\
 & Driver NRMSE $\downarrow$ & \shortstack[c]{$\mathbf{30.7}^{1/0}$\\[-1pt]{\fontsize{6.5}{7.2}\selectfont$[26.0,\,35.5]$}} & \shortstack[c]{$32.0^{0/0}$\\[-1pt]{\fontsize{6.5}{7.2}\selectfont$[28.3,\,35.7]$}} & \shortstack[c]{$32.1^{0/0}$\\[-1pt]{\fontsize{6.5}{7.2}\selectfont$[28.4,\,35.9]$}} & \shortstack[c]{$\mathbf{32.4}^{1/0}$\\[-1pt]{\fontsize{6.5}{7.2}\selectfont$[28.6,\,35.7]$}} & \shortstack[c]{$33.5^{0/0}$\\[-1pt]{\fontsize{6.5}{7.2}\selectfont$[29.2,\,37.4]$}} & \shortstack[c]{$37.5^{0/0}$\\[-1pt]{\fontsize{6.5}{7.2}\selectfont$[30.6,\,40.7]$}} \\
\cline{1-8}
$10^{-3}$ & Phasic RMSE $\downarrow$ & \shortstack[c]{$\mathbf{0.035}^{2/0}$\\[-1pt]{\fontsize{6.5}{7.2}\selectfont$[0.027,\,0.044]$}} & \shortstack[c]{$0.053^{2/0}$\\[-1pt]{\fontsize{6.5}{7.2}\selectfont$[0.050,\,0.064]$}} & \shortstack[c]{$0.055^{2/0}$\\[-1pt]{\fontsize{6.5}{7.2}\selectfont$[0.052,\,0.066]$}} & \shortstack[c]{$\mathbf{0.035}^{2/0}$\\[-1pt]{\fontsize{6.5}{7.2}\selectfont$[0.030,\,0.043]$}} & \shortstack[c]{$0.058^{2/0}$\\[-1pt]{\fontsize{6.5}{7.2}\selectfont$[0.053,\,0.071]$}} & \shortstack[c]{$0.059^{2/0}$\\[-1pt]{\fontsize{6.5}{7.2}\selectfont$[0.054,\,0.073]$}} \\
 & Tonic RMSE $\downarrow$ & \shortstack[c]{$\mathbf{0.033}^{2/0}$\\[-1pt]{\fontsize{6.5}{7.2}\selectfont$[0.026,\,0.042]$}} & \shortstack[c]{$0.052^{2/0}$\\[-1pt]{\fontsize{6.5}{7.2}\selectfont$[0.049,\,0.063]$}} & \shortstack[c]{$0.054^{2/0}$\\[-1pt]{\fontsize{6.5}{7.2}\selectfont$[0.051,\,0.065]$}} & \shortstack[c]{$\mathbf{0.034}^{2/0}$\\[-1pt]{\fontsize{6.5}{7.2}\selectfont$[0.029,\,0.042]$}} & \shortstack[c]{$0.057^{2/0}$\\[-1pt]{\fontsize{6.5}{7.2}\selectfont$[0.052,\,0.070]$}} & \shortstack[c]{$0.058^{2/0}$\\[-1pt]{\fontsize{6.5}{7.2}\selectfont$[0.053,\,0.072]$}} \\
 & Driver F1 $\uparrow$ & \shortstack[c]{$0.319^{2/0}$\\[-1pt]{\fontsize{6.5}{7.2}\selectfont$[0.297,\,0.335]$}} & \shortstack[c]{$0.315^{1/1}$\\[-1pt]{\fontsize{6.5}{7.2}\selectfont$[0.298,\,0.330]$}} & \shortstack[c]{$0.314^{1/1}$\\[-1pt]{\fontsize{6.5}{7.2}\selectfont$[0.302,\,0.336]$}} & \shortstack[c]{$0.300^{2/0}$\\[-1pt]{\fontsize{6.5}{7.2}\selectfont$[0.286,\,0.324]$}} & \shortstack[c]{$0.289^{1/1}$\\[-1pt]{\fontsize{6.5}{7.2}\selectfont$[0.281,\,0.307]$}} & \shortstack[c]{$0.296^{1/1}$\\[-1pt]{\fontsize{6.5}{7.2}\selectfont$[0.274,\,0.309]$}} \\
 & Driver NRMSE $\downarrow$ & \shortstack[c]{$34.5^{1/0}$\\[-1pt]{\fontsize{6.5}{7.2}\selectfont$[28.0,\,42.0]$}} & \shortstack[c]{$32.6^{0/0}$\\[-1pt]{\fontsize{6.5}{7.2}\selectfont$[27.2,\,40.0]$}} & \shortstack[c]{$31.6^{0/0}$\\[-1pt]{\fontsize{6.5}{7.2}\selectfont$[27.2,\,40.0]$}} & \shortstack[c]{$35.3^{1/0}$\\[-1pt]{\fontsize{6.5}{7.2}\selectfont$[28.0,\,42.3]$}} & \shortstack[c]{$30.6^{0/0}$\\[-1pt]{\fontsize{6.5}{7.2}\selectfont$[25.5,\,35.6]$}} & \shortstack[c]{$29.4^{0/0}$\\[-1pt]{\fontsize{6.5}{7.2}\selectfont$[25.2,\,33.9]$}} \\
\cline{1-8}
$10^{-2}$ & Phasic RMSE $\downarrow$ & \shortstack[c]{$0.210^{0/2}$\\[-1pt]{\fontsize{6.5}{7.2}\selectfont$[0.172,\,0.244]$}} & \shortstack[c]{$\mathbf{0.129}^{0/2}$\\[-1pt]{\fontsize{6.5}{7.2}\selectfont$[0.114,\,0.155]$}} & \shortstack[c]{$0.140^{0/2}$\\[-1pt]{\fontsize{6.5}{7.2}\selectfont$[0.125,\,0.156]$}} & \shortstack[c]{$0.210^{0/2}$\\[-1pt]{\fontsize{6.5}{7.2}\selectfont$[0.190,\,0.238]$}} & \shortstack[c]{$\mathbf{0.139}^{0/2}$\\[-1pt]{\fontsize{6.5}{7.2}\selectfont$[0.118,\,0.148]$}} & \shortstack[c]{$0.153^{0/2}$\\[-1pt]{\fontsize{6.5}{7.2}\selectfont$[0.136,\,0.167]$}} \\
 & Tonic RMSE $\downarrow$ & \shortstack[c]{$0.210^{0/2}$\\[-1pt]{\fontsize{6.5}{7.2}\selectfont$[0.172,\,0.244]$}} & \shortstack[c]{$\mathbf{0.129}^{0/2}$\\[-1pt]{\fontsize{6.5}{7.2}\selectfont$[0.114,\,0.154]$}} & \shortstack[c]{$0.139^{0/2}$\\[-1pt]{\fontsize{6.5}{7.2}\selectfont$[0.124,\,0.156]$}} & \shortstack[c]{$0.209^{0/2}$\\[-1pt]{\fontsize{6.5}{7.2}\selectfont$[0.190,\,0.238]$}} & \shortstack[c]{$\mathbf{0.138}^{0/2}$\\[-1pt]{\fontsize{6.5}{7.2}\selectfont$[0.118,\,0.148]$}} & \shortstack[c]{$0.152^{0/2}$\\[-1pt]{\fontsize{6.5}{7.2}\selectfont$[0.136,\,0.166]$}} \\
 & Driver F1 $\uparrow$ & \shortstack[c]{$0.271^{1/1}$\\[-1pt]{\fontsize{6.5}{7.2}\selectfont$[0.262,\,0.275]$}} & \shortstack[c]{$\mathbf{0.402}^{2/0}$\\[-1pt]{\fontsize{6.5}{7.2}\selectfont$[0.389,\,0.432]$}} & \shortstack[c]{$0.357^{2/0}$\\[-1pt]{\fontsize{6.5}{7.2}\selectfont$[0.334,\,0.379]$}} & \shortstack[c]{$0.271^{1/1}$\\[-1pt]{\fontsize{6.5}{7.2}\selectfont$[0.255,\,0.278]$}} & \shortstack[c]{$\mathbf{0.405}^{2/0}$\\[-1pt]{\fontsize{6.5}{7.2}\selectfont$[0.360,\,0.427]$}} & \shortstack[c]{$0.333^{2/0}$\\[-1pt]{\fontsize{6.5}{7.2}\selectfont$[0.317,\,0.347]$}} \\
 & Driver NRMSE $\downarrow$ & \shortstack[c]{$52.8^{0/2}$\\[-1pt]{\fontsize{6.5}{7.2}\selectfont$[40.1,\,58.6]$}} & \shortstack[c]{$\mathbf{33.9}^{0/0}$\\[-1pt]{\fontsize{6.5}{7.2}\selectfont$[28.5,\,39.8]$}} & \shortstack[c]{$\mathbf{31.2}^{0/0}$\\[-1pt]{\fontsize{6.5}{7.2}\selectfont$[26.5,\,39.9]$}} & \shortstack[c]{$55.3^{0/2}$\\[-1pt]{\fontsize{6.5}{7.2}\selectfont$[39.8,\,58.7]$}} & \shortstack[c]{$\mathbf{33.9}^{0/0}$\\[-1pt]{\fontsize{6.5}{7.2}\selectfont$[29.7,\,39.6]$}} & \shortstack[c]{$\mathbf{27.8}^{0/0}$\\[-1pt]{\fontsize{6.5}{7.2}\selectfont$[24.3,\,34.9]$}} \\
\hline\end{tabular*}\endgroup
\par\vspace{4pt}\noindent
\parbox{\textwidth}{\footnotesize Synthetic validation at 23 dB; median [95\% bootstrap CI], $n=20$ paired recordings. $K$: Laguerre basis count; $\lambda_u=\lambda_T=0.01$. RMSE is in $\mu$S; driver NRMSE is in percent. Superscript $a/b$ counts significant wins/losses against the other two $\lambda_1$ values at the same SNR, $K$, inference mode, and metric. Bolding compares $K=3,4,5$ within each fixed SNR, $\lambda_1$, inference mode, and metric. Each bold basis count significantly outperforms every nonbold basis count in that block. Wilcoxon--Pratt tests were performed with Holm correction ($p_{\mathrm{adj}}<0.05$).}
\end{table*}

\begin{table*}[!b]
\addtocounter{table}{-1}
\stepcounter{arxivtableanchor}
\caption{Q1 Ridge and Laguerre Basis Sensitivity (continued)}
\centering\begingroup\footnotesize
\setlength{\tabcolsep}{2pt}\renewcommand{\arraystretch}{1.02}
\begin{tabular*}{\textwidth}{@{\extracolsep{\fill}}llcccccc@{}}
\hline
\multicolumn{8}{l}{\textit{(c) 13 dB SNR}} \\
\hline
 &  & \multicolumn{3}{c}{Frozen-kernel} & \multicolumn{3}{c}{Individual refit} \\
\cline{3-5}\cline{6-8}
$\lambda_1$ & Metric & $K=3$ & $K=4$ & $K=5$ & $K=3$ & $K=4$ & $K=5$ \\
\hline
$10^{-4}$ & Phasic RMSE $\downarrow$ & \shortstack[c]{$\mathbf{0.197}^{1/1}$\\[-1pt]{\fontsize{6.5}{7.2}\selectfont$[0.182,\,0.211]$}} & \shortstack[c]{$0.200^{0/2}$\\[-1pt]{\fontsize{6.5}{7.2}\selectfont$[0.185,\,0.214]$}} & \shortstack[c]{$0.201^{0/1}$\\[-1pt]{\fontsize{6.5}{7.2}\selectfont$[0.185,\,0.215]$}} & \shortstack[c]{$0.215^{2/0}$\\[-1pt]{\fontsize{6.5}{7.2}\selectfont$[0.199,\,0.229]$}} & \shortstack[c]{$0.192^{2/0}$\\[-1pt]{\fontsize{6.5}{7.2}\selectfont$[0.182,\,0.209]$}} & \shortstack[c]{$\mathbf{0.185}^{2/0}$\\[-1pt]{\fontsize{6.5}{7.2}\selectfont$[0.170,\,0.201]$}} \\
 & Tonic RMSE $\downarrow$ & \shortstack[c]{$\mathbf{0.191}^{1/1}$\\[-1pt]{\fontsize{6.5}{7.2}\selectfont$[0.177,\,0.208]$}} & \shortstack[c]{$0.194^{0/2}$\\[-1pt]{\fontsize{6.5}{7.2}\selectfont$[0.180,\,0.210]$}} & \shortstack[c]{$0.194^{0/1}$\\[-1pt]{\fontsize{6.5}{7.2}\selectfont$[0.180,\,0.211]$}} & \shortstack[c]{$0.208^{2/0}$\\[-1pt]{\fontsize{6.5}{7.2}\selectfont$[0.192,\,0.224]$}} & \shortstack[c]{$0.184^{2/0}$\\[-1pt]{\fontsize{6.5}{7.2}\selectfont$[0.171,\,0.202]$}} & \shortstack[c]{$\mathbf{0.175}^{2/0}$\\[-1pt]{\fontsize{6.5}{7.2}\selectfont$[0.159,\,0.191]$}} \\
 & Driver F1 $\uparrow$ & \shortstack[c]{$\mathbf{0.103}^{0/2}$\\[-1pt]{\fontsize{6.5}{7.2}\selectfont$[0.098,\,0.112]$}} & \shortstack[c]{$0.102^{0/2}$\\[-1pt]{\fontsize{6.5}{7.2}\selectfont$[0.096,\,0.111]$}} & \shortstack[c]{$0.101^{0/2}$\\[-1pt]{\fontsize{6.5}{7.2}\selectfont$[0.096,\,0.110]$}} & \shortstack[c]{$\mathbf{0.095}^{0/1}$\\[-1pt]{\fontsize{6.5}{7.2}\selectfont$[0.088,\,0.100]$}} & \shortstack[c]{$0.091^{0/1}$\\[-1pt]{\fontsize{6.5}{7.2}\selectfont$[0.087,\,0.097]$}} & \shortstack[c]{$0.089^{0/1}$\\[-1pt]{\fontsize{6.5}{7.2}\selectfont$[0.083,\,0.095]$}} \\
 & Driver NRMSE $\downarrow$ & \shortstack[c]{$\mathbf{40.8}^{0/0}$\\[-1pt]{\fontsize{6.5}{7.2}\selectfont$[36.7,\,50.9]$}} & \shortstack[c]{$41.0^{0/0}$\\[-1pt]{\fontsize{6.5}{7.2}\selectfont$[37.3,\,54.4]$}} & \shortstack[c]{$41.0^{0/0}$\\[-1pt]{\fontsize{6.5}{7.2}\selectfont$[37.3,\,54.4]$}} & \shortstack[c]{$\mathbf{48.8}^{0/0}$\\[-1pt]{\fontsize{6.5}{7.2}\selectfont$[41.0,\,52.1]$}} & \shortstack[c]{$54.5^{0/2}$\\[-1pt]{\fontsize{6.5}{7.2}\selectfont$[49.9,\,64.8]$}} & \shortstack[c]{$68.6^{0/2}$\\[-1pt]{\fontsize{6.5}{7.2}\selectfont$[55.8,\,73.4]$}} \\
\cline{1-8}
$10^{-3}$ & Phasic RMSE $\downarrow$ & \shortstack[c]{$0.177^{2/0}$\\[-1pt]{\fontsize{6.5}{7.2}\selectfont$[0.157,\,0.201]$}} & \shortstack[c]{$0.169^{2/0}$\\[-1pt]{\fontsize{6.5}{7.2}\selectfont$[0.151,\,0.187]$}} & \shortstack[c]{$\mathbf{0.165}^{2/0}$\\[-1pt]{\fontsize{6.5}{7.2}\selectfont$[0.148,\,0.182]$}} & \shortstack[c]{$0.221^{1/1}$\\[-1pt]{\fontsize{6.5}{7.2}\selectfont$[0.209,\,0.244]$}} & \shortstack[c]{$\mathbf{0.198}^{1/1}$\\[-1pt]{\fontsize{6.5}{7.2}\selectfont$[0.186,\,0.215]$}} & \shortstack[c]{$0.208^{1/1}$\\[-1pt]{\fontsize{6.5}{7.2}\selectfont$[0.195,\,0.225]$}} \\
 & Tonic RMSE $\downarrow$ & \shortstack[c]{$0.173^{2/0}$\\[-1pt]{\fontsize{6.5}{7.2}\selectfont$[0.154,\,0.198]$}} & \shortstack[c]{$0.165^{2/0}$\\[-1pt]{\fontsize{6.5}{7.2}\selectfont$[0.149,\,0.184]$}} & \shortstack[c]{$\mathbf{0.161}^{2/0}$\\[-1pt]{\fontsize{6.5}{7.2}\selectfont$[0.145,\,0.180]$}} & \shortstack[c]{$0.215^{1/1}$\\[-1pt]{\fontsize{6.5}{7.2}\selectfont$[0.203,\,0.239]$}} & \shortstack[c]{$\mathbf{0.189}^{1/1}$\\[-1pt]{\fontsize{6.5}{7.2}\selectfont$[0.178,\,0.209]$}} & \shortstack[c]{$0.200^{1/1}$\\[-1pt]{\fontsize{6.5}{7.2}\selectfont$[0.188,\,0.219]$}} \\
 & Driver F1 $\uparrow$ & \shortstack[c]{$0.124^{1/1}$\\[-1pt]{\fontsize{6.5}{7.2}\selectfont$[0.116,\,0.131]$}} & \shortstack[c]{$0.127^{1/1}$\\[-1pt]{\fontsize{6.5}{7.2}\selectfont$[0.118,\,0.135]$}} & \shortstack[c]{$\mathbf{0.131}^{1/1}$\\[-1pt]{\fontsize{6.5}{7.2}\selectfont$[0.120,\,0.138]$}} & \shortstack[c]{$\mathbf{0.096}^{0/1}$\\[-1pt]{\fontsize{6.5}{7.2}\selectfont$[0.087,\,0.100]$}} & \shortstack[c]{$0.091^{0/1}$\\[-1pt]{\fontsize{6.5}{7.2}\selectfont$[0.086,\,0.098]$}} & \shortstack[c]{$0.089^{0/1}$\\[-1pt]{\fontsize{6.5}{7.2}\selectfont$[0.087,\,0.095]$}} \\
 & Driver NRMSE $\downarrow$ & \shortstack[c]{$40.8^{0/0}$\\[-1pt]{\fontsize{6.5}{7.2}\selectfont$[34.7,\,54.4]$}} & \shortstack[c]{$38.7^{0/0}$\\[-1pt]{\fontsize{6.5}{7.2}\selectfont$[35.0,\,48.3]$}} & \shortstack[c]{$38.9^{0/0}$\\[-1pt]{\fontsize{6.5}{7.2}\selectfont$[35.0,\,48.2]$}} & \shortstack[c]{$\mathbf{47.9}^{0/0}$\\[-1pt]{\fontsize{6.5}{7.2}\selectfont$[42.8,\,50.5]$}} & \shortstack[c]{$51.3^{1/1}$\\[-1pt]{\fontsize{6.5}{7.2}\selectfont$[49.6,\,63.4]$}} & \shortstack[c]{$64.8^{1/1}$\\[-1pt]{\fontsize{6.5}{7.2}\selectfont$[49.7,\,70.1]$}} \\
\cline{1-8}
$10^{-2}$ & Phasic RMSE $\downarrow$ & \shortstack[c]{$0.285^{0/2}$\\[-1pt]{\fontsize{6.5}{7.2}\selectfont$[0.237,\,0.328]$}} & \shortstack[c]{$\mathbf{0.175}^{1/1}$\\[-1pt]{\fontsize{6.5}{7.2}\selectfont$[0.153,\,0.216]$}} & \shortstack[c]{$0.200^{0/1}$\\[-1pt]{\fontsize{6.5}{7.2}\selectfont$[0.179,\,0.235]$}} & \shortstack[c]{$0.317^{0/2}$\\[-1pt]{\fontsize{6.5}{7.2}\selectfont$[0.292,\,0.351]$}} & \shortstack[c]{$\mathbf{0.262}^{0/2}$\\[-1pt]{\fontsize{6.5}{7.2}\selectfont$[0.234,\,0.300]$}} & \shortstack[c]{$0.316^{0/2}$\\[-1pt]{\fontsize{6.5}{7.2}\selectfont$[0.290,\,0.340]$}} \\
 & Tonic RMSE $\downarrow$ & \shortstack[c]{$0.284^{0/2}$\\[-1pt]{\fontsize{6.5}{7.2}\selectfont$[0.235,\,0.326]$}} & \shortstack[c]{$\mathbf{0.173}^{1/1}$\\[-1pt]{\fontsize{6.5}{7.2}\selectfont$[0.151,\,0.216]$}} & \shortstack[c]{$0.198^{0/1}$\\[-1pt]{\fontsize{6.5}{7.2}\selectfont$[0.177,\,0.235]$}} & \shortstack[c]{$0.314^{0/2}$\\[-1pt]{\fontsize{6.5}{7.2}\selectfont$[0.290,\,0.350]$}} & \shortstack[c]{$\mathbf{0.260}^{0/2}$\\[-1pt]{\fontsize{6.5}{7.2}\selectfont$[0.232,\,0.299]$}} & \shortstack[c]{$0.313^{0/2}$\\[-1pt]{\fontsize{6.5}{7.2}\selectfont$[0.286,\,0.338]$}} \\
 & Driver F1 $\uparrow$ & \shortstack[c]{$0.144^{2/0}$\\[-1pt]{\fontsize{6.5}{7.2}\selectfont$[0.136,\,0.152]$}} & \shortstack[c]{$\mathbf{0.216}^{2/0}$\\[-1pt]{\fontsize{6.5}{7.2}\selectfont$[0.208,\,0.224]$}} & \shortstack[c]{$0.178^{2/0}$\\[-1pt]{\fontsize{6.5}{7.2}\selectfont$[0.171,\,0.187]$}} & \shortstack[c]{$\mathbf{0.123}^{2/0}$\\[-1pt]{\fontsize{6.5}{7.2}\selectfont$[0.118,\,0.131]$}} & \shortstack[c]{$0.117^{2/0}$\\[-1pt]{\fontsize{6.5}{7.2}\selectfont$[0.111,\,0.124]$}} & \shortstack[c]{$0.103^{2/0}$\\[-1pt]{\fontsize{6.5}{7.2}\selectfont$[0.095,\,0.110]$}} \\
 & Driver NRMSE $\downarrow$ & \shortstack[c]{$50.9^{0/0}$\\[-1pt]{\fontsize{6.5}{7.2}\selectfont$[40.7,\,57.0]$}} & \shortstack[c]{$38.1^{0/0}$\\[-1pt]{\fontsize{6.5}{7.2}\selectfont$[35.2,\,43.4]$}} & \shortstack[c]{$38.2^{0/0}$\\[-1pt]{\fontsize{6.5}{7.2}\selectfont$[36.1,\,45.6]$}} & \shortstack[c]{$49.6^{0/0}$\\[-1pt]{\fontsize{6.5}{7.2}\selectfont$[45.6,\,59.5]$}} & \shortstack[c]{$\mathbf{40.8}^{2/0}$\\[-1pt]{\fontsize{6.5}{7.2}\selectfont$[35.9,\,45.7]$}} & \shortstack[c]{$48.5^{2/0}$\\[-1pt]{\fontsize{6.5}{7.2}\selectfont$[43.2,\,55.0]$}} \\
\hline\end{tabular*}\endgroup
\par\vspace{4pt}\noindent
\parbox{\textwidth}{\footnotesize Synthetic validation at 13~dB; median [95\% CI], $n=20$ recordings. $K$: Laguerre basis count; $\lambda_u=\lambda_T=0.01$. RMSE ($\mu$S); driver NRMSE (\%). Superscript $a/b$: significant wins/losses against the other two $\lambda_1$ values at the same $K$, inference mode, and metric. Each bold basis count significantly outperforms every nonbold basis count at the same $\lambda_1$, inference mode, and metric. Wilcoxon--Pratt tests used Holm correction ($p_{\mathrm{adj}}<0.05$).}
\end{table*}

\subsection{Higher-Order Ridge Profiles}

For Q2 and Q3, we fixed the first-order weight at $\lambda_1=10^{-3}$ and compared four ridge profiles defined by $\lambda_q=10^{-3}r^{q-1}$, with $r\in\{1,2,3,10\}$ and $q=1,\ldots,Q$. The profile with $r=1$ assigned equal weights to all retained orders, whereas the profiles with $r>1$ penalized higher-order scaled coefficients more strongly.

\subsection{Ridge and Basis Selection for Main Analyses}

Settings were selected using synthetic validation results at 13, 23, and 33~dB SNR, prioritizing phasic and tonic RMSE, with driver F1 and driver-area NRMSE as secondary considerations. Frozen-kernel and individual-refit configurations were evaluated separately.

For Q1, $K=3$ and $\lambda_1=10^{-3}$ were selected for both inference modes. For Q2 and Q3, the first-order ridge weight remained $\lambda_1=10^{-3}$. Frozen-kernel inference used $K=5$, with $r=3$ for Q2 and $r=10$ for Q3. Individual refitting used $K=4$ and equal ridge weights ($r=1$) for both orders.

These settings reflect a compromise across evaluation metrics. For refitted Q3 at $K=4$, exploratory comparisons showed significantly higher driver F1 with equal ridge ($r=1$) than with $r=2$ at 23 and 33~dB, whereas $r=2$ yielded significantly lower driver-area NRMSE.

\subsection{Driver Penalty Across Noise Levels}

Table~\ref{tab:lambda_u_sensitivity} compares $\lambda_u=0.01$ and $0.003$ at 13, 23, and 33~dB SNR using the same 20 underlying validation recordings. The larger penalty, $\lambda_u=0.01$, yielded significantly lower phasic and tonic RMSE across all model orders, inference modes, and noise levels. It also generally yielded higher driver F1 and lower driver-area NRMSE. Differences in component RMSE were particularly pronounced at 13~dB.

Small-event recall measures the fraction of eligible true SCRs with isolated peak amplitudes $0.01\leq A<0.05~\mu$S that were matched to an estimated driver event. The smaller penalty yielded higher median recall in most configurations. However, $\lambda_u=0.01$ yielded significantly higher recall for refitted Q3 at 13~dB and for frozen Q2 at 33~dB. These results supported $\lambda_u=0.01$ for the main analyses.

\clearpage
\begin{table*}[p]
\caption{Q2 and Q3 Ridge and Laguerre Basis Sensitivity}
\label{tab:validation_grid_q2_q3}
\centering\begingroup\footnotesize
\setlength{\tabcolsep}{2pt}\renewcommand{\arraystretch}{1.02}
\begin{tabular*}{\textwidth}{@{\extracolsep{\fill}}lllcccccc@{}}
\hline
\multicolumn{9}{l}{\textit{(a) 33 dB SNR}} \\
\hline
 &  &  & \multicolumn{3}{c}{Frozen-kernel} & \multicolumn{3}{c}{Individual refit} \\
\cline{4-6}\cline{7-9}
Model & Ridge & Metric & $K=3$ & $K=4$ & $K=5$ & $K=3$ & $K=4$ & $K=5$ \\
\hline
Q2 & $r=1$ & Phasic RMSE $\downarrow$ & \shortstack[c]{$0.032^{0/2}$\\[-1pt]{\fontsize{6.5}{7.2}\selectfont$[0.029,\,0.039]$}} & \shortstack[c]{$0.029^{1/0}$\\[-1pt]{\fontsize{6.5}{7.2}\selectfont$[0.026,\,0.038]$}} & \shortstack[c]{$0.036^{0/0}$\\[-1pt]{\fontsize{6.5}{7.2}\selectfont$[0.030,\,0.043]$}} & \shortstack[c]{$0.030^{0/0}$\\[-1pt]{\fontsize{6.5}{7.2}\selectfont$[0.028,\,0.037]$}} & \shortstack[c]{$0.031^{2/0}$\\[-1pt]{\fontsize{6.5}{7.2}\selectfont$[0.024,\,0.037]$}} & \shortstack[c]{$0.041^{2/0}$\\[-1pt]{\fontsize{6.5}{7.2}\selectfont$[0.029,\,0.046]$}} \\
 & (Equal) & Tonic RMSE $\downarrow$ & \shortstack[c]{$0.032^{0/2}$\\[-1pt]{\fontsize{6.5}{7.2}\selectfont$[0.028,\,0.039]$}} & \shortstack[c]{$0.028^{1/0}$\\[-1pt]{\fontsize{6.5}{7.2}\selectfont$[0.026,\,0.038]$}} & \shortstack[c]{$0.035^{0/0}$\\[-1pt]{\fontsize{6.5}{7.2}\selectfont$[0.029,\,0.042]$}} & \shortstack[c]{$0.030^{0/0}$\\[-1pt]{\fontsize{6.5}{7.2}\selectfont$[0.027,\,0.036]$}} & \shortstack[c]{$0.030^{2/0}$\\[-1pt]{\fontsize{6.5}{7.2}\selectfont$[0.024,\,0.036]$}} & \shortstack[c]{$0.040^{1/0}$\\[-1pt]{\fontsize{6.5}{7.2}\selectfont$[0.028,\,0.045]$}} \\
 &  & Driver F1 $\uparrow$ & \shortstack[c]{$0.545^{0/0}$\\[-1pt]{\fontsize{6.5}{7.2}\selectfont$[0.498,\,0.588]$}} & \shortstack[c]{$\mathbf{0.645}^{3/0}$\\[-1pt]{\fontsize{6.5}{7.2}\selectfont$[0.626,\,0.682]$}} & \shortstack[c]{$\mathbf{0.619}^{3/0}$\\[-1pt]{\fontsize{6.5}{7.2}\selectfont$[0.593,\,0.661]$}} & \shortstack[c]{$0.557^{1/0}$\\[-1pt]{\fontsize{6.5}{7.2}\selectfont$[0.508,\,0.594]$}} & \shortstack[c]{$\mathbf{0.650}^{3/0}$\\[-1pt]{\fontsize{6.5}{7.2}\selectfont$[0.628,\,0.698]$}} & \shortstack[c]{$\mathbf{0.634}^{1/0}$\\[-1pt]{\fontsize{6.5}{7.2}\selectfont$[0.588,\,0.678]$}} \\
 &  & Driver NRMSE $\downarrow$ & \shortstack[c]{$29.5^{0/0}$\\[-1pt]{\fontsize{6.5}{7.2}\selectfont$[24.4,\,35.2]$}} & \shortstack[c]{$28.2^{0/2}$\\[-1pt]{\fontsize{6.5}{7.2}\selectfont$[25.5,\,38.0]$}} & \shortstack[c]{$25.0^{0/2}$\\[-1pt]{\fontsize{6.5}{7.2}\selectfont$[22.9,\,27.3]$}} & \shortstack[c]{$30.2^{0/0}$\\[-1pt]{\fontsize{6.5}{7.2}\selectfont$[25.1,\,35.4]$}} & \shortstack[c]{$28.0^{0/3}$\\[-1pt]{\fontsize{6.5}{7.2}\selectfont$[24.9,\,33.9]$}} & \shortstack[c]{$24.8^{0/2}$\\[-1pt]{\fontsize{6.5}{7.2}\selectfont$[23.3,\,27.0]$}} \\
\cline{2-9}
 & $r=2$ & Phasic RMSE $\downarrow$ & \shortstack[c]{$0.030^{1/0}$\\[-1pt]{\fontsize{6.5}{7.2}\selectfont$[0.027,\,0.038]$}} & \shortstack[c]{$0.030^{2/0}$\\[-1pt]{\fontsize{6.5}{7.2}\selectfont$[0.027,\,0.040]$}} & \shortstack[c]{$0.035^{1/0}$\\[-1pt]{\fontsize{6.5}{7.2}\selectfont$[0.029,\,0.042]$}} & \shortstack[c]{$\mathbf{0.029}^{0/0}$\\[-1pt]{\fontsize{6.5}{7.2}\selectfont$[0.026,\,0.036]$}} & \shortstack[c]{$\mathbf{0.031}^{2/0}$\\[-1pt]{\fontsize{6.5}{7.2}\selectfont$[0.025,\,0.038]$}} & \shortstack[c]{$0.041^{1/0}$\\[-1pt]{\fontsize{6.5}{7.2}\selectfont$[0.029,\,0.046]$}} \\
 &  & Tonic RMSE $\downarrow$ & \shortstack[c]{$0.030^{1/0}$\\[-1pt]{\fontsize{6.5}{7.2}\selectfont$[0.026,\,0.037]$}} & \shortstack[c]{$0.030^{2/0}$\\[-1pt]{\fontsize{6.5}{7.2}\selectfont$[0.027,\,0.040]$}} & \shortstack[c]{$0.035^{1/0}$\\[-1pt]{\fontsize{6.5}{7.2}\selectfont$[0.029,\,0.041]$}} & \shortstack[c]{$\mathbf{0.028}^{0/0}$\\[-1pt]{\fontsize{6.5}{7.2}\selectfont$[0.025,\,0.035]$}} & \shortstack[c]{$\mathbf{0.031}^{2/0}$\\[-1pt]{\fontsize{6.5}{7.2}\selectfont$[0.025,\,0.038]$}} & \shortstack[c]{$0.041^{1/0}$\\[-1pt]{\fontsize{6.5}{7.2}\selectfont$[0.028,\,0.046]$}} \\
 &  & Driver F1 $\uparrow$ & \shortstack[c]{$0.537^{0/0}$\\[-1pt]{\fontsize{6.5}{7.2}\selectfont$[0.498,\,0.577]$}} & \shortstack[c]{$\mathbf{0.605}^{2/1}$\\[-1pt]{\fontsize{6.5}{7.2}\selectfont$[0.592,\,0.654]$}} & \shortstack[c]{$\mathbf{0.598}^{1/1}$\\[-1pt]{\fontsize{6.5}{7.2}\selectfont$[0.577,\,0.641]$}} & \shortstack[c]{$0.537^{1/0}$\\[-1pt]{\fontsize{6.5}{7.2}\selectfont$[0.510,\,0.588]$}} & \shortstack[c]{$\mathbf{0.622}^{2/1}$\\[-1pt]{\fontsize{6.5}{7.2}\selectfont$[0.605,\,0.675]$}} & \shortstack[c]{$\mathbf{0.637}^{1/0}$\\[-1pt]{\fontsize{6.5}{7.2}\selectfont$[0.588,\,0.669]$}} \\
 &  & Driver NRMSE $\downarrow$ & \shortstack[c]{$28.7^{0/0}$\\[-1pt]{\fontsize{6.5}{7.2}\selectfont$[24.0,\,36.9]$}} & \shortstack[c]{$27.2^{1/1}$\\[-1pt]{\fontsize{6.5}{7.2}\selectfont$[24.3,\,36.9]$}} & \shortstack[c]{$23.7^{1/0}$\\[-1pt]{\fontsize{6.5}{7.2}\selectfont$[22.0,\,25.9]$}} & \shortstack[c]{$29.0^{0/0}$\\[-1pt]{\fontsize{6.5}{7.2}\selectfont$[23.7,\,34.0]$}} & \shortstack[c]{$25.8^{1/1}$\\[-1pt]{\fontsize{6.5}{7.2}\selectfont$[23.3,\,32.3]$}} & \shortstack[c]{$23.3^{1/0}$\\[-1pt]{\fontsize{6.5}{7.2}\selectfont$[22.2,\,26.0]$}} \\
\cline{2-9}
 & $r=3$ & Phasic RMSE $\downarrow$ & \shortstack[c]{$0.030^{1/0}$\\[-1pt]{\fontsize{6.5}{7.2}\selectfont$[0.027,\,0.037]$}} & \shortstack[c]{$0.032^{1/1}$\\[-1pt]{\fontsize{6.5}{7.2}\selectfont$[0.029,\,0.043]$}} & \shortstack[c]{$0.035^{1/0}$\\[-1pt]{\fontsize{6.5}{7.2}\selectfont$[0.029,\,0.042]$}} & \shortstack[c]{$\mathbf{0.028}^{0/0}$\\[-1pt]{\fontsize{6.5}{7.2}\selectfont$[0.025,\,0.036]$}} & \shortstack[c]{$0.034^{1/2}$\\[-1pt]{\fontsize{6.5}{7.2}\selectfont$[0.028,\,0.041]$}} & \shortstack[c]{$0.042^{1/1}$\\[-1pt]{\fontsize{6.5}{7.2}\selectfont$[0.030,\,0.049]$}} \\
 &  & Tonic RMSE $\downarrow$ & \shortstack[c]{$0.029^{1/0}$\\[-1pt]{\fontsize{6.5}{7.2}\selectfont$[0.026,\,0.036]$}} & \shortstack[c]{$0.032^{1/1}$\\[-1pt]{\fontsize{6.5}{7.2}\selectfont$[0.028,\,0.042]$}} & \shortstack[c]{$0.034^{1/0}$\\[-1pt]{\fontsize{6.5}{7.2}\selectfont$[0.029,\,0.041]$}} & \shortstack[c]{$\mathbf{0.028}^{0/0}$\\[-1pt]{\fontsize{6.5}{7.2}\selectfont$[0.024,\,0.036]$}} & \shortstack[c]{$0.034^{1/2}$\\[-1pt]{\fontsize{6.5}{7.2}\selectfont$[0.027,\,0.040]$}} & \shortstack[c]{$0.041^{1/0}$\\[-1pt]{\fontsize{6.5}{7.2}\selectfont$[0.029,\,0.048]$}} \\
 &  & Driver F1 $\uparrow$ & \shortstack[c]{$0.537^{0/0}$\\[-1pt]{\fontsize{6.5}{7.2}\selectfont$[0.498,\,0.555]$}} & \shortstack[c]{$\mathbf{0.595}^{1/2}$\\[-1pt]{\fontsize{6.5}{7.2}\selectfont$[0.578,\,0.633]$}} & \shortstack[c]{$\mathbf{0.599}^{0/1}$\\[-1pt]{\fontsize{6.5}{7.2}\selectfont$[0.571,\,0.625]$}} & \shortstack[c]{$0.541^{1/0}$\\[-1pt]{\fontsize{6.5}{7.2}\selectfont$[0.513,\,0.579]$}} & \shortstack[c]{$\mathbf{0.612}^{1/2}$\\[-1pt]{\fontsize{6.5}{7.2}\selectfont$[0.597,\,0.652]$}} & \shortstack[c]{$\mathbf{0.635}^{0/0}$\\[-1pt]{\fontsize{6.5}{7.2}\selectfont$[0.578,\,0.656]$}} \\
 &  & Driver NRMSE $\downarrow$ & \shortstack[c]{$30.5^{0/0}$\\[-1pt]{\fontsize{6.5}{7.2}\selectfont$[24.0,\,37.7]$}} & \shortstack[c]{$27.2^{2/0}$\\[-1pt]{\fontsize{6.5}{7.2}\selectfont$[23.9,\,35.7]$}} & \shortstack[c]{$23.3^{1/0}$\\[-1pt]{\fontsize{6.5}{7.2}\selectfont$[21.8,\,25.5]$}} & \shortstack[c]{$28.8^{0/0}$\\[-1pt]{\fontsize{6.5}{7.2}\selectfont$[23.4,\,33.9]$}} & \shortstack[c]{$24.3^{2/0}$\\[-1pt]{\fontsize{6.5}{7.2}\selectfont$[23.0,\,31.2]$}} & \shortstack[c]{$23.7^{1/0}$\\[-1pt]{\fontsize{6.5}{7.2}\selectfont$[21.8,\,25.7]$}} \\
\cline{2-9}
 & $r=10$ & Phasic RMSE $\downarrow$ & \shortstack[c]{$0.030^{0/0}$\\[-1pt]{\fontsize{6.5}{7.2}\selectfont$[0.028,\,0.042]$}} & \shortstack[c]{$0.040^{0/3}$\\[-1pt]{\fontsize{6.5}{7.2}\selectfont$[0.038,\,0.053]$}} & \shortstack[c]{$0.037^{0/2}$\\[-1pt]{\fontsize{6.5}{7.2}\selectfont$[0.033,\,0.048]$}} & \shortstack[c]{$\mathbf{0.029}^{0/0}$\\[-1pt]{\fontsize{6.5}{7.2}\selectfont$[0.026,\,0.038]$}} & \shortstack[c]{$0.045^{0/3}$\\[-1pt]{\fontsize{6.5}{7.2}\selectfont$[0.037,\,0.053]$}} & \shortstack[c]{$0.048^{0/3}$\\[-1pt]{\fontsize{6.5}{7.2}\selectfont$[0.037,\,0.055]$}} \\
 &  & Tonic RMSE $\downarrow$ & \shortstack[c]{$0.029^{0/0}$\\[-1pt]{\fontsize{6.5}{7.2}\selectfont$[0.027,\,0.042]$}} & \shortstack[c]{$0.039^{0/3}$\\[-1pt]{\fontsize{6.5}{7.2}\selectfont$[0.037,\,0.052]$}} & \shortstack[c]{$0.036^{0/2}$\\[-1pt]{\fontsize{6.5}{7.2}\selectfont$[0.033,\,0.046]$}} & \shortstack[c]{$\mathbf{0.028}^{0/0}$\\[-1pt]{\fontsize{6.5}{7.2}\selectfont$[0.025,\,0.037]$}} & \shortstack[c]{$0.044^{0/3}$\\[-1pt]{\fontsize{6.5}{7.2}\selectfont$[0.037,\,0.053]$}} & \shortstack[c]{$0.047^{0/3}$\\[-1pt]{\fontsize{6.5}{7.2}\selectfont$[0.036,\,0.054]$}} \\
 &  & Driver F1 $\uparrow$ & \shortstack[c]{$0.521^{0/0}$\\[-1pt]{\fontsize{6.5}{7.2}\selectfont$[0.494,\,0.544]$}} & \shortstack[c]{$0.543^{0/3}$\\[-1pt]{\fontsize{6.5}{7.2}\selectfont$[0.521,\,0.584]$}} & \shortstack[c]{$0.589^{0/2}$\\[-1pt]{\fontsize{6.5}{7.2}\selectfont$[0.561,\,0.604]$}} & \shortstack[c]{$0.529^{0/3}$\\[-1pt]{\fontsize{6.5}{7.2}\selectfont$[0.486,\,0.560]$}} & \shortstack[c]{$\mathbf{0.572}^{0/3}$\\[-1pt]{\fontsize{6.5}{7.2}\selectfont$[0.548,\,0.595]$}} & \shortstack[c]{$\mathbf{0.606}^{0/2}$\\[-1pt]{\fontsize{6.5}{7.2}\selectfont$[0.575,\,0.633]$}} \\
 &  & Driver NRMSE $\downarrow$ & \shortstack[c]{$30.4^{0/0}$\\[-1pt]{\fontsize{6.5}{7.2}\selectfont$[24.7,\,37.8]$}} & \shortstack[c]{$27.9^{0/0}$\\[-1pt]{\fontsize{6.5}{7.2}\selectfont$[22.4,\,34.8]$}} & \shortstack[c]{$23.2^{0/0}$\\[-1pt]{\fontsize{6.5}{7.2}\selectfont$[20.9,\,24.7]$}} & \shortstack[c]{$28.7^{0/0}$\\[-1pt]{\fontsize{6.5}{7.2}\selectfont$[23.9,\,34.0]$}} & \shortstack[c]{$24.3^{1/0}$\\[-1pt]{\fontsize{6.5}{7.2}\selectfont$[20.6,\,28.8]$}} & \shortstack[c]{$23.1^{0/0}$\\[-1pt]{\fontsize{6.5}{7.2}\selectfont$[20.5,\,25.0]$}} \\
\hline
Q3 & $r=1$ & Phasic RMSE $\downarrow$ & \shortstack[c]{$0.034^{0/2}$\\[-1pt]{\fontsize{6.5}{7.2}\selectfont$[0.033,\,0.041]$}} & \shortstack[c]{$0.033^{0/0}$\\[-1pt]{\fontsize{6.5}{7.2}\selectfont$[0.027,\,0.039]$}} & \shortstack[c]{$0.035^{0/0}$\\[-1pt]{\fontsize{6.5}{7.2}\selectfont$[0.030,\,0.046]$}} & \shortstack[c]{$0.036^{0/2}$\\[-1pt]{\fontsize{6.5}{7.2}\selectfont$[0.033,\,0.040]$}} & \shortstack[c]{$\mathbf{0.032}^{1/0}$\\[-1pt]{\fontsize{6.5}{7.2}\selectfont$[0.025,\,0.036]$}} & \shortstack[c]{$0.037^{0/0}$\\[-1pt]{\fontsize{6.5}{7.2}\selectfont$[0.028,\,0.044]$}} \\
 & (Equal) & Tonic RMSE $\downarrow$ & \shortstack[c]{$0.033^{0/2}$\\[-1pt]{\fontsize{6.5}{7.2}\selectfont$[0.033,\,0.040]$}} & \shortstack[c]{$0.033^{0/0}$\\[-1pt]{\fontsize{6.5}{7.2}\selectfont$[0.027,\,0.038]$}} & \shortstack[c]{$0.034^{0/0}$\\[-1pt]{\fontsize{6.5}{7.2}\selectfont$[0.030,\,0.045]$}} & \shortstack[c]{$0.035^{0/2}$\\[-1pt]{\fontsize{6.5}{7.2}\selectfont$[0.032,\,0.039]$}} & \shortstack[c]{$\mathbf{0.032}^{1/0}$\\[-1pt]{\fontsize{6.5}{7.2}\selectfont$[0.025,\,0.035]$}} & \shortstack[c]{$0.036^{0/0}$\\[-1pt]{\fontsize{6.5}{7.2}\selectfont$[0.028,\,0.044]$}} \\
 &  & Driver F1 $\uparrow$ & \shortstack[c]{$0.547^{2/0}$\\[-1pt]{\fontsize{6.5}{7.2}\selectfont$[0.521,\,0.583]$}} & \shortstack[c]{$\mathbf{0.670}^{3/0}$\\[-1pt]{\fontsize{6.5}{7.2}\selectfont$[0.628,\,0.711]$}} & \shortstack[c]{$\mathbf{0.647}^{2/0}$\\[-1pt]{\fontsize{6.5}{7.2}\selectfont$[0.606,\,0.704]$}} & \shortstack[c]{$0.561^{0/0}$\\[-1pt]{\fontsize{6.5}{7.2}\selectfont$[0.540,\,0.587]$}} & \shortstack[c]{$\mathbf{0.684}^{3/0}$\\[-1pt]{\fontsize{6.5}{7.2}\selectfont$[0.652,\,0.716]$}} & \shortstack[c]{$\mathbf{0.666}^{0/0}$\\[-1pt]{\fontsize{6.5}{7.2}\selectfont$[0.628,\,0.699]$}} \\
 &  & Driver NRMSE $\downarrow$ & \shortstack[c]{$32.5^{0/1}$\\[-1pt]{\fontsize{6.5}{7.2}\selectfont$[27.7,\,35.9]$}} & \shortstack[c]{$34.0^{0/0}$\\[-1pt]{\fontsize{6.5}{7.2}\selectfont$[30.3,\,37.3]$}} & \shortstack[c]{$29.9^{0/3}$\\[-1pt]{\fontsize{6.5}{7.2}\selectfont$[26.2,\,33.2]$}} & \shortstack[c]{$31.6^{0/2}$\\[-1pt]{\fontsize{6.5}{7.2}\selectfont$[27.3,\,37.8]$}} & \shortstack[c]{$31.8^{0/3}$\\[-1pt]{\fontsize{6.5}{7.2}\selectfont$[29.8,\,33.7]$}} & \shortstack[c]{$29.7^{0/3}$\\[-1pt]{\fontsize{6.5}{7.2}\selectfont$[26.5,\,33.1]$}} \\
\cline{2-9}
 & $r=2$ & Phasic RMSE $\downarrow$ & \shortstack[c]{$0.031^{1/1}$\\[-1pt]{\fontsize{6.5}{7.2}\selectfont$[0.030,\,0.042]$}} & \shortstack[c]{$0.030^{1/0}$\\[-1pt]{\fontsize{6.5}{7.2}\selectfont$[0.026,\,0.040]$}} & \shortstack[c]{$0.032^{0/0}$\\[-1pt]{\fontsize{6.5}{7.2}\selectfont$[0.030,\,0.042]$}} & \shortstack[c]{$0.032^{1/0}$\\[-1pt]{\fontsize{6.5}{7.2}\selectfont$[0.029,\,0.037]$}} & \shortstack[c]{$0.032^{1/0}$\\[-1pt]{\fontsize{6.5}{7.2}\selectfont$[0.024,\,0.036]$}} & \shortstack[c]{$0.040^{1/0}$\\[-1pt]{\fontsize{6.5}{7.2}\selectfont$[0.028,\,0.045]$}} \\
 &  & Tonic RMSE $\downarrow$ & \shortstack[c]{$0.030^{1/1}$\\[-1pt]{\fontsize{6.5}{7.2}\selectfont$[0.029,\,0.041]$}} & \shortstack[c]{$0.030^{1/0}$\\[-1pt]{\fontsize{6.5}{7.2}\selectfont$[0.025,\,0.040]$}} & \shortstack[c]{$0.032^{0/0}$\\[-1pt]{\fontsize{6.5}{7.2}\selectfont$[0.029,\,0.041]$}} & \shortstack[c]{$0.031^{1/0}$\\[-1pt]{\fontsize{6.5}{7.2}\selectfont$[0.029,\,0.036]$}} & \shortstack[c]{$0.031^{1/0}$\\[-1pt]{\fontsize{6.5}{7.2}\selectfont$[0.024,\,0.036]$}} & \shortstack[c]{$0.040^{1/0}$\\[-1pt]{\fontsize{6.5}{7.2}\selectfont$[0.028,\,0.044]$}} \\
 &  & Driver F1 $\uparrow$ & \shortstack[c]{$0.540^{0/1}$\\[-1pt]{\fontsize{6.5}{7.2}\selectfont$[0.505,\,0.572]$}} & \shortstack[c]{$\mathbf{0.636}^{2/1}$\\[-1pt]{\fontsize{6.5}{7.2}\selectfont$[0.601,\,0.667]$}} & \shortstack[c]{$\mathbf{0.625}^{0/0}$\\[-1pt]{\fontsize{6.5}{7.2}\selectfont$[0.611,\,0.673]$}} & \shortstack[c]{$0.557^{0/0}$\\[-1pt]{\fontsize{6.5}{7.2}\selectfont$[0.530,\,0.581]$}} & \shortstack[c]{$\mathbf{0.653}^{2/1}$\\[-1pt]{\fontsize{6.5}{7.2}\selectfont$[0.623,\,0.686]$}} & \shortstack[c]{$\mathbf{0.660}^{0/0}$\\[-1pt]{\fontsize{6.5}{7.2}\selectfont$[0.613,\,0.697]$}} \\
 &  & Driver NRMSE $\downarrow$ & \shortstack[c]{$30.4^{1/0}$\\[-1pt]{\fontsize{6.5}{7.2}\selectfont$[24.8,\,37.2]$}} & \shortstack[c]{$30.4^{0/1}$\\[-1pt]{\fontsize{6.5}{7.2}\selectfont$[27.2,\,38.8]$}} & \shortstack[c]{$26.5^{1/2}$\\[-1pt]{\fontsize{6.5}{7.2}\selectfont$[24.5,\,29.6]$}} & \shortstack[c]{$28.1^{1/0}$\\[-1pt]{\fontsize{6.5}{7.2}\selectfont$[24.8,\,36.6]$}} & \shortstack[c]{$29.2^{1/2}$\\[-1pt]{\fontsize{6.5}{7.2}\selectfont$[26.6,\,34.8]$}} & \shortstack[c]{$26.2^{1/2}$\\[-1pt]{\fontsize{6.5}{7.2}\selectfont$[24.8,\,28.5]$}} \\
\cline{2-9}
 & $r=3$ & Phasic RMSE $\downarrow$ & \shortstack[c]{$0.030^{2/0}$\\[-1pt]{\fontsize{6.5}{7.2}\selectfont$[0.028,\,0.041]$}} & \shortstack[c]{$0.030^{1/0}$\\[-1pt]{\fontsize{6.5}{7.2}\selectfont$[0.026,\,0.040]$}} & \shortstack[c]{$0.033^{0/0}$\\[-1pt]{\fontsize{6.5}{7.2}\selectfont$[0.029,\,0.041]$}} & \shortstack[c]{$0.030^{1/0}$\\[-1pt]{\fontsize{6.5}{7.2}\selectfont$[0.027,\,0.036]$}} & \shortstack[c]{$0.032^{1/0}$\\[-1pt]{\fontsize{6.5}{7.2}\selectfont$[0.026,\,0.038]$}} & \shortstack[c]{$0.041^{1/0}$\\[-1pt]{\fontsize{6.5}{7.2}\selectfont$[0.029,\,0.045]$}} \\
 &  & Tonic RMSE $\downarrow$ & \shortstack[c]{$0.030^{2/0}$\\[-1pt]{\fontsize{6.5}{7.2}\selectfont$[0.028,\,0.040]$}} & \shortstack[c]{$0.030^{1/0}$\\[-1pt]{\fontsize{6.5}{7.2}\selectfont$[0.026,\,0.040]$}} & \shortstack[c]{$0.032^{0/0}$\\[-1pt]{\fontsize{6.5}{7.2}\selectfont$[0.028,\,0.040]$}} & \shortstack[c]{$0.030^{1/0}$\\[-1pt]{\fontsize{6.5}{7.2}\selectfont$[0.026,\,0.036]$}} & \shortstack[c]{$0.032^{1/0}$\\[-1pt]{\fontsize{6.5}{7.2}\selectfont$[0.025,\,0.037]$}} & \shortstack[c]{$0.041^{1/0}$\\[-1pt]{\fontsize{6.5}{7.2}\selectfont$[0.029,\,0.045]$}} \\
 &  & Driver F1 $\uparrow$ & \shortstack[c]{$0.537^{0/1}$\\[-1pt]{\fontsize{6.5}{7.2}\selectfont$[0.499,\,0.569]$}} & \shortstack[c]{$\mathbf{0.615}^{1/2}$\\[-1pt]{\fontsize{6.5}{7.2}\selectfont$[0.597,\,0.633]$}} & \shortstack[c]{$\mathbf{0.623}^{0/1}$\\[-1pt]{\fontsize{6.5}{7.2}\selectfont$[0.603,\,0.658]$}} & \shortstack[c]{$0.544^{1/0}$\\[-1pt]{\fontsize{6.5}{7.2}\selectfont$[0.524,\,0.589]$}} & \shortstack[c]{$\mathbf{0.633}^{1/2}$\\[-1pt]{\fontsize{6.5}{7.2}\selectfont$[0.603,\,0.667]$}} & \shortstack[c]{$\mathbf{0.653}^{0/0}$\\[-1pt]{\fontsize{6.5}{7.2}\selectfont$[0.597,\,0.691]$}} \\
 &  & Driver NRMSE $\downarrow$ & \shortstack[c]{$29.1^{0/0}$\\[-1pt]{\fontsize{6.5}{7.2}\selectfont$[24.1,\,37.7]$}} & \shortstack[c]{$28.1^{1/1}$\\[-1pt]{\fontsize{6.5}{7.2}\selectfont$[25.7,\,38.1]$}} & \shortstack[c]{$24.6^{2/1}$\\[-1pt]{\fontsize{6.5}{7.2}\selectfont$[23.8,\,28.3]$}} & \shortstack[c]{$29.8^{1/0}$\\[-1pt]{\fontsize{6.5}{7.2}\selectfont$[24.6,\,35.8]$}} & \shortstack[c]{$27.9^{2/1}$\\[-1pt]{\fontsize{6.5}{7.2}\selectfont$[25.1,\,33.4]$}} & \shortstack[c]{$24.8^{2/1}$\\[-1pt]{\fontsize{6.5}{7.2}\selectfont$[23.7,\,29.0]$}} \\
\cline{2-9}
 & $r=10$ & Phasic RMSE $\downarrow$ & \shortstack[c]{$0.031^{0/0}$\\[-1pt]{\fontsize{6.5}{7.2}\selectfont$[0.028,\,0.042]$}} & \shortstack[c]{$0.037^{0/2}$\\[-1pt]{\fontsize{6.5}{7.2}\selectfont$[0.035,\,0.050]$}} & \shortstack[c]{$0.033^{0/0}$\\[-1pt]{\fontsize{6.5}{7.2}\selectfont$[0.031,\,0.044]$}} & \shortstack[c]{$\mathbf{0.029}^{0/0}$\\[-1pt]{\fontsize{6.5}{7.2}\selectfont$[0.026,\,0.039]$}} & \shortstack[c]{$0.042^{0/3}$\\[-1pt]{\fontsize{6.5}{7.2}\selectfont$[0.035,\,0.050]$}} & \shortstack[c]{$0.048^{0/2}$\\[-1pt]{\fontsize{6.5}{7.2}\selectfont$[0.034,\,0.050]$}} \\
 &  & Tonic RMSE $\downarrow$ & \shortstack[c]{$0.030^{0/0}$\\[-1pt]{\fontsize{6.5}{7.2}\selectfont$[0.027,\,0.041]$}} & \shortstack[c]{$0.037^{0/2}$\\[-1pt]{\fontsize{6.5}{7.2}\selectfont$[0.035,\,0.049]$}} & \shortstack[c]{$0.032^{0/0}$\\[-1pt]{\fontsize{6.5}{7.2}\selectfont$[0.030,\,0.043]$}} & \shortstack[c]{$\mathbf{0.029}^{0/0}$\\[-1pt]{\fontsize{6.5}{7.2}\selectfont$[0.025,\,0.038]$}} & \shortstack[c]{$0.042^{0/3}$\\[-1pt]{\fontsize{6.5}{7.2}\selectfont$[0.034,\,0.050]$}} & \shortstack[c]{$0.047^{0/2}$\\[-1pt]{\fontsize{6.5}{7.2}\selectfont$[0.033,\,0.049]$}} \\
 &  & Driver F1 $\uparrow$ & \shortstack[c]{$0.514^{0/0}$\\[-1pt]{\fontsize{6.5}{7.2}\selectfont$[0.500,\,0.546]$}} & \shortstack[c]{$0.557^{0/3}$\\[-1pt]{\fontsize{6.5}{7.2}\selectfont$[0.522,\,0.590]$}} & \shortstack[c]{$\mathbf{0.611}^{0/1}$\\[-1pt]{\fontsize{6.5}{7.2}\selectfont$[0.574,\,0.635]$}} & \shortstack[c]{$0.523^{0/1}$\\[-1pt]{\fontsize{6.5}{7.2}\selectfont$[0.498,\,0.573]$}} & \shortstack[c]{$0.584^{0/3}$\\[-1pt]{\fontsize{6.5}{7.2}\selectfont$[0.561,\,0.617]$}} & \shortstack[c]{$\mathbf{0.626}^{0/0}$\\[-1pt]{\fontsize{6.5}{7.2}\selectfont$[0.605,\,0.659]$}} \\
 &  & Driver NRMSE $\downarrow$ & \shortstack[c]{$30.5^{0/0}$\\[-1pt]{\fontsize{6.5}{7.2}\selectfont$[24.6,\,37.6]$}} & \shortstack[c]{$27.4^{1/0}$\\[-1pt]{\fontsize{6.5}{7.2}\selectfont$[23.2,\,34.7]$}} & \shortstack[c]{$23.2^{3/0}$\\[-1pt]{\fontsize{6.5}{7.2}\selectfont$[21.5,\,25.5]$}} & \shortstack[c]{$28.6^{0/0}$\\[-1pt]{\fontsize{6.5}{7.2}\selectfont$[23.5,\,33.3]$}} & \shortstack[c]{$23.7^{3/0}$\\[-1pt]{\fontsize{6.5}{7.2}\selectfont$[22.3,\,27.9]$}} & \shortstack[c]{$23.6^{3/0}$\\[-1pt]{\fontsize{6.5}{7.2}\selectfont$[23.0,\,25.4]$}} \\
\hline\end{tabular*}\endgroup
\par\vspace{4pt}\noindent
\parbox{\textwidth}{\footnotesize Synthetic validation at 33 dB; median [95\% recording-bootstrap CI], $n=20$ paired recordings. $K$: Laguerre basis count; $\lambda_u=\lambda_T=0.01$. RMSE is in $\mu$S; driver NRMSE is in percent. $\lambda_1=0.001$; Ordered weights are $\lambda_q=0.001r^{q-1}$. Holm correction covers 66 pairs within each SNR, order, mode, and metric. Superscript $a/b$: significant wins/losses against the other three ridge profiles at fixed SNR, $K$, order, mode, and metric. Bolding compares $K=3,4,5$ at fixed SNR, ridge profile, order, mode, and metric. Every bold value significantly outperforms every nonbold value in that block. Wilcoxon--Pratt tests were performed with Holm correction ($p_{\mathrm{adj}}<0.05$).}
\end{table*}

\begin{table*}[p]
\addtocounter{table}{-1}
\stepcounter{arxivtableanchor}
\caption{Q2 and Q3 Ridge and Laguerre Basis Sensitivity (continued)}
\centering\begingroup\footnotesize
\setlength{\tabcolsep}{2pt}\renewcommand{\arraystretch}{1.02}
\begin{tabular*}{\textwidth}{@{\extracolsep{\fill}}lllcccccc@{}}
\hline
\multicolumn{9}{l}{\textit{(b) 23 dB SNR}} \\
\hline
 &  &  & \multicolumn{3}{c}{Frozen-kernel} & \multicolumn{3}{c}{Individual refit} \\
\cline{4-6}\cline{7-9}
Model & Ridge & Metric & $K=3$ & $K=4$ & $K=5$ & $K=3$ & $K=4$ & $K=5$ \\
\hline
Q2 & $r=1$ & Phasic RMSE $\downarrow$ & \shortstack[c]{$0.035^{0/2}$\\[-1pt]{\fontsize{6.5}{7.2}\selectfont$[0.032,\,0.042]$}} & \shortstack[c]{$0.031^{1/0}$\\[-1pt]{\fontsize{6.5}{7.2}\selectfont$[0.029,\,0.042]$}} & \shortstack[c]{$0.038^{0/0}$\\[-1pt]{\fontsize{6.5}{7.2}\selectfont$[0.031,\,0.046]$}} & \shortstack[c]{$\mathbf{0.033}^{0/2}$\\[-1pt]{\fontsize{6.5}{7.2}\selectfont$[0.031,\,0.040]$}} & \shortstack[c]{$\mathbf{0.036}^{3/0}$\\[-1pt]{\fontsize{6.5}{7.2}\selectfont$[0.030,\,0.043]$}} & \shortstack[c]{$0.041^{1/0}$\\[-1pt]{\fontsize{6.5}{7.2}\selectfont$[0.035,\,0.056]$}} \\
 & (Equal) & Tonic RMSE $\downarrow$ & \shortstack[c]{$0.033^{0/2}$\\[-1pt]{\fontsize{6.5}{7.2}\selectfont$[0.031,\,0.041]$}} & \shortstack[c]{$0.031^{1/0}$\\[-1pt]{\fontsize{6.5}{7.2}\selectfont$[0.029,\,0.040]$}} & \shortstack[c]{$0.037^{0/0}$\\[-1pt]{\fontsize{6.5}{7.2}\selectfont$[0.031,\,0.045]$}} & \shortstack[c]{$\mathbf{0.032}^{0/2}$\\[-1pt]{\fontsize{6.5}{7.2}\selectfont$[0.030,\,0.039]$}} & \shortstack[c]{$\mathbf{0.034}^{3/0}$\\[-1pt]{\fontsize{6.5}{7.2}\selectfont$[0.029,\,0.042]$}} & \shortstack[c]{$0.041^{1/0}$\\[-1pt]{\fontsize{6.5}{7.2}\selectfont$[0.034,\,0.056]$}} \\
 &  & Driver F1 $\uparrow$ & \shortstack[c]{$0.378^{3/0}$\\[-1pt]{\fontsize{6.5}{7.2}\selectfont$[0.360,\,0.418]$}} & \shortstack[c]{$0.486^{3/0}$\\[-1pt]{\fontsize{6.5}{7.2}\selectfont$[0.464,\,0.512]$}} & \shortstack[c]{$\mathbf{0.545}^{1/0}$\\[-1pt]{\fontsize{6.5}{7.2}\selectfont$[0.519,\,0.569]$}} & \shortstack[c]{$0.355^{1/0}$\\[-1pt]{\fontsize{6.5}{7.2}\selectfont$[0.339,\,0.377]$}} & \shortstack[c]{$0.444^{3/0}$\\[-1pt]{\fontsize{6.5}{7.2}\selectfont$[0.430,\,0.479]$}} & \shortstack[c]{$\mathbf{0.537}^{1/0}$\\[-1pt]{\fontsize{6.5}{7.2}\selectfont$[0.500,\,0.544]$}} \\
 &  & Driver NRMSE $\downarrow$ & \shortstack[c]{$33.4^{0/0}$\\[-1pt]{\fontsize{6.5}{7.2}\selectfont$[28.8,\,41.0]$}} & \shortstack[c]{$31.2^{0/0}$\\[-1pt]{\fontsize{6.5}{7.2}\selectfont$[26.4,\,39.5]$}} & \shortstack[c]{$25.0^{0/2}$\\[-1pt]{\fontsize{6.5}{7.2}\selectfont$[23.3,\,27.2]$}} & \shortstack[c]{$30.6^{0/0}$\\[-1pt]{\fontsize{6.5}{7.2}\selectfont$[27.1,\,39.5]$}} & \shortstack[c]{$29.4^{0/0}$\\[-1pt]{\fontsize{6.5}{7.2}\selectfont$[24.5,\,37.6]$}} & \shortstack[c]{$24.5^{0/2}$\\[-1pt]{\fontsize{6.5}{7.2}\selectfont$[23.6,\,27.0]$}} \\
\cline{2-9}
 & $r=2$ & Phasic RMSE $\downarrow$ & \shortstack[c]{$0.033^{1/0}$\\[-1pt]{\fontsize{6.5}{7.2}\selectfont$[0.030,\,0.041]$}} & \shortstack[c]{$0.032^{1/0}$\\[-1pt]{\fontsize{6.5}{7.2}\selectfont$[0.029,\,0.042]$}} & \shortstack[c]{$0.037^{1/0}$\\[-1pt]{\fontsize{6.5}{7.2}\selectfont$[0.030,\,0.045]$}} & \shortstack[c]{$\mathbf{0.031}^{1/0}$\\[-1pt]{\fontsize{6.5}{7.2}\selectfont$[0.029,\,0.039]$}} & \shortstack[c]{$0.039^{2/1}$\\[-1pt]{\fontsize{6.5}{7.2}\selectfont$[0.032,\,0.045]$}} & \shortstack[c]{$0.042^{1/0}$\\[-1pt]{\fontsize{6.5}{7.2}\selectfont$[0.034,\,0.055]$}} \\
 &  & Tonic RMSE $\downarrow$ & \shortstack[c]{$0.032^{1/0}$\\[-1pt]{\fontsize{6.5}{7.2}\selectfont$[0.029,\,0.039]$}} & \shortstack[c]{$0.031^{1/0}$\\[-1pt]{\fontsize{6.5}{7.2}\selectfont$[0.028,\,0.041]$}} & \shortstack[c]{$0.036^{1/0}$\\[-1pt]{\fontsize{6.5}{7.2}\selectfont$[0.030,\,0.044]$}} & \shortstack[c]{$\mathbf{0.030}^{1/0}$\\[-1pt]{\fontsize{6.5}{7.2}\selectfont$[0.028,\,0.038]$}} & \shortstack[c]{$0.038^{2/1}$\\[-1pt]{\fontsize{6.5}{7.2}\selectfont$[0.032,\,0.044]$}} & \shortstack[c]{$0.042^{1/0}$\\[-1pt]{\fontsize{6.5}{7.2}\selectfont$[0.033,\,0.055]$}} \\
 &  & Driver F1 $\uparrow$ & \shortstack[c]{$0.369^{2/1}$\\[-1pt]{\fontsize{6.5}{7.2}\selectfont$[0.352,\,0.406]$}} & \shortstack[c]{$0.462^{2/1}$\\[-1pt]{\fontsize{6.5}{7.2}\selectfont$[0.441,\,0.481]$}} & \shortstack[c]{$\mathbf{0.522}^{0/1}$\\[-1pt]{\fontsize{6.5}{7.2}\selectfont$[0.509,\,0.565]$}} & \shortstack[c]{$0.352^{1/0}$\\[-1pt]{\fontsize{6.5}{7.2}\selectfont$[0.330,\,0.370]$}} & \shortstack[c]{$0.428^{2/1}$\\[-1pt]{\fontsize{6.5}{7.2}\selectfont$[0.420,\,0.442]$}} & \shortstack[c]{$\mathbf{0.529}^{1/0}$\\[-1pt]{\fontsize{6.5}{7.2}\selectfont$[0.493,\,0.556]$}} \\
 &  & Driver NRMSE $\downarrow$ & \shortstack[c]{$32.9^{0/0}$\\[-1pt]{\fontsize{6.5}{7.2}\selectfont$[27.7,\,40.6]$}} & \shortstack[c]{$32.1^{0/0}$\\[-1pt]{\fontsize{6.5}{7.2}\selectfont$[25.6,\,38.6]$}} & \shortstack[c]{$23.9^{1/0}$\\[-1pt]{\fontsize{6.5}{7.2}\selectfont$[22.8,\,25.9]$}} & \shortstack[c]{$30.2^{0/0}$\\[-1pt]{\fontsize{6.5}{7.2}\selectfont$[26.6,\,39.7]$}} & \shortstack[c]{$30.2^{0/0}$\\[-1pt]{\fontsize{6.5}{7.2}\selectfont$[24.7,\,37.4]$}} & \shortstack[c]{$23.5^{1/0}$\\[-1pt]{\fontsize{6.5}{7.2}\selectfont$[22.4,\,25.6]$}} \\
\cline{2-9}
 & $r=3$ & Phasic RMSE $\downarrow$ & \shortstack[c]{$0.033^{1/0}$\\[-1pt]{\fontsize{6.5}{7.2}\selectfont$[0.029,\,0.039]$}} & \shortstack[c]{$0.034^{1/0}$\\[-1pt]{\fontsize{6.5}{7.2}\selectfont$[0.030,\,0.043]$}} & \shortstack[c]{$0.036^{1/0}$\\[-1pt]{\fontsize{6.5}{7.2}\selectfont$[0.030,\,0.045]$}} & \shortstack[c]{$\mathbf{0.031}^{1/0}$\\[-1pt]{\fontsize{6.5}{7.2}\selectfont$[0.029,\,0.039]$}} & \shortstack[c]{$0.042^{1/2}$\\[-1pt]{\fontsize{6.5}{7.2}\selectfont$[0.035,\,0.048]$}} & \shortstack[c]{$0.044^{1/0}$\\[-1pt]{\fontsize{6.5}{7.2}\selectfont$[0.035,\,0.059]$}} \\
 &  & Tonic RMSE $\downarrow$ & \shortstack[c]{$0.032^{1/0}$\\[-1pt]{\fontsize{6.5}{7.2}\selectfont$[0.028,\,0.038]$}} & \shortstack[c]{$0.033^{1/0}$\\[-1pt]{\fontsize{6.5}{7.2}\selectfont$[0.029,\,0.042]$}} & \shortstack[c]{$0.036^{1/0}$\\[-1pt]{\fontsize{6.5}{7.2}\selectfont$[0.029,\,0.043]$}} & \shortstack[c]{$\mathbf{0.030}^{1/0}$\\[-1pt]{\fontsize{6.5}{7.2}\selectfont$[0.027,\,0.038]$}} & \shortstack[c]{$0.041^{1/2}$\\[-1pt]{\fontsize{6.5}{7.2}\selectfont$[0.034,\,0.047]$}} & \shortstack[c]{$0.043^{1/0}$\\[-1pt]{\fontsize{6.5}{7.2}\selectfont$[0.034,\,0.058]$}} \\
 &  & Driver F1 $\uparrow$ & \shortstack[c]{$0.361^{1/2}$\\[-1pt]{\fontsize{6.5}{7.2}\selectfont$[0.345,\,0.395]$}} & \shortstack[c]{$0.440^{1/2}$\\[-1pt]{\fontsize{6.5}{7.2}\selectfont$[0.420,\,0.469]$}} & \shortstack[c]{$\mathbf{0.527}^{0/0}$\\[-1pt]{\fontsize{6.5}{7.2}\selectfont$[0.512,\,0.562]$}} & \shortstack[c]{$0.349^{1/0}$\\[-1pt]{\fontsize{6.5}{7.2}\selectfont$[0.330,\,0.368]$}} & \shortstack[c]{$0.410^{1/2}$\\[-1pt]{\fontsize{6.5}{7.2}\selectfont$[0.392,\,0.420]$}} & \shortstack[c]{$\mathbf{0.520}^{1/0}$\\[-1pt]{\fontsize{6.5}{7.2}\selectfont$[0.498,\,0.542]$}} \\
 &  & Driver NRMSE $\downarrow$ & \shortstack[c]{$32.6^{0/0}$\\[-1pt]{\fontsize{6.5}{7.2}\selectfont$[27.6,\,40.6]$}} & \shortstack[c]{$31.7^{0/0}$\\[-1pt]{\fontsize{6.5}{7.2}\selectfont$[24.9,\,38.7]$}} & \shortstack[c]{$23.3^{1/0}$\\[-1pt]{\fontsize{6.5}{7.2}\selectfont$[22.4,\,25.5]$}} & \shortstack[c]{$30.6^{0/0}$\\[-1pt]{\fontsize{6.5}{7.2}\selectfont$[26.2,\,40.0]$}} & \shortstack[c]{$29.1^{0/0}$\\[-1pt]{\fontsize{6.5}{7.2}\selectfont$[24.1,\,36.3]$}} & \shortstack[c]{$23.6^{1/0}$\\[-1pt]{\fontsize{6.5}{7.2}\selectfont$[22.1,\,25.1]$}} \\
\cline{2-9}
 & $r=10$ & Phasic RMSE $\downarrow$ & \shortstack[c]{$0.033^{0/0}$\\[-1pt]{\fontsize{6.5}{7.2}\selectfont$[0.029,\,0.042]$}} & \shortstack[c]{$0.041^{0/3}$\\[-1pt]{\fontsize{6.5}{7.2}\selectfont$[0.038,\,0.050]$}} & \shortstack[c]{$0.040^{0/2}$\\[-1pt]{\fontsize{6.5}{7.2}\selectfont$[0.033,\,0.049]$}} & \shortstack[c]{$\mathbf{0.033}^{0/0}$\\[-1pt]{\fontsize{6.5}{7.2}\selectfont$[0.029,\,0.041]$}} & \shortstack[c]{$0.049^{0/3}$\\[-1pt]{\fontsize{6.5}{7.2}\selectfont$[0.042,\,0.061]$}} & \shortstack[c]{$0.051^{0/3}$\\[-1pt]{\fontsize{6.5}{7.2}\selectfont$[0.040,\,0.061]$}} \\
 &  & Tonic RMSE $\downarrow$ & \shortstack[c]{$0.032^{0/0}$\\[-1pt]{\fontsize{6.5}{7.2}\selectfont$[0.028,\,0.040]$}} & \shortstack[c]{$0.040^{0/3}$\\[-1pt]{\fontsize{6.5}{7.2}\selectfont$[0.037,\,0.049]$}} & \shortstack[c]{$0.039^{0/2}$\\[-1pt]{\fontsize{6.5}{7.2}\selectfont$[0.033,\,0.047]$}} & \shortstack[c]{$\mathbf{0.031}^{0/0}$\\[-1pt]{\fontsize{6.5}{7.2}\selectfont$[0.027,\,0.040]$}} & \shortstack[c]{$0.049^{0/3}$\\[-1pt]{\fontsize{6.5}{7.2}\selectfont$[0.042,\,0.061]$}} & \shortstack[c]{$0.051^{0/3}$\\[-1pt]{\fontsize{6.5}{7.2}\selectfont$[0.040,\,0.060]$}} \\
 &  & Driver F1 $\uparrow$ & \shortstack[c]{$0.348^{0/3}$\\[-1pt]{\fontsize{6.5}{7.2}\selectfont$[0.325,\,0.368]$}} & \shortstack[c]{$0.383^{0/3}$\\[-1pt]{\fontsize{6.5}{7.2}\selectfont$[0.370,\,0.422]$}} & \shortstack[c]{$\mathbf{0.529}^{0/0}$\\[-1pt]{\fontsize{6.5}{7.2}\selectfont$[0.512,\,0.547]$}} & \shortstack[c]{$0.336^{0/3}$\\[-1pt]{\fontsize{6.5}{7.2}\selectfont$[0.320,\,0.361]$}} & \shortstack[c]{$0.361^{0/3}$\\[-1pt]{\fontsize{6.5}{7.2}\selectfont$[0.344,\,0.373]$}} & \shortstack[c]{$\mathbf{0.509}^{0/3}$\\[-1pt]{\fontsize{6.5}{7.2}\selectfont$[0.493,\,0.523]$}} \\
 &  & Driver NRMSE $\downarrow$ & \shortstack[c]{$33.1^{0/0}$\\[-1pt]{\fontsize{6.5}{7.2}\selectfont$[28.0,\,41.0]$}} & \shortstack[c]{$31.1^{0/0}$\\[-1pt]{\fontsize{6.5}{7.2}\selectfont$[25.3,\,37.8]$}} & \shortstack[c]{$23.6^{0/0}$\\[-1pt]{\fontsize{6.5}{7.2}\selectfont$[21.4,\,25.4]$}} & \shortstack[c]{$33.2^{0/0}$\\[-1pt]{\fontsize{6.5}{7.2}\selectfont$[25.7,\,40.9]$}} & \shortstack[c]{$28.9^{0/0}$\\[-1pt]{\fontsize{6.5}{7.2}\selectfont$[24.1,\,34.0]$}} & \shortstack[c]{$23.6^{0/0}$\\[-1pt]{\fontsize{6.5}{7.2}\selectfont$[21.7,\,25.2]$}} \\
\hline
Q3 & $r=1$ & Phasic RMSE $\downarrow$ & \shortstack[c]{$0.038^{0/3}$\\[-1pt]{\fontsize{6.5}{7.2}\selectfont$[0.036,\,0.043]$}} & \shortstack[c]{$0.034^{0/0}$\\[-1pt]{\fontsize{6.5}{7.2}\selectfont$[0.029,\,0.039]$}} & \shortstack[c]{$0.039^{0/0}$\\[-1pt]{\fontsize{6.5}{7.2}\selectfont$[0.032,\,0.046]$}} & \shortstack[c]{$\mathbf{0.038}^{0/3}$\\[-1pt]{\fontsize{6.5}{7.2}\selectfont$[0.035,\,0.044]$}} & \shortstack[c]{$\mathbf{0.034}^{1/0}$\\[-1pt]{\fontsize{6.5}{7.2}\selectfont$[0.028,\,0.042]$}} & \shortstack[c]{$0.048^{0/0}$\\[-1pt]{\fontsize{6.5}{7.2}\selectfont$[0.038,\,0.059]$}} \\
 & (Equal) & Tonic RMSE $\downarrow$ & \shortstack[c]{$0.037^{0/3}$\\[-1pt]{\fontsize{6.5}{7.2}\selectfont$[0.035,\,0.042]$}} & \shortstack[c]{$0.033^{0/0}$\\[-1pt]{\fontsize{6.5}{7.2}\selectfont$[0.029,\,0.038]$}} & \shortstack[c]{$0.037^{0/0}$\\[-1pt]{\fontsize{6.5}{7.2}\selectfont$[0.032,\,0.045]$}} & \shortstack[c]{$\mathbf{0.038}^{0/3}$\\[-1pt]{\fontsize{6.5}{7.2}\selectfont$[0.034,\,0.043]$}} & \shortstack[c]{$\mathbf{0.033}^{1/0}$\\[-1pt]{\fontsize{6.5}{7.2}\selectfont$[0.027,\,0.041]$}} & \shortstack[c]{$0.047^{0/0}$\\[-1pt]{\fontsize{6.5}{7.2}\selectfont$[0.038,\,0.059]$}} \\
 &  & Driver F1 $\uparrow$ & \shortstack[c]{$0.380^{2/0}$\\[-1pt]{\fontsize{6.5}{7.2}\selectfont$[0.370,\,0.419]$}} & \shortstack[c]{$0.522^{3/0}$\\[-1pt]{\fontsize{6.5}{7.2}\selectfont$[0.502,\,0.546]$}} & \shortstack[c]{$\mathbf{0.566}^{3/0}$\\[-1pt]{\fontsize{6.5}{7.2}\selectfont$[0.549,\,0.619]$}} & \shortstack[c]{$0.362^{1/0}$\\[-1pt]{\fontsize{6.5}{7.2}\selectfont$[0.346,\,0.376]$}} & \shortstack[c]{$0.479^{3/0}$\\[-1pt]{\fontsize{6.5}{7.2}\selectfont$[0.451,\,0.514]$}} & \shortstack[c]{$\mathbf{0.523}^{0/0}$\\[-1pt]{\fontsize{6.5}{7.2}\selectfont$[0.502,\,0.551]$}} \\
 &  & Driver NRMSE $\downarrow$ & \shortstack[c]{$35.9^{0/2}$\\[-1pt]{\fontsize{6.5}{7.2}\selectfont$[31.9,\,41.2]$}} & \shortstack[c]{$34.7^{0/3}$\\[-1pt]{\fontsize{6.5}{7.2}\selectfont$[31.6,\,43.0]$}} & \shortstack[c]{$29.4^{0/3}$\\[-1pt]{\fontsize{6.5}{7.2}\selectfont$[26.4,\,32.8]$}} & \shortstack[c]{$32.9^{0/2}$\\[-1pt]{\fontsize{6.5}{7.2}\selectfont$[28.2,\,39.2]$}} & \shortstack[c]{$31.5^{0/1}$\\[-1pt]{\fontsize{6.5}{7.2}\selectfont$[28.1,\,38.8]$}} & \shortstack[c]{$31.0^{0/3}$\\[-1pt]{\fontsize{6.5}{7.2}\selectfont$[29.8,\,35.0]$}} \\
\cline{2-9}
 & $r=2$ & Phasic RMSE $\downarrow$ & \shortstack[c]{$0.035^{1/1}$\\[-1pt]{\fontsize{6.5}{7.2}\selectfont$[0.032,\,0.043]$}} & \shortstack[c]{$0.032^{1/0}$\\[-1pt]{\fontsize{6.5}{7.2}\selectfont$[0.029,\,0.040]$}} & \shortstack[c]{$0.034^{0/0}$\\[-1pt]{\fontsize{6.5}{7.2}\selectfont$[0.032,\,0.044]$}} & \shortstack[c]{$0.034^{1/1}$\\[-1pt]{\fontsize{6.5}{7.2}\selectfont$[0.032,\,0.040]$}} & \shortstack[c]{$0.034^{2/0}$\\[-1pt]{\fontsize{6.5}{7.2}\selectfont$[0.030,\,0.042]$}} & \shortstack[c]{$0.043^{1/0}$\\[-1pt]{\fontsize{6.5}{7.2}\selectfont$[0.033,\,0.052]$}} \\
 &  & Tonic RMSE $\downarrow$ & \shortstack[c]{$0.034^{1/1}$\\[-1pt]{\fontsize{6.5}{7.2}\selectfont$[0.031,\,0.042]$}} & \shortstack[c]{$0.032^{0/0}$\\[-1pt]{\fontsize{6.5}{7.2}\selectfont$[0.028,\,0.039]$}} & \shortstack[c]{$0.034^{0/0}$\\[-1pt]{\fontsize{6.5}{7.2}\selectfont$[0.031,\,0.044]$}} & \shortstack[c]{$0.033^{1/1}$\\[-1pt]{\fontsize{6.5}{7.2}\selectfont$[0.031,\,0.039]$}} & \shortstack[c]{$0.034^{2/0}$\\[-1pt]{\fontsize{6.5}{7.2}\selectfont$[0.028,\,0.041]$}} & \shortstack[c]{$0.043^{0/0}$\\[-1pt]{\fontsize{6.5}{7.2}\selectfont$[0.032,\,0.052]$}} \\
 &  & Driver F1 $\uparrow$ & \shortstack[c]{$0.381^{2/0}$\\[-1pt]{\fontsize{6.5}{7.2}\selectfont$[0.358,\,0.406]$}} & \shortstack[c]{$0.503^{2/1}$\\[-1pt]{\fontsize{6.5}{7.2}\selectfont$[0.468,\,0.522]$}} & \shortstack[c]{$\mathbf{0.545}^{0/1}$\\[-1pt]{\fontsize{6.5}{7.2}\selectfont$[0.527,\,0.595]$}} & \shortstack[c]{$0.367^{1/0}$\\[-1pt]{\fontsize{6.5}{7.2}\selectfont$[0.342,\,0.379]$}} & \shortstack[c]{$0.448^{2/1}$\\[-1pt]{\fontsize{6.5}{7.2}\selectfont$[0.435,\,0.476]$}} & \shortstack[c]{$\mathbf{0.530}^{0/0}$\\[-1pt]{\fontsize{6.5}{7.2}\selectfont$[0.499,\,0.547]$}} \\
 &  & Driver NRMSE $\downarrow$ & \shortstack[c]{$33.6^{1/0}$\\[-1pt]{\fontsize{6.5}{7.2}\selectfont$[29.3,\,40.5]$}} & \shortstack[c]{$32.8^{1/1}$\\[-1pt]{\fontsize{6.5}{7.2}\selectfont$[28.1,\,42.0]$}} & \shortstack[c]{$26.8^{1/2}$\\[-1pt]{\fontsize{6.5}{7.2}\selectfont$[24.6,\,30.9]$}} & \shortstack[c]{$31.4^{1/0}$\\[-1pt]{\fontsize{6.5}{7.2}\selectfont$[27.7,\,39.2]$}} & \shortstack[c]{$30.0^{1/0}$\\[-1pt]{\fontsize{6.5}{7.2}\selectfont$[26.3,\,37.8]$}} & \shortstack[c]{$27.7^{1/2}$\\[-1pt]{\fontsize{6.5}{7.2}\selectfont$[25.5,\,31.1]$}} \\
\cline{2-9}
 & $r=3$ & Phasic RMSE $\downarrow$ & \shortstack[c]{$0.033^{2/0}$\\[-1pt]{\fontsize{6.5}{7.2}\selectfont$[0.031,\,0.042]$}} & \shortstack[c]{$0.031^{1/0}$\\[-1pt]{\fontsize{6.5}{7.2}\selectfont$[0.029,\,0.041]$}} & \shortstack[c]{$0.033^{0/0}$\\[-1pt]{\fontsize{6.5}{7.2}\selectfont$[0.031,\,0.044]$}} & \shortstack[c]{$\mathbf{0.032}^{2/0}$\\[-1pt]{\fontsize{6.5}{7.2}\selectfont$[0.030,\,0.039]$}} & \shortstack[c]{$\mathbf{0.036}^{1/1}$\\[-1pt]{\fontsize{6.5}{7.2}\selectfont$[0.032,\,0.044]$}} & \shortstack[c]{$0.047^{1/0}$\\[-1pt]{\fontsize{6.5}{7.2}\selectfont$[0.033,\,0.055]$}} \\
 &  & Tonic RMSE $\downarrow$ & \shortstack[c]{$0.032^{2/0}$\\[-1pt]{\fontsize{6.5}{7.2}\selectfont$[0.030,\,0.041]$}} & \shortstack[c]{$0.031^{1/0}$\\[-1pt]{\fontsize{6.5}{7.2}\selectfont$[0.028,\,0.040]$}} & \shortstack[c]{$0.033^{0/0}$\\[-1pt]{\fontsize{6.5}{7.2}\selectfont$[0.030,\,0.043]$}} & \shortstack[c]{$\mathbf{0.032}^{2/0}$\\[-1pt]{\fontsize{6.5}{7.2}\selectfont$[0.029,\,0.038]$}} & \shortstack[c]{$\mathbf{0.035}^{1/1}$\\[-1pt]{\fontsize{6.5}{7.2}\selectfont$[0.030,\,0.043]$}} & \shortstack[c]{$0.046^{1/0}$\\[-1pt]{\fontsize{6.5}{7.2}\selectfont$[0.032,\,0.055]$}} \\
 &  & Driver F1 $\uparrow$ & \shortstack[c]{$0.376^{1/2}$\\[-1pt]{\fontsize{6.5}{7.2}\selectfont$[0.351,\,0.396]$}} & \shortstack[c]{$0.483^{1/2}$\\[-1pt]{\fontsize{6.5}{7.2}\selectfont$[0.450,\,0.496]$}} & \shortstack[c]{$\mathbf{0.536}^{0/1}$\\[-1pt]{\fontsize{6.5}{7.2}\selectfont$[0.529,\,0.594]$}} & \shortstack[c]{$0.364^{1/0}$\\[-1pt]{\fontsize{6.5}{7.2}\selectfont$[0.335,\,0.375]$}} & \shortstack[c]{$0.447^{1/2}$\\[-1pt]{\fontsize{6.5}{7.2}\selectfont$[0.423,\,0.453]$}} & \shortstack[c]{$\mathbf{0.534}^{0/0}$\\[-1pt]{\fontsize{6.5}{7.2}\selectfont$[0.505,\,0.545]$}} \\
 &  & Driver NRMSE $\downarrow$ & \shortstack[c]{$33.0^{1/0}$\\[-1pt]{\fontsize{6.5}{7.2}\selectfont$[27.8,\,40.4]$}} & \shortstack[c]{$32.0^{2/0}$\\[-1pt]{\fontsize{6.5}{7.2}\selectfont$[26.4,\,39.2]$}} & \shortstack[c]{$24.9^{2/1}$\\[-1pt]{\fontsize{6.5}{7.2}\selectfont$[23.6,\,27.8]$}} & \shortstack[c]{$30.5^{1/0}$\\[-1pt]{\fontsize{6.5}{7.2}\selectfont$[27.0,\,39.4]$}} & \shortstack[c]{$29.5^{0/0}$\\[-1pt]{\fontsize{6.5}{7.2}\selectfont$[26.2,\,36.6]$}} & \shortstack[c]{$25.6^{2/0}$\\[-1pt]{\fontsize{6.5}{7.2}\selectfont$[23.7,\,29.1]$}} \\
\cline{2-9}
 & $r=10$ & Phasic RMSE $\downarrow$ & \shortstack[c]{$0.034^{1/0}$\\[-1pt]{\fontsize{6.5}{7.2}\selectfont$[0.029,\,0.041]$}} & \shortstack[c]{$0.038^{0/2}$\\[-1pt]{\fontsize{6.5}{7.2}\selectfont$[0.036,\,0.047]$}} & \shortstack[c]{$0.036^{0/0}$\\[-1pt]{\fontsize{6.5}{7.2}\selectfont$[0.030,\,0.045]$}} & \shortstack[c]{$\mathbf{0.032}^{1/0}$\\[-1pt]{\fontsize{6.5}{7.2}\selectfont$[0.028,\,0.042]$}} & \shortstack[c]{$0.048^{0/3}$\\[-1pt]{\fontsize{6.5}{7.2}\selectfont$[0.040,\,0.058]$}} & \shortstack[c]{$0.053^{0/2}$\\[-1pt]{\fontsize{6.5}{7.2}\selectfont$[0.038,\,0.057]$}} \\
 &  & Tonic RMSE $\downarrow$ & \shortstack[c]{$0.032^{1/0}$\\[-1pt]{\fontsize{6.5}{7.2}\selectfont$[0.028,\,0.040]$}} & \shortstack[c]{$0.038^{0/1}$\\[-1pt]{\fontsize{6.5}{7.2}\selectfont$[0.035,\,0.047]$}} & \shortstack[c]{$0.034^{0/0}$\\[-1pt]{\fontsize{6.5}{7.2}\selectfont$[0.030,\,0.043]$}} & \shortstack[c]{$\mathbf{0.031}^{1/0}$\\[-1pt]{\fontsize{6.5}{7.2}\selectfont$[0.027,\,0.040]$}} & \shortstack[c]{$0.047^{0/3}$\\[-1pt]{\fontsize{6.5}{7.2}\selectfont$[0.039,\,0.057]$}} & \shortstack[c]{$0.052^{0/1}$\\[-1pt]{\fontsize{6.5}{7.2}\selectfont$[0.037,\,0.056]$}} \\
 &  & Driver F1 $\uparrow$ & \shortstack[c]{$0.352^{0/3}$\\[-1pt]{\fontsize{6.5}{7.2}\selectfont$[0.337,\,0.373]$}} & \shortstack[c]{$0.411^{0/3}$\\[-1pt]{\fontsize{6.5}{7.2}\selectfont$[0.392,\,0.442]$}} & \shortstack[c]{$\mathbf{0.547}^{0/1}$\\[-1pt]{\fontsize{6.5}{7.2}\selectfont$[0.526,\,0.576]$}} & \shortstack[c]{$0.348^{0/3}$\\[-1pt]{\fontsize{6.5}{7.2}\selectfont$[0.323,\,0.365]$}} & \shortstack[c]{$0.376^{0/3}$\\[-1pt]{\fontsize{6.5}{7.2}\selectfont$[0.359,\,0.389]$}} & \shortstack[c]{$\mathbf{0.516}^{0/0}$\\[-1pt]{\fontsize{6.5}{7.2}\selectfont$[0.494,\,0.536]$}} \\
 &  & Driver NRMSE $\downarrow$ & \shortstack[c]{$32.9^{0/0}$\\[-1pt]{\fontsize{6.5}{7.2}\selectfont$[27.6,\,40.7]$}} & \shortstack[c]{$31.5^{1/0}$\\[-1pt]{\fontsize{6.5}{7.2}\selectfont$[24.4,\,38.9]$}} & \shortstack[c]{$23.2^{3/0}$\\[-1pt]{\fontsize{6.5}{7.2}\selectfont$[21.4,\,25.6]$}} & \shortstack[c]{$32.3^{0/0}$\\[-1pt]{\fontsize{6.5}{7.2}\selectfont$[25.2,\,40.6]$}} & \shortstack[c]{$29.9^{0/0}$\\[-1pt]{\fontsize{6.5}{7.2}\selectfont$[24.3,\,33.5]$}} & \shortstack[c]{$23.6^{2/0}$\\[-1pt]{\fontsize{6.5}{7.2}\selectfont$[23.1,\,26.4]$}} \\
\hline\end{tabular*}\endgroup
\par\vspace{4pt}\noindent
\parbox{\textwidth}{\footnotesize Synthetic validation at 23 dB; median [95\% recording-bootstrap CI], $n=20$ paired recordings. $K$: Laguerre basis count; $\lambda_u=\lambda_T=0.01$. RMSE is in $\mu$S; driver NRMSE is in percent. $\lambda_1=0.001$; Ordered weights are $\lambda_q=0.001r^{q-1}$. Holm correction covers 66 pairs within each SNR, order, mode, and metric. Superscript $a/b$: significant wins/losses against the other three ridge profiles at fixed SNR, $K$, order, mode, and metric. Bolding compares $K=3,4,5$ at fixed SNR, ridge profile, order, mode, and metric. Every bold value significantly outperforms every nonbold value in that block. Wilcoxon--Pratt tests were performed with Holm correction ($p_{\mathrm{adj}}<0.05$).}
\end{table*}

\begin{table*}[p]
\addtocounter{table}{-1}
\stepcounter{arxivtableanchor}
\caption{Q2 and Q3 Ridge and Laguerre Basis Sensitivity (continued)}
\centering\begingroup\footnotesize
\setlength{\tabcolsep}{2pt}\renewcommand{\arraystretch}{1.02}
\begin{tabular*}{\textwidth}{@{\extracolsep{\fill}}lllcccccc@{}}
\hline
\multicolumn{9}{l}{\textit{(c) 13 dB SNR}} \\
\hline
 &  &  & \multicolumn{3}{c}{Frozen-kernel} & \multicolumn{3}{c}{Individual refit} \\
\cline{4-6}\cline{7-9}
Model & Ridge & Metric & $K=3$ & $K=4$ & $K=5$ & $K=3$ & $K=4$ & $K=5$ \\
\hline
Q2 & $r=1$ & Phasic RMSE $\downarrow$ & \shortstack[c]{$0.295^{0/3}$\\[-1pt]{\fontsize{6.5}{7.2}\selectfont$[0.269,\,0.344]$}} & \shortstack[c]{$0.533^{0/3}$\\[-1pt]{\fontsize{6.5}{7.2}\selectfont$[0.479,\,0.587]$}} & \shortstack[c]{$\mathbf{0.168}^{0/3}$\\[-1pt]{\fontsize{6.5}{7.2}\selectfont$[0.146,\,0.187]$}} & \shortstack[c]{$0.355^{0/3}$\\[-1pt]{\fontsize{6.5}{7.2}\selectfont$[0.341,\,0.409]$}} & \shortstack[c]{$\mathbf{0.267}^{0/3}$\\[-1pt]{\fontsize{6.5}{7.2}\selectfont$[0.249,\,0.307]$}} & \shortstack[c]{$0.398^{0/0}$\\[-1pt]{\fontsize{6.5}{7.2}\selectfont$[0.356,\,0.483]$}} \\
 & (Equal) & Tonic RMSE $\downarrow$ & \shortstack[c]{$0.292^{0/3}$\\[-1pt]{\fontsize{6.5}{7.2}\selectfont$[0.268,\,0.341]$}} & \shortstack[c]{$0.531^{0/3}$\\[-1pt]{\fontsize{6.5}{7.2}\selectfont$[0.479,\,0.586]$}} & \shortstack[c]{$\mathbf{0.165}^{0/3}$\\[-1pt]{\fontsize{6.5}{7.2}\selectfont$[0.144,\,0.184]$}} & \shortstack[c]{$0.350^{0/3}$\\[-1pt]{\fontsize{6.5}{7.2}\selectfont$[0.335,\,0.405]$}} & \shortstack[c]{$\mathbf{0.259}^{0/3}$\\[-1pt]{\fontsize{6.5}{7.2}\selectfont$[0.243,\,0.301]$}} & \shortstack[c]{$0.393^{0/0}$\\[-1pt]{\fontsize{6.5}{7.2}\selectfont$[0.352,\,0.479]$}} \\
 &  & Driver F1 $\uparrow$ & \shortstack[c]{$0.125^{0/3}$\\[-1pt]{\fontsize{6.5}{7.2}\selectfont$[0.119,\,0.133]$}} & \shortstack[c]{$0.121^{0/3}$\\[-1pt]{\fontsize{6.5}{7.2}\selectfont$[0.111,\,0.128]$}} & \shortstack[c]{$\mathbf{0.229}^{0/3}$\\[-1pt]{\fontsize{6.5}{7.2}\selectfont$[0.215,\,0.246]$}} & \shortstack[c]{$0.092^{0/1}$\\[-1pt]{\fontsize{6.5}{7.2}\selectfont$[0.087,\,0.099]$}} & \shortstack[c]{$0.088^{0/0}$\\[-1pt]{\fontsize{6.5}{7.2}\selectfont$[0.084,\,0.098]$}} & \shortstack[c]{$\mathbf{0.128}^{1/0}$\\[-1pt]{\fontsize{6.5}{7.2}\selectfont$[0.112,\,0.143]$}} \\
 &  & Driver NRMSE $\downarrow$ & \shortstack[c]{$39.1^{0/0}$\\[-1pt]{\fontsize{6.5}{7.2}\selectfont$[33.3,\,52.7]$}} & \shortstack[c]{$42.6^{0/2}$\\[-1pt]{\fontsize{6.5}{7.2}\selectfont$[38.3,\,53.1]$}} & \shortstack[c]{$\mathbf{27.6}^{0/3}$\\[-1pt]{\fontsize{6.5}{7.2}\selectfont$[26.1,\,29.6]$}} & \shortstack[c]{$54.6^{0/2}$\\[-1pt]{\fontsize{6.5}{7.2}\selectfont$[50.0,\,64.6]$}} & \shortstack[c]{$58.9^{0/0}$\\[-1pt]{\fontsize{6.5}{7.2}\selectfont$[51.6,\,65.9]$}} & \shortstack[c]{$34.7^{0/0}$\\[-1pt]{\fontsize{6.5}{7.2}\selectfont$[32.7,\,52.3]$}} \\
\cline{2-9}
 & $r=2$ & Phasic RMSE $\downarrow$ & \shortstack[c]{$0.242^{1/2}$\\[-1pt]{\fontsize{6.5}{7.2}\selectfont$[0.217,\,0.286]$}} & \shortstack[c]{$0.358^{1/2}$\\[-1pt]{\fontsize{6.5}{7.2}\selectfont$[0.329,\,0.402]$}} & \shortstack[c]{$\mathbf{0.113}^{1/2}$\\[-1pt]{\fontsize{6.5}{7.2}\selectfont$[0.098,\,0.139]$}} & \shortstack[c]{$0.318^{1/2}$\\[-1pt]{\fontsize{6.5}{7.2}\selectfont$[0.304,\,0.360]$}} & \shortstack[c]{$\mathbf{0.254}^{1/2}$\\[-1pt]{\fontsize{6.5}{7.2}\selectfont$[0.237,\,0.289]$}} & \shortstack[c]{$0.387^{0/0}$\\[-1pt]{\fontsize{6.5}{7.2}\selectfont$[0.315,\,0.490]$}} \\
 &  & Tonic RMSE $\downarrow$ & \shortstack[c]{$0.238^{1/2}$\\[-1pt]{\fontsize{6.5}{7.2}\selectfont$[0.216,\,0.283]$}} & \shortstack[c]{$0.355^{1/2}$\\[-1pt]{\fontsize{6.5}{7.2}\selectfont$[0.328,\,0.400]$}} & \shortstack[c]{$\mathbf{0.110}^{1/2}$\\[-1pt]{\fontsize{6.5}{7.2}\selectfont$[0.096,\,0.137]$}} & \shortstack[c]{$0.312^{1/2}$\\[-1pt]{\fontsize{6.5}{7.2}\selectfont$[0.299,\,0.356]$}} & \shortstack[c]{$\mathbf{0.247}^{1/2}$\\[-1pt]{\fontsize{6.5}{7.2}\selectfont$[0.230,\,0.281]$}} & \shortstack[c]{$0.383^{0/0}$\\[-1pt]{\fontsize{6.5}{7.2}\selectfont$[0.311,\,0.487]$}} \\
 &  & Driver F1 $\uparrow$ & \shortstack[c]{$0.129^{1/0}$\\[-1pt]{\fontsize{6.5}{7.2}\selectfont$[0.121,\,0.137]$}} & \shortstack[c]{$0.134^{1/1}$\\[-1pt]{\fontsize{6.5}{7.2}\selectfont$[0.121,\,0.141]$}} & \shortstack[c]{$\mathbf{0.260}^{1/2}$\\[-1pt]{\fontsize{6.5}{7.2}\selectfont$[0.240,\,0.269]$}} & \shortstack[c]{$0.093^{0/0}$\\[-1pt]{\fontsize{6.5}{7.2}\selectfont$[0.088,\,0.097]$}} & \shortstack[c]{$0.091^{0/0}$\\[-1pt]{\fontsize{6.5}{7.2}\selectfont$[0.084,\,0.099]$}} & \shortstack[c]{$\mathbf{0.113}^{0/0}$\\[-1pt]{\fontsize{6.5}{7.2}\selectfont$[0.102,\,0.123]$}} \\
 &  & Driver NRMSE $\downarrow$ & \shortstack[c]{$38.2^{0/0}$\\[-1pt]{\fontsize{6.5}{7.2}\selectfont$[31.8,\,52.7]$}} & \shortstack[c]{$41.4^{1/0}$\\[-1pt]{\fontsize{6.5}{7.2}\selectfont$[33.6,\,51.7]$}} & \shortstack[c]{$\mathbf{25.7}^{1/1}$\\[-1pt]{\fontsize{6.5}{7.2}\selectfont$[25.0,\,28.5]$}} & \shortstack[c]{$51.5^{0/0}$\\[-1pt]{\fontsize{6.5}{7.2}\selectfont$[49.0,\,62.4]$}} & \shortstack[c]{$55.6^{0/0}$\\[-1pt]{\fontsize{6.5}{7.2}\selectfont$[49.9,\,65.0]$}} & \shortstack[c]{$37.6^{0/0}$\\[-1pt]{\fontsize{6.5}{7.2}\selectfont$[32.1,\,48.3]$}} \\
\cline{2-9}
 & $r=3$ & Phasic RMSE $\downarrow$ & \shortstack[c]{$0.222^{2/1}$\\[-1pt]{\fontsize{6.5}{7.2}\selectfont$[0.197,\,0.263]$}} & \shortstack[c]{$0.290^{2/1}$\\[-1pt]{\fontsize{6.5}{7.2}\selectfont$[0.262,\,0.321]$}} & \shortstack[c]{$\mathbf{0.099}^{2/1}$\\[-1pt]{\fontsize{6.5}{7.2}\selectfont$[0.084,\,0.118]$}} & \shortstack[c]{$0.293^{2/1}$\\[-1pt]{\fontsize{6.5}{7.2}\selectfont$[0.283,\,0.332]$}} & \shortstack[c]{$\mathbf{0.243}^{2/1}$\\[-1pt]{\fontsize{6.5}{7.2}\selectfont$[0.229,\,0.277]$}} & \shortstack[c]{$0.392^{0/0}$\\[-1pt]{\fontsize{6.5}{7.2}\selectfont$[0.345,\,0.494]$}} \\
 &  & Tonic RMSE $\downarrow$ & \shortstack[c]{$0.218^{2/1}$\\[-1pt]{\fontsize{6.5}{7.2}\selectfont$[0.195,\,0.260]$}} & \shortstack[c]{$0.288^{2/1}$\\[-1pt]{\fontsize{6.5}{7.2}\selectfont$[0.261,\,0.320]$}} & \shortstack[c]{$\mathbf{0.096}^{2/1}$\\[-1pt]{\fontsize{6.5}{7.2}\selectfont$[0.081,\,0.116]$}} & \shortstack[c]{$0.288^{2/1}$\\[-1pt]{\fontsize{6.5}{7.2}\selectfont$[0.278,\,0.327]$}} & \shortstack[c]{$\mathbf{0.237}^{2/1}$\\[-1pt]{\fontsize{6.5}{7.2}\selectfont$[0.221,\,0.269]$}} & \shortstack[c]{$0.386^{0/0}$\\[-1pt]{\fontsize{6.5}{7.2}\selectfont$[0.340,\,0.491]$}} \\
 &  & Driver F1 $\uparrow$ & \shortstack[c]{$0.129^{1/0}$\\[-1pt]{\fontsize{6.5}{7.2}\selectfont$[0.121,\,0.137]$}} & \shortstack[c]{$0.137^{2/0}$\\[-1pt]{\fontsize{6.5}{7.2}\selectfont$[0.129,\,0.146]$}} & \shortstack[c]{$\mathbf{0.271}^{2/1}$\\[-1pt]{\fontsize{6.5}{7.2}\selectfont$[0.251,\,0.285]$}} & \shortstack[c]{$0.093^{0/0}$\\[-1pt]{\fontsize{6.5}{7.2}\selectfont$[0.089,\,0.098]$}} & \shortstack[c]{$0.091^{0/0}$\\[-1pt]{\fontsize{6.5}{7.2}\selectfont$[0.085,\,0.099]$}} & \shortstack[c]{$\mathbf{0.109}^{0/0}$\\[-1pt]{\fontsize{6.5}{7.2}\selectfont$[0.098,\,0.115]$}} \\
 &  & Driver NRMSE $\downarrow$ & \shortstack[c]{$37.9^{0/0}$\\[-1pt]{\fontsize{6.5}{7.2}\selectfont$[32.0,\,52.8]$}} & \shortstack[c]{$38.3^{0/0}$\\[-1pt]{\fontsize{6.5}{7.2}\selectfont$[31.6,\,47.6]$}} & \shortstack[c]{$\mathbf{25.2}^{1/1}$\\[-1pt]{\fontsize{6.5}{7.2}\selectfont$[24.8,\,28.5]$}} & \shortstack[c]{$49.6^{1/0}$\\[-1pt]{\fontsize{6.5}{7.2}\selectfont$[46.8,\,59.2]$}} & \shortstack[c]{$58.8^{0/0}$\\[-1pt]{\fontsize{6.5}{7.2}\selectfont$[49.3,\,64.8]$}} & \shortstack[c]{$41.9^{0/0}$\\[-1pt]{\fontsize{6.5}{7.2}\selectfont$[39.8,\,50.2]$}} \\
\cline{2-9}
 & $r=10$ & Phasic RMSE $\downarrow$ & \shortstack[c]{$0.190^{3/0}$\\[-1pt]{\fontsize{6.5}{7.2}\selectfont$[0.168,\,0.223]$}} & \shortstack[c]{$0.197^{3/0}$\\[-1pt]{\fontsize{6.5}{7.2}\selectfont$[0.175,\,0.227]$}} & \shortstack[c]{$\mathbf{0.077}^{3/0}$\\[-1pt]{\fontsize{6.5}{7.2}\selectfont$[0.068,\,0.094]$}} & \shortstack[c]{$0.244^{3/0}$\\[-1pt]{\fontsize{6.5}{7.2}\selectfont$[0.236,\,0.274]$}} & \shortstack[c]{$\mathbf{0.220}^{3/0}$\\[-1pt]{\fontsize{6.5}{7.2}\selectfont$[0.205,\,0.240]$}} & \shortstack[c]{$0.368^{0/0}$\\[-1pt]{\fontsize{6.5}{7.2}\selectfont$[0.316,\,0.437]$}} \\
 &  & Tonic RMSE $\downarrow$ & \shortstack[c]{$0.187^{3/0}$\\[-1pt]{\fontsize{6.5}{7.2}\selectfont$[0.166,\,0.220]$}} & \shortstack[c]{$0.194^{3/0}$\\[-1pt]{\fontsize{6.5}{7.2}\selectfont$[0.173,\,0.225]$}} & \shortstack[c]{$\mathbf{0.074}^{3/0}$\\[-1pt]{\fontsize{6.5}{7.2}\selectfont$[0.066,\,0.091]$}} & \shortstack[c]{$0.238^{3/0}$\\[-1pt]{\fontsize{6.5}{7.2}\selectfont$[0.230,\,0.269]$}} & \shortstack[c]{$\mathbf{0.213}^{3/0}$\\[-1pt]{\fontsize{6.5}{7.2}\selectfont$[0.197,\,0.233]$}} & \shortstack[c]{$0.364^{0/0}$\\[-1pt]{\fontsize{6.5}{7.2}\selectfont$[0.312,\,0.433]$}} \\
 &  & Driver F1 $\uparrow$ & \shortstack[c]{$0.129^{1/0}$\\[-1pt]{\fontsize{6.5}{7.2}\selectfont$[0.122,\,0.136]$}} & \shortstack[c]{$0.135^{1/0}$\\[-1pt]{\fontsize{6.5}{7.2}\selectfont$[0.131,\,0.147]$}} & \shortstack[c]{$\mathbf{0.280}^{3/0}$\\[-1pt]{\fontsize{6.5}{7.2}\selectfont$[0.248,\,0.300]$}} & \shortstack[c]{$0.094^{1/0}$\\[-1pt]{\fontsize{6.5}{7.2}\selectfont$[0.089,\,0.099]$}} & \shortstack[c]{$0.090^{0/0}$\\[-1pt]{\fontsize{6.5}{7.2}\selectfont$[0.086,\,0.098]$}} & \shortstack[c]{$\mathbf{0.109}^{0/1}$\\[-1pt]{\fontsize{6.5}{7.2}\selectfont$[0.102,\,0.122]$}} \\
 &  & Driver NRMSE $\downarrow$ & \shortstack[c]{$38.2^{0/0}$\\[-1pt]{\fontsize{6.5}{7.2}\selectfont$[33.2,\,52.3]$}} & \shortstack[c]{$38.2^{1/0}$\\[-1pt]{\fontsize{6.5}{7.2}\selectfont$[30.4,\,46.4]$}} & \shortstack[c]{$\mathbf{25.0}^{3/0}$\\[-1pt]{\fontsize{6.5}{7.2}\selectfont$[23.1,\,26.3]$}} & \shortstack[c]{$47.5^{1/0}$\\[-1pt]{\fontsize{6.5}{7.2}\selectfont$[42.9,\,53.5]$}} & \shortstack[c]{$53.4^{0/0}$\\[-1pt]{\fontsize{6.5}{7.2}\selectfont$[48.1,\,63.3]$}} & \shortstack[c]{$42.4^{0/0}$\\[-1pt]{\fontsize{6.5}{7.2}\selectfont$[34.7,\,50.4]$}} \\
\hline
Q3 & $r=1$ & Phasic RMSE $\downarrow$ & \shortstack[c]{$0.429^{0/3}$\\[-1pt]{\fontsize{6.5}{7.2}\selectfont$[0.400,\,0.475]$}} & \shortstack[c]{$1.074^{0/3}$\\[-1pt]{\fontsize{6.5}{7.2}\selectfont$[0.966,\,1.143]$}} & \shortstack[c]{$\mathbf{0.210}^{0/3}$\\[-1pt]{\fontsize{6.5}{7.2}\selectfont$[0.188,\,0.297]$}} & \shortstack[c]{$0.428^{0/3}$\\[-1pt]{\fontsize{6.5}{7.2}\selectfont$[0.395,\,0.483]$}} & \shortstack[c]{$\mathbf{0.315}^{0/3}$\\[-1pt]{\fontsize{6.5}{7.2}\selectfont$[0.287,\,0.350]$}} & \shortstack[c]{$0.446^{0/0}$\\[-1pt]{\fontsize{6.5}{7.2}\selectfont$[0.410,\,0.514]$}} \\
 & (Equal) & Tonic RMSE $\downarrow$ & \shortstack[c]{$0.427^{0/3}$\\[-1pt]{\fontsize{6.5}{7.2}\selectfont$[0.399,\,0.473]$}} & \shortstack[c]{$1.072^{0/3}$\\[-1pt]{\fontsize{6.5}{7.2}\selectfont$[0.965,\,1.142]$}} & \shortstack[c]{$\mathbf{0.209}^{0/3}$\\[-1pt]{\fontsize{6.5}{7.2}\selectfont$[0.187,\,0.297]$}} & \shortstack[c]{$0.423^{0/3}$\\[-1pt]{\fontsize{6.5}{7.2}\selectfont$[0.390,\,0.479]$}} & \shortstack[c]{$\mathbf{0.309}^{0/3}$\\[-1pt]{\fontsize{6.5}{7.2}\selectfont$[0.280,\,0.343]$}} & \shortstack[c]{$0.442^{0/0}$\\[-1pt]{\fontsize{6.5}{7.2}\selectfont$[0.405,\,0.509]$}} \\
 &  & Driver F1 $\uparrow$ & \shortstack[c]{$0.120^{0/3}$\\[-1pt]{\fontsize{6.5}{7.2}\selectfont$[0.113,\,0.127]$}} & \shortstack[c]{$0.102^{0/3}$\\[-1pt]{\fontsize{6.5}{7.2}\selectfont$[0.096,\,0.109]$}} & \shortstack[c]{$\mathbf{0.247}^{0/2}$\\[-1pt]{\fontsize{6.5}{7.2}\selectfont$[0.231,\,0.263]$}} & \shortstack[c]{$0.091^{0/2}$\\[-1pt]{\fontsize{6.5}{7.2}\selectfont$[0.085,\,0.097]$}} & \shortstack[c]{$0.088^{0/0}$\\[-1pt]{\fontsize{6.5}{7.2}\selectfont$[0.084,\,0.095]$}} & \shortstack[c]{$\mathbf{0.161}^{3/0}$\\[-1pt]{\fontsize{6.5}{7.2}\selectfont$[0.151,\,0.182]$}} \\
 &  & Driver NRMSE $\downarrow$ & \shortstack[c]{$50.0^{0/2}$\\[-1pt]{\fontsize{6.5}{7.2}\selectfont$[40.9,\,58.9]$}} & \shortstack[c]{$54.8^{0/2}$\\[-1pt]{\fontsize{6.5}{7.2}\selectfont$[46.5,\,61.0]$}} & \shortstack[c]{$\mathbf{36.9}^{0/3}$\\[-1pt]{\fontsize{6.5}{7.2}\selectfont$[33.2,\,41.8]$}} & \shortstack[c]{$62.1^{0/3}$\\[-1pt]{\fontsize{6.5}{7.2}\selectfont$[53.7,\,65.0]$}} & \shortstack[c]{$59.8^{0/0}$\\[-1pt]{\fontsize{6.5}{7.2}\selectfont$[53.9,\,66.6]$}} & \shortstack[c]{$\mathbf{39.1}^{0/0}$\\[-1pt]{\fontsize{6.5}{7.2}\selectfont$[33.5,\,45.5]$}} \\
\cline{2-9}
 & $r=2$ & Phasic RMSE $\downarrow$ & \shortstack[c]{$0.275^{1/2}$\\[-1pt]{\fontsize{6.5}{7.2}\selectfont$[0.244,\,0.324]$}} & \shortstack[c]{$0.690^{1/2}$\\[-1pt]{\fontsize{6.5}{7.2}\selectfont$[0.595,\,0.747]$}} & \shortstack[c]{$\mathbf{0.161}^{1/2}$\\[-1pt]{\fontsize{6.5}{7.2}\selectfont$[0.128,\,0.185]$}} & \shortstack[c]{$0.359^{1/2}$\\[-1pt]{\fontsize{6.5}{7.2}\selectfont$[0.345,\,0.413]$}} & \shortstack[c]{$\mathbf{0.293}^{1/2}$\\[-1pt]{\fontsize{6.5}{7.2}\selectfont$[0.270,\,0.331]$}} & \shortstack[c]{$0.431^{0/0}$\\[-1pt]{\fontsize{6.5}{7.2}\selectfont$[0.372,\,0.514]$}} \\
 &  & Tonic RMSE $\downarrow$ & \shortstack[c]{$0.273^{1/2}$\\[-1pt]{\fontsize{6.5}{7.2}\selectfont$[0.243,\,0.321]$}} & \shortstack[c]{$0.688^{1/2}$\\[-1pt]{\fontsize{6.5}{7.2}\selectfont$[0.595,\,0.745]$}} & \shortstack[c]{$\mathbf{0.158}^{1/2}$\\[-1pt]{\fontsize{6.5}{7.2}\selectfont$[0.126,\,0.183]$}} & \shortstack[c]{$0.353^{1/2}$\\[-1pt]{\fontsize{6.5}{7.2}\selectfont$[0.340,\,0.409]$}} & \shortstack[c]{$\mathbf{0.287}^{1/2}$\\[-1pt]{\fontsize{6.5}{7.2}\selectfont$[0.264,\,0.323]$}} & \shortstack[c]{$0.425^{0/0}$\\[-1pt]{\fontsize{6.5}{7.2}\selectfont$[0.368,\,0.509]$}} \\
 &  & Driver F1 $\uparrow$ & \shortstack[c]{$0.131^{1/0}$\\[-1pt]{\fontsize{6.5}{7.2}\selectfont$[0.125,\,0.139]$}} & \shortstack[c]{$0.115^{1/2}$\\[-1pt]{\fontsize{6.5}{7.2}\selectfont$[0.110,\,0.125]$}} & \shortstack[c]{$\mathbf{0.255}^{0/2}$\\[-1pt]{\fontsize{6.5}{7.2}\selectfont$[0.245,\,0.270]$}} & \shortstack[c]{$0.092^{0/1}$\\[-1pt]{\fontsize{6.5}{7.2}\selectfont$[0.087,\,0.098]$}} & \shortstack[c]{$0.088^{0/0}$\\[-1pt]{\fontsize{6.5}{7.2}\selectfont$[0.084,\,0.098]$}} & \shortstack[c]{$\mathbf{0.123}^{0/1}$\\[-1pt]{\fontsize{6.5}{7.2}\selectfont$[0.113,\,0.134]$}} \\
 &  & Driver NRMSE $\downarrow$ & \shortstack[c]{$40.5^{1/0}$\\[-1pt]{\fontsize{6.5}{7.2}\selectfont$[34.1,\,52.5]$}} & \shortstack[c]{$49.1^{0/2}$\\[-1pt]{\fontsize{6.5}{7.2}\selectfont$[40.2,\,58.5]$}} & \shortstack[c]{$\mathbf{31.8}^{1/2}$\\[-1pt]{\fontsize{6.5}{7.2}\selectfont$[29.0,\,35.0]$}} & \shortstack[c]{$58.2^{1/0}$\\[-1pt]{\fontsize{6.5}{7.2}\selectfont$[50.1,\,63.0]$}} & \shortstack[c]{$60.4^{0/0}$\\[-1pt]{\fontsize{6.5}{7.2}\selectfont$[50.4,\,67.9]$}} & \shortstack[c]{$46.5^{0/0}$\\[-1pt]{\fontsize{6.5}{7.2}\selectfont$[42.3,\,52.7]$}} \\
\cline{2-9}
 & $r=3$ & Phasic RMSE $\downarrow$ & \shortstack[c]{$0.235^{2/1}$\\[-1pt]{\fontsize{6.5}{7.2}\selectfont$[0.206,\,0.281]$}} & \shortstack[c]{$0.437^{2/1}$\\[-1pt]{\fontsize{6.5}{7.2}\selectfont$[0.390,\,0.498]$}} & \shortstack[c]{$\mathbf{0.107}^{2/1}$\\[-1pt]{\fontsize{6.5}{7.2}\selectfont$[0.089,\,0.129]$}} & \shortstack[c]{$0.323^{2/1}$\\[-1pt]{\fontsize{6.5}{7.2}\selectfont$[0.310,\,0.367]$}} & \shortstack[c]{$\mathbf{0.268}^{2/1}$\\[-1pt]{\fontsize{6.5}{7.2}\selectfont$[0.251,\,0.308]$}} & \shortstack[c]{$0.409^{0/0}$\\[-1pt]{\fontsize{6.5}{7.2}\selectfont$[0.351,\,0.474]$}} \\
 &  & Tonic RMSE $\downarrow$ & \shortstack[c]{$0.232^{2/1}$\\[-1pt]{\fontsize{6.5}{7.2}\selectfont$[0.204,\,0.278]$}} & \shortstack[c]{$0.435^{2/1}$\\[-1pt]{\fontsize{6.5}{7.2}\selectfont$[0.390,\,0.497]$}} & \shortstack[c]{$\mathbf{0.104}^{2/1}$\\[-1pt]{\fontsize{6.5}{7.2}\selectfont$[0.087,\,0.128]$}} & \shortstack[c]{$0.317^{2/1}$\\[-1pt]{\fontsize{6.5}{7.2}\selectfont$[0.304,\,0.362]$}} & \shortstack[c]{$\mathbf{0.260}^{2/1}$\\[-1pt]{\fontsize{6.5}{7.2}\selectfont$[0.245,\,0.300]$}} & \shortstack[c]{$0.404^{0/0}$\\[-1pt]{\fontsize{6.5}{7.2}\selectfont$[0.347,\,0.468]$}} \\
 &  & Driver F1 $\uparrow$ & \shortstack[c]{$0.133^{1/0}$\\[-1pt]{\fontsize{6.5}{7.2}\selectfont$[0.125,\,0.141]$}} & \shortstack[c]{$0.136^{2/1}$\\[-1pt]{\fontsize{6.5}{7.2}\selectfont$[0.126,\,0.143]$}} & \shortstack[c]{$\mathbf{0.280}^{2/1}$\\[-1pt]{\fontsize{6.5}{7.2}\selectfont$[0.257,\,0.288]$}} & \shortstack[c]{$0.094^{1/0}$\\[-1pt]{\fontsize{6.5}{7.2}\selectfont$[0.088,\,0.098]$}} & \shortstack[c]{$0.090^{0/0}$\\[-1pt]{\fontsize{6.5}{7.2}\selectfont$[0.084,\,0.097]$}} & \shortstack[c]{$\mathbf{0.114}^{0/1}$\\[-1pt]{\fontsize{6.5}{7.2}\selectfont$[0.107,\,0.122]$}} \\
 &  & Driver NRMSE $\downarrow$ & \shortstack[c]{$38.5^{1/0}$\\[-1pt]{\fontsize{6.5}{7.2}\selectfont$[32.4,\,52.2]$}} & \shortstack[c]{$42.8^{2/1}$\\[-1pt]{\fontsize{6.5}{7.2}\selectfont$[38.4,\,52.7]$}} & \shortstack[c]{$\mathbf{28.4}^{2/1}$\\[-1pt]{\fontsize{6.5}{7.2}\selectfont$[26.2,\,32.6]$}} & \shortstack[c]{$54.9^{1/0}$\\[-1pt]{\fontsize{6.5}{7.2}\selectfont$[48.9,\,63.0]$}} & \shortstack[c]{$59.0^{0/0}$\\[-1pt]{\fontsize{6.5}{7.2}\selectfont$[54.6,\,67.8]$}} & \shortstack[c]{$51.6^{0/0}$\\[-1pt]{\fontsize{6.5}{7.2}\selectfont$[41.4,\,54.2]$}} \\
\cline{2-9}
 & $r=10$ & Phasic RMSE $\downarrow$ & \shortstack[c]{$0.190^{3/0}$\\[-1pt]{\fontsize{6.5}{7.2}\selectfont$[0.167,\,0.225]$}} & \shortstack[c]{$0.198^{3/0}$\\[-1pt]{\fontsize{6.5}{7.2}\selectfont$[0.175,\,0.233]$}} & \shortstack[c]{$\mathbf{0.074}^{3/0}$\\[-1pt]{\fontsize{6.5}{7.2}\selectfont$[0.064,\,0.091]$}} & \shortstack[c]{$0.248^{3/0}$\\[-1pt]{\fontsize{6.5}{7.2}\selectfont$[0.241,\,0.278]$}} & \shortstack[c]{$\mathbf{0.224}^{3/0}$\\[-1pt]{\fontsize{6.5}{7.2}\selectfont$[0.208,\,0.247]$}} & \shortstack[c]{$0.391^{0/0}$\\[-1pt]{\fontsize{6.5}{7.2}\selectfont$[0.340,\,0.448]$}} \\
 &  & Tonic RMSE $\downarrow$ & \shortstack[c]{$0.187^{3/0}$\\[-1pt]{\fontsize{6.5}{7.2}\selectfont$[0.165,\,0.222]$}} & \shortstack[c]{$0.196^{3/0}$\\[-1pt]{\fontsize{6.5}{7.2}\selectfont$[0.174,\,0.231]$}} & \shortstack[c]{$\mathbf{0.072}^{3/0}$\\[-1pt]{\fontsize{6.5}{7.2}\selectfont$[0.062,\,0.088]$}} & \shortstack[c]{$0.242^{3/0}$\\[-1pt]{\fontsize{6.5}{7.2}\selectfont$[0.235,\,0.274]$}} & \shortstack[c]{$\mathbf{0.218}^{3/0}$\\[-1pt]{\fontsize{6.5}{7.2}\selectfont$[0.200,\,0.240]$}} & \shortstack[c]{$0.386^{0/0}$\\[-1pt]{\fontsize{6.5}{7.2}\selectfont$[0.335,\,0.443]$}} \\
 &  & Driver F1 $\uparrow$ & \shortstack[c]{$0.131^{1/0}$\\[-1pt]{\fontsize{6.5}{7.2}\selectfont$[0.123,\,0.138]$}} & \shortstack[c]{$0.139^{3/0}$\\[-1pt]{\fontsize{6.5}{7.2}\selectfont$[0.135,\,0.150]$}} & \shortstack[c]{$\mathbf{0.298}^{3/0}$\\[-1pt]{\fontsize{6.5}{7.2}\selectfont$[0.270,\,0.318]$}} & \shortstack[c]{$0.095^{2/0}$\\[-1pt]{\fontsize{6.5}{7.2}\selectfont$[0.089,\,0.099]$}} & \shortstack[c]{$0.090^{0/0}$\\[-1pt]{\fontsize{6.5}{7.2}\selectfont$[0.085,\,0.098]$}} & \shortstack[c]{$\mathbf{0.107}^{0/1}$\\[-1pt]{\fontsize{6.5}{7.2}\selectfont$[0.099,\,0.114]$}} \\
 &  & Driver NRMSE $\downarrow$ & \shortstack[c]{$37.9^{0/0}$\\[-1pt]{\fontsize{6.5}{7.2}\selectfont$[32.6,\,53.2]$}} & \shortstack[c]{$38.3^{3/0}$\\[-1pt]{\fontsize{6.5}{7.2}\selectfont$[30.6,\,46.8]$}} & \shortstack[c]{$\mathbf{24.5}^{3/0}$\\[-1pt]{\fontsize{6.5}{7.2}\selectfont$[23.5,\,27.5]$}} & \shortstack[c]{$\mathbf{48.7}^{1/0}$\\[-1pt]{\fontsize{6.5}{7.2}\selectfont$[46.1,\,58.6]$}} & \shortstack[c]{$59.9^{0/0}$\\[-1pt]{\fontsize{6.5}{7.2}\selectfont$[50.7,\,63.9]$}} & \shortstack[c]{$\mathbf{47.5}^{0/0}$\\[-1pt]{\fontsize{6.5}{7.2}\selectfont$[33.2,\,53.9]$}} \\
\hline\end{tabular*}\endgroup
\par\vspace{4pt}\noindent
\parbox{\textwidth}{\footnotesize Synthetic validation at 13~dB; median [95\% CI], $n=20$ recordings. $K$: Laguerre basis count; $\lambda_u=\lambda_T=0.01$. RMSE ($\mu$S); driver NRMSE (\%). $\lambda_1=0.001$; ordered weights follow $\lambda_q=0.001r^{q-1}$. Superscript $a/b$: significant wins/losses against the other three ridge profiles at the same $K$, order, mode, and metric. Bold values significantly outperform every nonbold value across $K=3,4,5$ at the same ridge profile, order, mode, and metric. Wilcoxon--Pratt tests used Holm correction ($p_{\mathrm{adj}}<0.05$).}
\end{table*}

\clearpage

\begin{table*}[!p]
\caption{Sensitivity to Driver Penalty Across Noise Levels}
\label{tab:lambda_u_sensitivity}
\centering\begingroup\footnotesize
\setlength{\tabcolsep}{1.5pt}\renewcommand{\arraystretch}{1.02}
\begin{tabular*}{\textwidth}{@{\extracolsep{\fill}}lllcccccc@{}}
\hline
 & & & \multicolumn{2}{c}{13 dB} & \multicolumn{2}{c}{23 dB} & \multicolumn{2}{c}{33 dB} \\
\cline{4-5}\cline{6-7}\cline{8-9}
Group & Model & Metric & $\lambda_u=0.01$ & $0.003$ & $\lambda_u=0.01$ & $0.003$ & $\lambda_u=0.01$ & $0.003$ \\
\hline
Frozen-kernel & Q1 & Phasic RMSE $\downarrow$ & \shortstack[c]{$\mathbf{0.177}^{0/2}$\\[-1pt]{\fontsize{6.5}{7.2}\selectfont$[0.157,\,0.201]$}} & \shortstack[c]{$0.738^{2/0}$\\[-1pt]{\fontsize{6.5}{7.2}\selectfont$[0.673,\,0.804]$}} & \shortstack[c]{$\mathbf{0.035}^{0/0}$\\[-1pt]{\fontsize{6.5}{7.2}\selectfont$[0.027,\,0.044]$}} & \shortstack[c]{$0.110^{0/2}$\\[-1pt]{\fontsize{6.5}{7.2}\selectfont$[0.097,\,0.121]$}} & \shortstack[c]{$\mathbf{0.031}^{1/0}$\\[-1pt]{\fontsize{6.5}{7.2}\selectfont$[0.026,\,0.043]$}} & \shortstack[c]{$0.079^{0/2}$\\[-1pt]{\fontsize{6.5}{7.2}\selectfont$[0.072,\,0.088]$}} \\
 &  & Tonic RMSE $\downarrow$ & \shortstack[c]{$\mathbf{0.173}^{0/2}$\\[-1pt]{\fontsize{6.5}{7.2}\selectfont$[0.154,\,0.198]$}} & \shortstack[c]{$0.737^{2/0}$\\[-1pt]{\fontsize{6.5}{7.2}\selectfont$[0.672,\,0.802]$}} & \shortstack[c]{$\mathbf{0.033}^{0/0}$\\[-1pt]{\fontsize{6.5}{7.2}\selectfont$[0.026,\,0.042]$}} & \shortstack[c]{$0.110^{0/2}$\\[-1pt]{\fontsize{6.5}{7.2}\selectfont$[0.096,\,0.120]$}} & \shortstack[c]{$\mathbf{0.031}^{1/0}$\\[-1pt]{\fontsize{6.5}{7.2}\selectfont$[0.026,\,0.042]$}} & \shortstack[c]{$0.079^{0/2}$\\[-1pt]{\fontsize{6.5}{7.2}\selectfont$[0.072,\,0.088]$}} \\
 &  & Driver F1 $\uparrow$ & \shortstack[c]{$\mathbf{0.124}^{0/2}$\\[-1pt]{\fontsize{6.5}{7.2}\selectfont$[0.116,\,0.131]$}} & \shortstack[c]{$0.098^{0/1}$\\[-1pt]{\fontsize{6.5}{7.2}\selectfont$[0.092,\,0.104]$}} & \shortstack[c]{$\mathbf{0.319}^{0/2}$\\[-1pt]{\fontsize{6.5}{7.2}\selectfont$[0.297,\,0.335]$}} & \shortstack[c]{$0.169^{0/2}$\\[-1pt]{\fontsize{6.5}{7.2}\selectfont$[0.164,\,0.178]$}} & \shortstack[c]{$\mathbf{0.486}^{0/2}$\\[-1pt]{\fontsize{6.5}{7.2}\selectfont$[0.467,\,0.508]$}} & \shortstack[c]{$0.394^{0/2}$\\[-1pt]{\fontsize{6.5}{7.2}\selectfont$[0.366,\,0.433]$}} \\
 &  & Driver NRMSE $\downarrow$ & \shortstack[c]{$\mathbf{40.8}^{0/2}$\\[-1pt]{\fontsize{6.5}{7.2}\selectfont$[34.7,\,54.4]$}} & \shortstack[c]{$54.3^{0/1}$\\[-1pt]{\fontsize{6.5}{7.2}\selectfont$[46.4,\,61.6]$}} & \shortstack[c]{$\mathbf{34.5}^{0/2}$\\[-1pt]{\fontsize{6.5}{7.2}\selectfont$[28.0,\,42.0]$}} & \shortstack[c]{$45.3^{0/2}$\\[-1pt]{\fontsize{6.5}{7.2}\selectfont$[34.6,\,58.7]$}} & \shortstack[c]{$\mathbf{30.3}^{0/2}$\\[-1pt]{\fontsize{6.5}{7.2}\selectfont$[24.4,\,36.2]$}} & \shortstack[c]{$47.1^{0/2}$\\[-1pt]{\fontsize{6.5}{7.2}\selectfont$[38.8,\,57.7]$}} \\
 &  & Small-event recall $\uparrow$ & \shortstack[c]{$0.597^{2/0}$\\[-1pt]{\fontsize{6.5}{7.2}\selectfont$[0.517,\,0.667]$}} & \shortstack[c]{$\mathbf{0.850}^{0/1}$\\[-1pt]{\fontsize{6.5}{7.2}\selectfont$[0.801,\,0.875]$}} & \shortstack[c]{$0.263^{0/0}$\\[-1pt]{\fontsize{6.5}{7.2}\selectfont$[0.167,\,0.333]$}} & \shortstack[c]{$\mathbf{0.500}^{1/0}$\\[-1pt]{\fontsize{6.5}{7.2}\selectfont$[0.388,\,0.581]$}} & \shortstack[c]{$0.118^{0/2}$\\[-1pt]{\fontsize{6.5}{7.2}\selectfont$[0.087,\,0.179]$}} & \shortstack[c]{$\mathbf{0.272}^{1/1}$\\[-1pt]{\fontsize{6.5}{7.2}\selectfont$[0.195,\,0.345]$}} \\
\cline{2-9}
 & Q2 & Phasic RMSE $\downarrow$ & \shortstack[c]{$\mathbf{0.099}^{1/1}$\\[-1pt]{\fontsize{6.5}{7.2}\selectfont$[0.084,\,0.118]$}} & \shortstack[c]{$1.392^{1/1}$\\[-1pt]{\fontsize{6.5}{7.2}\selectfont$[1.255,\,1.471]$}} & \shortstack[c]{$\mathbf{0.036}^{0/0}$\\[-1pt]{\fontsize{6.5}{7.2}\selectfont$[0.030,\,0.045]$}} & \shortstack[c]{$0.089^{1/1}$\\[-1pt]{\fontsize{6.5}{7.2}\selectfont$[0.078,\,0.106]$}} & \shortstack[c]{$\mathbf{0.035}^{0/0}$\\[-1pt]{\fontsize{6.5}{7.2}\selectfont$[0.029,\,0.042]$}} & \shortstack[c]{$0.065^{1/1}$\\[-1pt]{\fontsize{6.5}{7.2}\selectfont$[0.054,\,0.073]$}} \\
 &  & Tonic RMSE $\downarrow$ & \shortstack[c]{$\mathbf{0.096}^{1/1}$\\[-1pt]{\fontsize{6.5}{7.2}\selectfont$[0.081,\,0.116]$}} & \shortstack[c]{$1.391^{1/1}$\\[-1pt]{\fontsize{6.5}{7.2}\selectfont$[1.254,\,1.470]$}} & \shortstack[c]{$\mathbf{0.036}^{0/0}$\\[-1pt]{\fontsize{6.5}{7.2}\selectfont$[0.029,\,0.043]$}} & \shortstack[c]{$0.088^{1/1}$\\[-1pt]{\fontsize{6.5}{7.2}\selectfont$[0.077,\,0.106]$}} & \shortstack[c]{$\mathbf{0.034}^{0/0}$\\[-1pt]{\fontsize{6.5}{7.2}\selectfont$[0.029,\,0.041]$}} & \shortstack[c]{$0.064^{1/1}$\\[-1pt]{\fontsize{6.5}{7.2}\selectfont$[0.054,\,0.073]$}} \\
 &  & Driver F1 $\uparrow$ & \shortstack[c]{$\mathbf{0.271}^{1/1}$\\[-1pt]{\fontsize{6.5}{7.2}\selectfont$[0.251,\,0.285]$}} & \shortstack[c]{$0.097^{0/1}$\\[-1pt]{\fontsize{6.5}{7.2}\selectfont$[0.091,\,0.106]$}} & \shortstack[c]{$\mathbf{0.527}^{1/1}$\\[-1pt]{\fontsize{6.5}{7.2}\selectfont$[0.512,\,0.562]$}} & \shortstack[c]{$0.295^{1/1}$\\[-1pt]{\fontsize{6.5}{7.2}\selectfont$[0.281,\,0.321]$}} & \shortstack[c]{$0.599^{1/0}$\\[-1pt]{\fontsize{6.5}{7.2}\selectfont$[0.571,\,0.625]$}} & \shortstack[c]{$0.578^{1/0}$\\[-1pt]{\fontsize{6.5}{7.2}\selectfont$[0.560,\,0.609]$}} \\
 &  & Driver NRMSE $\downarrow$ & \shortstack[c]{$\mathbf{25.2}^{1/0}$\\[-1pt]{\fontsize{6.5}{7.2}\selectfont$[24.8,\,28.5]$}} & \shortstack[c]{$58.7^{0/1}$\\[-1pt]{\fontsize{6.5}{7.2}\selectfont$[53.6,\,63.8]$}} & \shortstack[c]{$\mathbf{23.3}^{1/0}$\\[-1pt]{\fontsize{6.5}{7.2}\selectfont$[22.4,\,25.5]$}} & \shortstack[c]{$36.9^{1/1}$\\[-1pt]{\fontsize{6.5}{7.2}\selectfont$[27.5,\,40.7]$}} & \shortstack[c]{$\mathbf{23.3}^{1/0}$\\[-1pt]{\fontsize{6.5}{7.2}\selectfont$[21.8,\,25.5]$}} & \shortstack[c]{$30.3^{1/1}$\\[-1pt]{\fontsize{6.5}{7.2}\selectfont$[25.9,\,35.2]$}} \\
 &  & Small-event recall $\uparrow$ & \shortstack[c]{$0.406^{1/1}$\\[-1pt]{\fontsize{6.5}{7.2}\selectfont$[0.363,\,0.461]$}} & \shortstack[c]{$\mathbf{0.875}^{1/0}$\\[-1pt]{\fontsize{6.5}{7.2}\selectfont$[0.838,\,0.902]$}} & \shortstack[c]{$0.314^{0/0}$\\[-1pt]{\fontsize{6.5}{7.2}\selectfont$[0.222,\,0.348]$}} & \shortstack[c]{$0.366^{0/2}$\\[-1pt]{\fontsize{6.5}{7.2}\selectfont$[0.257,\,0.461]$}} & \shortstack[c]{$\mathbf{0.300}^{1/0}$\\[-1pt]{\fontsize{6.5}{7.2}\selectfont$[0.216,\,0.382]$}} & \shortstack[c]{$0.218^{0/2}$\\[-1pt]{\fontsize{6.5}{7.2}\selectfont$[0.129,\,0.268]$}} \\
\cline{2-9}
 & Q3 & Phasic RMSE $\downarrow$ & \shortstack[c]{$\mathbf{0.074}^{2/0}$\\[-1pt]{\fontsize{6.5}{7.2}\selectfont$[0.064,\,0.091]$}} & \shortstack[c]{$1.423^{0/2}$\\[-1pt]{\fontsize{6.5}{7.2}\selectfont$[1.294,\,1.653]$}} & \shortstack[c]{$\mathbf{0.036}^{0/0}$\\[-1pt]{\fontsize{6.5}{7.2}\selectfont$[0.030,\,0.045]$}} & \shortstack[c]{$0.070^{2/0}$\\[-1pt]{\fontsize{6.5}{7.2}\selectfont$[0.056,\,0.083]$}} & \shortstack[c]{$\mathbf{0.033}^{0/1}$\\[-1pt]{\fontsize{6.5}{7.2}\selectfont$[0.031,\,0.044]$}} & \shortstack[c]{$0.061^{2/0}$\\[-1pt]{\fontsize{6.5}{7.2}\selectfont$[0.048,\,0.068]$}} \\
 &  & Tonic RMSE $\downarrow$ & \shortstack[c]{$\mathbf{0.072}^{2/0}$\\[-1pt]{\fontsize{6.5}{7.2}\selectfont$[0.062,\,0.088]$}} & \shortstack[c]{$1.421^{0/2}$\\[-1pt]{\fontsize{6.5}{7.2}\selectfont$[1.293,\,1.651]$}} & \shortstack[c]{$\mathbf{0.034}^{0/0}$\\[-1pt]{\fontsize{6.5}{7.2}\selectfont$[0.030,\,0.043]$}} & \shortstack[c]{$0.070^{2/0}$\\[-1pt]{\fontsize{6.5}{7.2}\selectfont$[0.056,\,0.083]$}} & \shortstack[c]{$\mathbf{0.032}^{0/1}$\\[-1pt]{\fontsize{6.5}{7.2}\selectfont$[0.030,\,0.043]$}} & \shortstack[c]{$0.061^{2/0}$\\[-1pt]{\fontsize{6.5}{7.2}\selectfont$[0.048,\,0.068]$}} \\
 &  & Driver F1 $\uparrow$ & \shortstack[c]{$\mathbf{0.298}^{2/0}$\\[-1pt]{\fontsize{6.5}{7.2}\selectfont$[0.270,\,0.318]$}} & \shortstack[c]{$0.108^{2/0}$\\[-1pt]{\fontsize{6.5}{7.2}\selectfont$[0.100,\,0.116]$}} & \shortstack[c]{$\mathbf{0.547}^{2/0}$\\[-1pt]{\fontsize{6.5}{7.2}\selectfont$[0.526,\,0.576]$}} & \shortstack[c]{$0.406^{2/0}$\\[-1pt]{\fontsize{6.5}{7.2}\selectfont$[0.396,\,0.439]$}} & \shortstack[c]{$\mathbf{0.611}^{1/0}$\\[-1pt]{\fontsize{6.5}{7.2}\selectfont$[0.574,\,0.635]$}} & \shortstack[c]{$0.550^{1/0}$\\[-1pt]{\fontsize{6.5}{7.2}\selectfont$[0.528,\,0.605]$}} \\
 &  & Driver NRMSE $\downarrow$ & \shortstack[c]{$\mathbf{24.5}^{1/0}$\\[-1pt]{\fontsize{6.5}{7.2}\selectfont$[23.5,\,27.5]$}} & \shortstack[c]{$44.0^{2/0}$\\[-1pt]{\fontsize{6.5}{7.2}\selectfont$[41.3,\,49.4]$}} & \shortstack[c]{$\mathbf{23.2}^{1/0}$\\[-1pt]{\fontsize{6.5}{7.2}\selectfont$[21.4,\,25.6]$}} & \shortstack[c]{$24.3^{2/0}$\\[-1pt]{\fontsize{6.5}{7.2}\selectfont$[23.1,\,27.1]$}} & \shortstack[c]{$\mathbf{23.2}^{1/0}$\\[-1pt]{\fontsize{6.5}{7.2}\selectfont$[21.5,\,25.5]$}} & \shortstack[c]{$24.4^{2/0}$\\[-1pt]{\fontsize{6.5}{7.2}\selectfont$[22.8,\,27.4]$}} \\
 &  & Small-event recall $\uparrow$ & \shortstack[c]{$0.343^{0/2}$\\[-1pt]{\fontsize{6.5}{7.2}\selectfont$[0.325,\,0.408]$}} & \shortstack[c]{$\mathbf{0.897}^{0/0}$\\[-1pt]{\fontsize{6.5}{7.2}\selectfont$[0.871,\,0.948]$}} & \shortstack[c]{$0.314^{0/0}$\\[-1pt]{\fontsize{6.5}{7.2}\selectfont$[0.183,\,0.348]$}} & \shortstack[c]{$\mathbf{0.487}^{1/0}$\\[-1pt]{\fontsize{6.5}{7.2}\selectfont$[0.433,\,0.545]$}} & \shortstack[c]{$0.310^{1/0}$\\[-1pt]{\fontsize{6.5}{7.2}\selectfont$[0.265,\,0.382]$}} & \shortstack[c]{$\mathbf{0.444}^{2/0}$\\[-1pt]{\fontsize{6.5}{7.2}\selectfont$[0.408,\,0.597]$}} \\
\hline
Individual refit & Q1 & Phasic RMSE $\downarrow$ & \shortstack[c]{$\mathbf{0.221}^{2/0}$\\[-1pt]{\fontsize{6.5}{7.2}\selectfont$[0.209,\,0.244]$}} & \shortstack[c]{$0.569^{1/1}$\\[-1pt]{\fontsize{6.5}{7.2}\selectfont$[0.526,\,0.607]$}} & \shortstack[c]{$\mathbf{0.035}^{0/0}$\\[-1pt]{\fontsize{6.5}{7.2}\selectfont$[0.030,\,0.043]$}} & \shortstack[c]{$0.114^{1/0}$\\[-1pt]{\fontsize{6.5}{7.2}\selectfont$[0.103,\,0.124]$}} & \shortstack[c]{$\mathbf{0.030}^{0/0}$\\[-1pt]{\fontsize{6.5}{7.2}\selectfont$[0.026,\,0.039]$}} & \shortstack[c]{$0.075^{0/2}$\\[-1pt]{\fontsize{6.5}{7.2}\selectfont$[0.071,\,0.090]$}} \\
 &  & Tonic RMSE $\downarrow$ & \shortstack[c]{$\mathbf{0.215}^{2/0}$\\[-1pt]{\fontsize{6.5}{7.2}\selectfont$[0.203,\,0.239]$}} & \shortstack[c]{$0.565^{1/1}$\\[-1pt]{\fontsize{6.5}{7.2}\selectfont$[0.523,\,0.604]$}} & \shortstack[c]{$\mathbf{0.034}^{0/0}$\\[-1pt]{\fontsize{6.5}{7.2}\selectfont$[0.029,\,0.042]$}} & \shortstack[c]{$0.113^{1/0}$\\[-1pt]{\fontsize{6.5}{7.2}\selectfont$[0.102,\,0.124]$}} & \shortstack[c]{$\mathbf{0.030}^{0/0}$\\[-1pt]{\fontsize{6.5}{7.2}\selectfont$[0.025,\,0.039]$}} & \shortstack[c]{$0.074^{0/2}$\\[-1pt]{\fontsize{6.5}{7.2}\selectfont$[0.071,\,0.090]$}} \\
 &  & Driver F1 $\uparrow$ & \shortstack[c]{$\mathbf{0.096}^{2/0}$\\[-1pt]{\fontsize{6.5}{7.2}\selectfont$[0.087,\,0.100]$}} & \shortstack[c]{$0.091^{1/0}$\\[-1pt]{\fontsize{6.5}{7.2}\selectfont$[0.083,\,0.097]$}} & \shortstack[c]{$\mathbf{0.300}^{0/2}$\\[-1pt]{\fontsize{6.5}{7.2}\selectfont$[0.286,\,0.324]$}} & \shortstack[c]{$0.157^{2/0}$\\[-1pt]{\fontsize{6.5}{7.2}\selectfont$[0.151,\,0.161]$}} & \shortstack[c]{$\mathbf{0.498}^{0/2}$\\[-1pt]{\fontsize{6.5}{7.2}\selectfont$[0.477,\,0.510]$}} & \shortstack[c]{$0.390^{0/2}$\\[-1pt]{\fontsize{6.5}{7.2}\selectfont$[0.367,\,0.434]$}} \\
 &  & Driver NRMSE $\downarrow$ & \shortstack[c]{$\mathbf{47.9}^{2/0}$\\[-1pt]{\fontsize{6.5}{7.2}\selectfont$[42.8,\,50.5]$}} & \shortstack[c]{$59.8^{1/0}$\\[-1pt]{\fontsize{6.5}{7.2}\selectfont$[53.2,\,64.9]$}} & \shortstack[c]{$\mathbf{35.3}^{0/0}$\\[-1pt]{\fontsize{6.5}{7.2}\selectfont$[28.0,\,42.3]$}} & \shortstack[c]{$45.8^{0/1}$\\[-1pt]{\fontsize{6.5}{7.2}\selectfont$[35.3,\,54.9]$}} & \shortstack[c]{$\mathbf{30.2}^{0/0}$\\[-1pt]{\fontsize{6.5}{7.2}\selectfont$[25.2,\,36.1]$}} & \shortstack[c]{$47.2^{0/2}$\\[-1pt]{\fontsize{6.5}{7.2}\selectfont$[39.1,\,57.4]$}} \\
 &  & Small-event recall $\uparrow$ & \shortstack[c]{$0.823^{0/2}$\\[-1pt]{\fontsize{6.5}{7.2}\selectfont$[0.771,\,0.882]$}} & \shortstack[c]{$\mathbf{0.892}^{1/0}$\\[-1pt]{\fontsize{6.5}{7.2}\selectfont$[0.875,\,0.921]$}} & \shortstack[c]{$0.274^{1/0}$\\[-1pt]{\fontsize{6.5}{7.2}\selectfont$[0.146,\,0.333]$}} & \shortstack[c]{$\mathbf{0.485}^{0/2}$\\[-1pt]{\fontsize{6.5}{7.2}\selectfont$[0.444,\,0.583]$}} & \shortstack[c]{$0.167^{0/0}$\\[-1pt]{\fontsize{6.5}{7.2}\selectfont$[0.118,\,0.194]$}} & \shortstack[c]{$\mathbf{0.250}^{0/0}$\\[-1pt]{\fontsize{6.5}{7.2}\selectfont$[0.189,\,0.314]$}} \\
\cline{2-9}
 & Q2 & Phasic RMSE $\downarrow$ & \shortstack[c]{$\mathbf{0.267}^{1/1}$\\[-1pt]{\fontsize{6.5}{7.2}\selectfont$[0.249,\,0.307]$}} & \shortstack[c]{$0.471^{2/0}$\\[-1pt]{\fontsize{6.5}{7.2}\selectfont$[0.405,\,0.535]$}} & \shortstack[c]{$\mathbf{0.036}^{0/0}$\\[-1pt]{\fontsize{6.5}{7.2}\selectfont$[0.030,\,0.043]$}} & \shortstack[c]{$0.105^{1/0}$\\[-1pt]{\fontsize{6.5}{7.2}\selectfont$[0.099,\,0.131]$}} & \shortstack[c]{$\mathbf{0.031}^{0/0}$\\[-1pt]{\fontsize{6.5}{7.2}\selectfont$[0.024,\,0.037]$}} & \shortstack[c]{$0.059^{2/0}$\\[-1pt]{\fontsize{6.5}{7.2}\selectfont$[0.051,\,0.065]$}} \\
 &  & Tonic RMSE $\downarrow$ & \shortstack[c]{$\mathbf{0.259}^{1/1}$\\[-1pt]{\fontsize{6.5}{7.2}\selectfont$[0.243,\,0.301]$}} & \shortstack[c]{$0.466^{2/0}$\\[-1pt]{\fontsize{6.5}{7.2}\selectfont$[0.399,\,0.529]$}} & \shortstack[c]{$\mathbf{0.034}^{0/0}$\\[-1pt]{\fontsize{6.5}{7.2}\selectfont$[0.029,\,0.042]$}} & \shortstack[c]{$0.104^{1/0}$\\[-1pt]{\fontsize{6.5}{7.2}\selectfont$[0.099,\,0.130]$}} & \shortstack[c]{$\mathbf{0.030}^{0/0}$\\[-1pt]{\fontsize{6.5}{7.2}\selectfont$[0.024,\,0.036]$}} & \shortstack[c]{$0.059^{2/0}$\\[-1pt]{\fontsize{6.5}{7.2}\selectfont$[0.051,\,0.065]$}} \\
 &  & Driver F1 $\uparrow$ & \shortstack[c]{$\mathbf{0.088}^{1/1}$\\[-1pt]{\fontsize{6.5}{7.2}\selectfont$[0.084,\,0.098]$}} & \shortstack[c]{$0.089^{0/2}$\\[-1pt]{\fontsize{6.5}{7.2}\selectfont$[0.081,\,0.095]$}} & \shortstack[c]{$\mathbf{0.444}^{1/1}$\\[-1pt]{\fontsize{6.5}{7.2}\selectfont$[0.430,\,0.479]$}} & \shortstack[c]{$0.136^{1/1}$\\[-1pt]{\fontsize{6.5}{7.2}\selectfont$[0.126,\,0.142]$}} & \shortstack[c]{$0.650^{1/1}$\\[-1pt]{\fontsize{6.5}{7.2}\selectfont$[0.628,\,0.698]$}} & \shortstack[c]{$0.641^{1/1}$\\[-1pt]{\fontsize{6.5}{7.2}\selectfont$[0.619,\,0.693]$}} \\
 &  & Driver NRMSE $\downarrow$ & \shortstack[c]{$\mathbf{58.9}^{0/1}$\\[-1pt]{\fontsize{6.5}{7.2}\selectfont$[51.6,\,65.9]$}} & \shortstack[c]{$63.9^{0/1}$\\[-1pt]{\fontsize{6.5}{7.2}\selectfont$[57.3,\,67.7]$}} & \shortstack[c]{$\mathbf{29.4}^{1/0}$\\[-1pt]{\fontsize{6.5}{7.2}\selectfont$[24.5,\,37.6]$}} & \shortstack[c]{$35.8^{2/0}$\\[-1pt]{\fontsize{6.5}{7.2}\selectfont$[30.6,\,42.5]$}} & \shortstack[c]{$\mathbf{28.0}^{1/0}$\\[-1pt]{\fontsize{6.5}{7.2}\selectfont$[24.9,\,33.9]$}} & \shortstack[c]{$30.8^{2/0}$\\[-1pt]{\fontsize{6.5}{7.2}\selectfont$[27.5,\,40.5]$}} \\
 &  & Small-event recall $\uparrow$ & \shortstack[c]{$0.889^{1/0}$\\[-1pt]{\fontsize{6.5}{7.2}\selectfont$[0.871,\,0.913]$}} & \shortstack[c]{$0.889^{1/0}$\\[-1pt]{\fontsize{6.5}{7.2}\selectfont$[0.875,\,0.940]$}} & \shortstack[c]{$0.229^{0/0}$\\[-1pt]{\fontsize{6.5}{7.2}\selectfont$[0.153,\,0.250]$}} & \shortstack[c]{$\mathbf{0.618}^{1/0}$\\[-1pt]{\fontsize{6.5}{7.2}\selectfont$[0.575,\,0.750]$}} & \shortstack[c]{$0.101^{0/0}$\\[-1pt]{\fontsize{6.5}{7.2}\selectfont$[0.075,\,0.133]$}} & \shortstack[c]{$\mathbf{0.250}^{0/0}$\\[-1pt]{\fontsize{6.5}{7.2}\selectfont$[0.174,\,0.314]$}} \\
\cline{2-9}
 & Q3 & Phasic RMSE $\downarrow$ & \shortstack[c]{$\mathbf{0.315}^{0/2}$\\[-1pt]{\fontsize{6.5}{7.2}\selectfont$[0.287,\,0.350]$}} & \shortstack[c]{$0.609^{0/2}$\\[-1pt]{\fontsize{6.5}{7.2}\selectfont$[0.537,\,0.698]$}} & \shortstack[c]{$\mathbf{0.034}^{0/0}$\\[-1pt]{\fontsize{6.5}{7.2}\selectfont$[0.028,\,0.042]$}} & \shortstack[c]{$0.126^{0/2}$\\[-1pt]{\fontsize{6.5}{7.2}\selectfont$[0.116,\,0.143]$}} & \shortstack[c]{$\mathbf{0.032}^{0/0}$\\[-1pt]{\fontsize{6.5}{7.2}\selectfont$[0.025,\,0.036]$}} & \shortstack[c]{$0.061^{1/1}$\\[-1pt]{\fontsize{6.5}{7.2}\selectfont$[0.051,\,0.068]$}} \\
 &  & Tonic RMSE $\downarrow$ & \shortstack[c]{$\mathbf{0.309}^{0/2}$\\[-1pt]{\fontsize{6.5}{7.2}\selectfont$[0.280,\,0.343]$}} & \shortstack[c]{$0.605^{0/2}$\\[-1pt]{\fontsize{6.5}{7.2}\selectfont$[0.534,\,0.695]$}} & \shortstack[c]{$\mathbf{0.033}^{0/0}$\\[-1pt]{\fontsize{6.5}{7.2}\selectfont$[0.027,\,0.041]$}} & \shortstack[c]{$0.124^{0/2}$\\[-1pt]{\fontsize{6.5}{7.2}\selectfont$[0.115,\,0.142]$}} & \shortstack[c]{$\mathbf{0.032}^{0/0}$\\[-1pt]{\fontsize{6.5}{7.2}\selectfont$[0.025,\,0.035]$}} & \shortstack[c]{$0.061^{1/1}$\\[-1pt]{\fontsize{6.5}{7.2}\selectfont$[0.051,\,0.068]$}} \\
 &  & Driver F1 $\uparrow$ & \shortstack[c]{$0.088^{0/2}$\\[-1pt]{\fontsize{6.5}{7.2}\selectfont$[0.084,\,0.095]$}} & \shortstack[c]{$0.093^{1/0}$\\[-1pt]{\fontsize{6.5}{7.2}\selectfont$[0.087,\,0.100]$}} & \shortstack[c]{$\mathbf{0.479}^{2/0}$\\[-1pt]{\fontsize{6.5}{7.2}\selectfont$[0.451,\,0.514]$}} & \shortstack[c]{$0.132^{0/2}$\\[-1pt]{\fontsize{6.5}{7.2}\selectfont$[0.124,\,0.136]$}} & \shortstack[c]{$0.684^{2/0}$\\[-1pt]{\fontsize{6.5}{7.2}\selectfont$[0.652,\,0.716]$}} & \shortstack[c]{$0.673^{2/0}$\\[-1pt]{\fontsize{6.5}{7.2}\selectfont$[0.645,\,0.732]$}} \\
 &  & Driver NRMSE $\downarrow$ & \shortstack[c]{$59.8^{0/1}$\\[-1pt]{\fontsize{6.5}{7.2}\selectfont$[53.9,\,66.6]$}} & \shortstack[c]{$60.7^{0/0}$\\[-1pt]{\fontsize{6.5}{7.2}\selectfont$[55.4,\,65.6]$}} & \shortstack[c]{$\mathbf{31.5}^{0/1}$\\[-1pt]{\fontsize{6.5}{7.2}\selectfont$[28.1,\,38.8]$}} & \shortstack[c]{$45.8^{0/1}$\\[-1pt]{\fontsize{6.5}{7.2}\selectfont$[39.1,\,58.0]$}} & \shortstack[c]{$\mathbf{31.8}^{0/1}$\\[-1pt]{\fontsize{6.5}{7.2}\selectfont$[29.8,\,33.7]$}} & \shortstack[c]{$35.1^{1/1}$\\[-1pt]{\fontsize{6.5}{7.2}\selectfont$[32.9,\,42.4]$}} \\
 &  & Small-event recall $\uparrow$ & \shortstack[c]{$\mathbf{0.875}^{1/0}$\\[-1pt]{\fontsize{6.5}{7.2}\selectfont$[0.862,\,0.905]$}} & \shortstack[c]{$0.750^{0/2}$\\[-1pt]{\fontsize{6.5}{7.2}\selectfont$[0.675,\,0.850]$}} & \shortstack[c]{$0.183^{0/1}$\\[-1pt]{\fontsize{6.5}{7.2}\selectfont$[0.093,\,0.250]$}} & \shortstack[c]{$\mathbf{0.625}^{1/0}$\\[-1pt]{\fontsize{6.5}{7.2}\selectfont$[0.544,\,0.721]$}} & \shortstack[c]{$0.114^{0/0}$\\[-1pt]{\fontsize{6.5}{7.2}\selectfont$[0.079,\,0.146]$}} & \shortstack[c]{$\mathbf{0.216}^{0/0}$\\[-1pt]{\fontsize{6.5}{7.2}\selectfont$[0.182,\,0.272]$}} \\
\hline\end{tabular*}\endgroup
\par\vspace{4pt}\noindent\parbox{\textwidth}{\footnotesize Synthetic validation; median [95\% CI], $n=20$ paired seeds per SNR. $K=3$ for Q1, $K=5$ for frozen Q2/Q3, and $K=4$ for refitted Q2/Q3; $\lambda_T=0.01$. Ridge weights were $0.001$ for Q1, $(0.001,0.003)$ for frozen Q2, and $(0.001,0.01,0.1)$ for frozen Q3. Refitted Q2/Q3 used $0.001$ for each order. RMSE ($\mu$S); driver NRMSE (\%). Small-event recall is the fraction of eligible true SCRs with isolated peak amplitudes $0.01\leq A<0.05\,\mu$S that were detected. Bold values significantly outperform the other $\lambda_u$ value at the same model order, mode, SNR, and metric. Superscript $a/b$: significant wins/losses against the other two model orders at the same mode, SNR, $\lambda_u$, and metric. Wilcoxon--Pratt tests used Holm correction ($p_{\mathrm{adj}}<0.05$).}

\end{table*}

\clearpage

\section{Computation Time}
\label{app:computation_time}

Table~\ref{tab:computation_time} summarizes elapsed time per minute of recording for the same 13 methods. 

\begin{table}[!htbp]
\caption{Computation Time (s/min)}
\label{tab:computation_time}
\centering
\begingroup
\setlength{\tabcolsep}{3pt}
\begin{tabular*}{\columnwidth}{@{\extracolsep{\fill}}lccc@{}}
\hline
Method & Synthetic & BioVid & Cold \\
\hline
\multicolumn{4}{@{}l}{\textit{Frozen-kernel}} \\
VoltEDA Q1 & \begin{tabular}[c]{@{}c@{}}$0.023$\\[-1pt]$[0.017,\,0.024]$\end{tabular} & \begin{tabular}[c]{@{}c@{}}$0.017$\\[-1pt]$[0.015,\,0.019]$\end{tabular} & \begin{tabular}[c]{@{}c@{}}$0.019$\\[-1pt]$[0.017,\,0.020]$\end{tabular} \\[2pt]
VoltEDA Q2 & \begin{tabular}[c]{@{}c@{}}$0.20$\\[-1pt]$[0.15,\,0.29]$\end{tabular} & \begin{tabular}[c]{@{}c@{}}$0.28$\\[-1pt]$[0.24,\,0.29]$\end{tabular} & \begin{tabular}[c]{@{}c@{}}$0.21$\\[-1pt]$[0.19,\,0.23]$\end{tabular} \\[2pt]
VoltEDA Q3 & \begin{tabular}[c]{@{}c@{}}$0.60$\\[-1pt]$[0.52,\,0.70]$\end{tabular} & \begin{tabular}[c]{@{}c@{}}$0.62$\\[-1pt]$[0.57,\,0.83]$\end{tabular} & \begin{tabular}[c]{@{}c@{}}$0.37$\\[-1pt]$[0.33,\,0.42]$\end{tabular} \\[2pt]
\hline
\multicolumn{4}{@{}l}{\textit{Individually refitted}} \\
VoltEDA Q1 & \begin{tabular}[c]{@{}c@{}}$0.26$\\[-1pt]$[0.21,\,0.34]$\end{tabular} & \begin{tabular}[c]{@{}c@{}}$0.20$\\[-1pt]$[0.17,\,0.24]$\end{tabular} & \begin{tabular}[c]{@{}c@{}}$0.28$\\[-1pt]$[0.21,\,0.32]$\end{tabular} \\[2pt]
VoltEDA Q2 & \begin{tabular}[c]{@{}c@{}}$1.5$\\[-1pt]$[1.0,\,2.0]$\end{tabular} & \begin{tabular}[c]{@{}c@{}}$2.5$\\[-1pt]$[2.0,\,4.3]$\end{tabular} & \begin{tabular}[c]{@{}c@{}}$3.4$\\[-1pt]$[2.5,\,6.2]$\end{tabular} \\[2pt]
VoltEDA Q3 & \begin{tabular}[c]{@{}c@{}}$9.2$\\[-1pt]$[6.0,\,12]$\end{tabular} & \begin{tabular}[c]{@{}c@{}}$15$\\[-1pt]$[11,\,19]$\end{tabular} & \begin{tabular}[c]{@{}c@{}}$9.0$\\[-1pt]$[6.9,\,11]$\end{tabular} \\[2pt]
\hline
\multicolumn{4}{@{}l}{\textit{Benchmarks}} \\
cvxEDA & \begin{tabular}[c]{@{}c@{}}$4.8\times10^{-3}$\\[-1pt]$[4.6,\,4.9]\times10^{-3}$\end{tabular} & \begin{tabular}[c]{@{}c@{}}$6.1\times10^{-3}$\\[-1pt]$[5.9,\,6.2]\times10^{-3}$\end{tabular} & \begin{tabular}[c]{@{}c@{}}$4.3\times10^{-3}$\\[-1pt]$[4.2,\,4.4]\times10^{-3}$\end{tabular} \\[2pt]
ospEDA & \begin{tabular}[c]{@{}c@{}}$0.018$\\[-1pt]$[0.017,\,0.019]$\end{tabular} & \begin{tabular}[c]{@{}c@{}}$0.021$\\[-1pt]$[0.020,\,0.021]$\end{tabular} & \begin{tabular}[c]{@{}c@{}}$0.030$\\[-1pt]$[0.029,\,0.031]$\end{tabular} \\[2pt]
CDA & \begin{tabular}[c]{@{}c@{}}$0.12$\\[-1pt]$[0.12,\,0.14]$\end{tabular} & \begin{tabular}[c]{@{}c@{}}$0.19$\\[-1pt]$[0.18,\,0.19]$\end{tabular} & \begin{tabular}[c]{@{}c@{}}$0.21$\\[-1pt]$[0.20,\,0.23]$\end{tabular} \\[2pt]
DDA & \begin{tabular}[c]{@{}c@{}}$0.50$\\[-1pt]$[0.47,\,0.50]$\end{tabular} & \begin{tabular}[c]{@{}c@{}}$0.80$\\[-1pt]$[0.74,\,0.84]$\end{tabular} & \begin{tabular}[c]{@{}c@{}}$0.55$\\[-1pt]$[0.48,\,0.64]$\end{tabular} \\[2pt]
sparsEDA & \begin{tabular}[c]{@{}c@{}}$3.5\times10^{-3}$\\[-1pt]$[3.0,\,3.9]\times10^{-3}$\end{tabular} & \begin{tabular}[c]{@{}c@{}}$3.9\times10^{-3}$\\[-1pt]$[3.5,\,4.2]\times10^{-3}$\end{tabular} & \begin{tabular}[c]{@{}c@{}}$8.4\times10^{-3}$\\[-1pt]$[8.1,\,8.9]\times10^{-3}$\end{tabular} \\[2pt]
BayesianEDA & \begin{tabular}[c]{@{}c@{}}$2.7$\\[-1pt]$[2.7,\,2.8]$\end{tabular} & \begin{tabular}[c]{@{}c@{}}$2.5$\\[-1pt]$[2.4,\,2.6]$\end{tabular} & \begin{tabular}[c]{@{}c@{}}$4.4$\\[-1pt]$[4.3,\,4.6]$\end{tabular} \\[2pt]
UDM & \begin{tabular}[c]{@{}c@{}}$1.4$\\[-1pt]$[1.3,\,1.9]$\end{tabular} & \begin{tabular}[c]{@{}c@{}}$6.3$\\[-1pt]$[5.9,\,6.5]$\end{tabular} & \begin{tabular}[c]{@{}c@{}}$2.7$\\[-1pt]$[2.2,\,3.3]$\end{tabular} \\[2pt]
\hline
\end{tabular*}
\endgroup
\par\vspace{4pt}\noindent
\parbox{\columnwidth}{\footnotesize
Median [95\% CI]. 
}
\end{table}


\FloatBarrier

\end{document}